%% file: Manuscript.tex
\documentclass[a4paper,11pt]{article}
\usepackage{float}
\usepackage[utf8]{inputenc}
\usepackage[]{units}
\usepackage[margin = 2.5cm]{geometry}
\usepackage{mathrsfs}
\usepackage{multirow}
\usepackage{multicol}
\usepackage{colortbl}
\usepackage{comment}
\newcommand{\RV}{\mathrm{RV}}
\usepackage{amsmath}
\usepackage{extarrows}
\usepackage{mathtools}
\usepackage{amsfonts}
\usepackage{amssymb}
\usepackage{enumerate}
\usepackage{diagbox}
\usepackage{amsthm}
\usepackage{bm}
\usepackage{tabularx}
\usepackage{float}
\usepackage{threeparttable}
\usepackage{graphicx}
\usepackage{stackengine}
\usepackage{enumitem}
\usepackage{cancel}
\usepackage{xcolor}
\usepackage{hyperref}

\usepackage[svgnames]{xcolor}
\usepackage[labelfont=bf]{caption}
\usepackage{subcaption}
\usepackage{amsmath}
\usepackage{blindtext}
\usepackage{tikz}

\usepackage{pdflscape}
\usepackage{geometry}
\usepackage{rotating}
\usepackage{multirow}
\usepackage{blindtext}
\usepackage{wrapfig}
\usepackage{rotating}
\usepackage{booktabs}
\usepackage{caption}
\usepackage{subcaption}
\usepackage{booktabs}
\usepackage{xltabular}
\usepackage{titling}
\predate{}
\postdate{}
\usepackage{authblk}
\usepackage{booktabs, makecell, longtable}
\usepackage{multirow}

\usepackage{amsthm} 
\usepackage{float}
 
\hypersetup{
    colorlinks=true,
    linktocpage=true,
    pdfstartpage=1,
    pdfstartview=FitV,
    breaklinks=true,
    pdfpagemode=UseNone,
    pageanchor=true,
    pdfpagemode=UseOutlines,
    plainpages=false,
    bookmarksnumbered,
    bookmarksopen=true,
    bookmarksopenlevel=1,
    hypertexnames=true,
    pdfhighlight=/O,
    linkcolor=red,  
    citecolor=blue,
    urlcolor=blue,
    pdfsubject={},
    pdfkeywords={},
    pdfcreator={pdfLaTeX}
}

\usepackage{natbib}

\usepackage{epstopdf}
\AppendGraphicsExtensions{.tiff}

\newtheorem{theorem}{Theorem}
\newtheorem{mydefinition}{Definition}
\newtheorem{corollary}{Corollary}
\newtheorem{proposition}{Proposition}
\newtheorem{lemma}{Lemma}

\newtheorem*{algorithm}{Algorithm}

\usepackage{algorithm}
\usepackage{algpseudocode}
\usepackage{adjustbox}
 
\newcommand{\logit}{\operatorname{logit}}

\newcommand{\reals}{\mathbb{R}}
\newcommand{\pr}{\mathbb{P}}

\newcommand{\oh}{\mathrm{o}}
\newcommand{\Oh}{\mathrm{O}}

\DeclareMathOperator{\supp}{supp}
\newcommand{\MDA}{\mathrm{MDA}}

\title{\textbf{Modelling low-threshold exceedances with truncated logistic extended generalized Pareto GAMs
}}
\author[1]{Touqeer Ahmad}
 \author[1]{Thordis Linda Thorarinsdottir}
\affil[1]{{Department of Mathematics, University of Oslo, P.O. Box 1053 Blindern, 0316 Oslo, Norway.}}
 
\date{} 

\begin{document}
\maketitle
\begin{abstract}
Peaks-over-threshold analyses of environmental extremes need a threshold high enough for the
generalized Pareto distribution to be adequate. In spatio-temporal regression models, such a
threshold discards most observations. We propose an extended generalized Pareto distribution (eGPD-tlogistic),
built from a truncated logistic distribution for excesses of a much lower threshold. Its density is
finite and positive at the threshold, and it keeps the tail index and, for tail indices below two,
the second-order tail behaviour of the generalized Pareto distribution. The family is closed under
raising the threshold, and its bulk parameter then decreases towards zero, so the generalized
Pareto distribution is recovered at high thresholds. We embed the model in generalized additive
models in which the threshold, scale, shape, and bulk parameter vary smoothly in space and time. In
a simulation study, the proposed model gives more accurate 100-year return levels than the generalized Pareto
distribution at low and moderate thresholds. 
Two applications illustrate the
approach. For daily maximum wind gusts in the United States, the truncated logistic eGPD fits
far better than the GPD and three existing eGPDs up to the 80\% quantile threshold, while all
models coincide at high thresholds. For hourly summer precipitation in Western Norway, the
eGPD describes declustered storm peaks above 0.5~mm, and its bulk parameter reveals a spatial
gradient and a daily cycle in the distribution of moderate storm peaks that a GPD at the same
threshold ignores.
\end{abstract}


\section{Introduction}\label{sec:intro}
Extreme wind gusts and intense short-duration precipitation are among the most devastating natural weather hazards. Wind gusts damage buildings, forests, and power infrastructure, and extreme hourly precipitation causes flash floods, landslides, and urban drainage failures. Short-duration precipitation extremes are expected to intensify with warming, at rates that may exceed the Clausius-Clapeyron scaling of about $7\%$ per degree~\citep{Lenderink2008, Westra2014, Fowler2021}. Infrastructure design and environmental risk assessment require adequate modelling at every location of interest as well as an understanding of how the distribution of these extremes varies across seasons and time of the day. This calls for models in which the marginal distribution of extremes varies smoothly in space and time.

A standard modelling framework in this setting is the peaks-over-threshold (POT) approach. By the Pickands--Balkema--de Haan theorem~\citep{balkema1974residual, pickands1975statistical}, the excesses of a sufficiently high threshold are approximately distributed according to the generalized Pareto distribution (GPD), and~\citet{davison1990models} showed how its parameters can depend on covariates. Generalized additive models (GAMs) extend this idea to smooth, nonlinear effects of space, season and other covariates~\citep{chavez2005generalized, YeeStephenson2007, youngman2019generalized}. The threshold is then usually a covariate-dependent quantile estimated by quantile regression~\citep{kysely2010estimating, northrop2011threshold, youngman2019generalized}.



In the POT approach, the threshold determines whether the model is valid. The GPD is an asymptotic approximation, so the threshold must be high enough to keep the bias small, whereas a high threshold discards most of the data and inflates the variance~\citep{coles2001introduction, Scarrott2012}. The trade-off between the two is challenging even for a single series~\citep{Northrop2017, Murphy2025}, and more so in regression models, where one quantile level must suit all locations and seasons. High quantiles are therefore common; \citet{youngman2019generalized}, for example, uses the 97th percentile for daily wind gusts. The smooth surfaces for the scale and shape parameters are then estimated from a few percent of the data.


Several approaches make use of more of the data. Mixture or splicing models combine a distribution for the bulk with a GPD tail and estimate the two components jointly~\citep{Frigessi2002, Carreau2009, MacDonald2011, Scarrott2012}. They describe the full range of the data, and the threshold is either estimated with the other parameters or defined implicitly. This flexibility comes with additional parameters, and estimation can be demanding because the threshold estimate may respond to local features of the data and the likelihood may have multiple modes~\citep{Scarrott2012}.

The extended GPD (eGPD) instead describes the bulk and the tail by a single distribution with a smooth transition between them. Following~\citet{papastathopoulos2013extended} and~\citet{naveau2016modeling}, a random variable is written as $Y = \mathcal H^{-1}(W;\sigma,\gamma)$, where $\mathcal H$ is the GPD distribution function with scale $\sigma$ and shape $\gamma$, and $W$ is a random variable on $[0,1]$ with distribution function $K_W$, called the generator. If $W$ is uniform, $Y$ follows the GPD. Other generators reshape the bulk and the lower tail, and suitable conditions on $K_W$ near one ensure that the GPD upper tail is preserved. \citet{naveau2016modeling} proposed several parametric generators and fitted the resulting models to hourly rainfall, \citet{Tencaliec2020} used a semiparametric generator based on Bernstein polynomials, and \citet{gamet2022flexible} introduced truncated normal and truncated beta generators. A related model with flexible behaviour in both tails was given by~\citet{Stein2021}. The eGPD has been used successfully for rainfall, for example in regional frequency analysis~\citep{LeGall2022, Rivoire2022} and for intensity--duration--frequency curves~\citep{Haruna2023}, and \citet{carrer2022distributional} made its parameters additive functions of covariates for hourly rainfall in France.

Many of these applications describe positive amounts over their full range. Because the smallest values are affected by measurement resolution and rounding, they are often left-censored in the likelihood~\citep[e.g.,][]{naveau2016modeling, LeGall2022}. When interest lies in moderate and extreme values. An alternative is to keep the POT formulation but set the threshold well below the level at which the GPD is adequate, and use an eGPD for the excesses~\citep{papastathopoulos2013extended, gamet2022flexible}. The distribution below the threshold then does not need to be modelled. This is the setting considered subsequently.

Our approach thus also requires a threshold, but its role is different. In the POT approach, the threshold must lie where the GPD approximation holds, and in mixture models it marks the transition from bulk to tail. Here, it only specifies which observations are modelled. It does not need to lie in the asymptotic tail, because the generator accounts for departures from the GPD above it. The choice still matters, since a very low threshold asks a single distribution to describe more of the data, but there is a wider range of reasonable values. How low the threshold can be set in practice is one of the questions we study.


The paper makes two contributions. The first is a new eGPD for low-threshold
excesses, based on a truncated logistic generator. For the shape parameters met
in practice, the GPD density is largest at the threshold, so the smallest
excesses are always the most likely. This is reasonable far in the tail, but not
when the threshold lies in the bulk, where the density of the excesses may level
off or even increase before it decays. The truncated logistic generator gives
small excesses less weight than the GPD does. This correction is strongest at the
threshold and vanishes in the upper tail, which therefore remains that of the GPD.

The generator also behaves well at the threshold itself. Since the threshold is a
cut through a continuous distribution, the density of the excesses at zero should
be positive and finite. The widely used power generator $K_W(w)=w^\kappa$,
designed for the full range of positive amounts, gives a density at zero that is
either zero or infinite unless $\kappa=1$, which is the GPD itself. The truncated
logistic generator always gives a positive, finite density, as do the generators
of~\citet{gamet2022flexible}, and its distribution and quantile functions have
closed forms.

The correction is controlled by a single bulk parameter, $\kappa$, which measures
how far the excesses depart from a GPD; the GPD is recovered as $\kappa\to 0$
(see, Eq.~\ref{eq:egpd_cdf}). We show that the generator preserves the tail index
and, for $0<\gamma<2$, the second-order tail behaviour of the GPD. We also show
that the family is closed under raising the threshold: excesses over a higher
threshold again follow a truncated logistic eGPD with a bulk parameter reduced by
an explicit factor that tends to zero. The model is thus consistent across
thresholds and reduces to the usual POT model as the threshold increases.

The second contribution is not tied to a particular generator. We embed eGPDs for
low-threshold excesses in the GAM framework of~\citet{youngman2019generalized},
with a fixed or quantile-regression threshold, so that the scale, shape and bulk
parameters vary smoothly in space and time. Observations are assumed to be
conditionally independent given the covariates. Within this framework, we study
how low the threshold can be set, what the bulk parameter reveals about the
excesses, and how quickly the fitted eGPD approaches the GPD as the threshold
increases. We do so through a simulation study and two real case studies. First,
the daily maximum wind gusts in the United States allow a direct comparison with
the GPD analysis of~\citet{youngman2019generalized} and with three existing
generators. The second, the hourly summer precipitation in Western Norway,
concerns short records, where using more observations is particularly valuable.

The paper is organized as follows. Section~\ref{egpd-logis} introduces the truncated
logistic eGPD and its first- and second-order tail properties { and its threshold stability}. Section~\ref{sec:meth} describes
the spatio-temporal GAM formulation and inference.
Section~\ref{sec:simulation_study} presents the simulation study, Section~\ref{real-app} the two applications, and
Section~\ref{conl} concludes. Proofs and additional results are given in the
Supplementary Material.

\section{The truncated logistic extended GPD}\label{egpd-logis}
 
Let $Y$ be a non-negative random variable with continuous distribution function
$F$ and right endpoint $y^F:=\sup\{y:F(y)<1\}\in(0,\infty]$. The
Pickands--Balkema--de Haan theorem \citep{balkema1974residual,
pickands1975statistical} states that $F$ lies in the maximum domain of
attraction $\MDA(\gamma)$ of an extreme-value law with index $\gamma\in\reals$
if and only if there exists a measurable function $d:(0,y^F)\to\reals^{+}$ such
that, for every $z$ in the support of the limit,
\begin{equation}\label{eq:pbdh}
  \lim_{u\uparrow y^F}\pr\!\left(\frac{Y-u}{d(u)}\le z\;\middle|\;Y>u\right)
  =\mathcal H(z;1,\gamma)=1-(1+\gamma z)_{+}^{-1/\gamma},
\end{equation}
where $(x)_+:=\max(x,0)$ and the case $\gamma=0$ is read as the limit
$1-e^{-z}$. Equation~\eqref{eq:pbdh} is the cornerstone of the
peaks-over-threshold (POT) approach: exceedances of a high threshold $u$ are
modelled by the generalized Pareto distribution (GPD) with distribution and
density functions
\begin{equation}\label{eq:gpd}
  \mathcal H(y;\sigma,\gamma)=1-\Bigl(1+\frac{\gamma y}{\sigma}\Bigr)_+^{-1/\gamma},
  \qquad
  h(y;\sigma,\gamma)=\frac{1}{\sigma}\Bigl(1+\frac{\gamma y}{\sigma}\Bigr)_+^{-1/\gamma-1},
\end{equation}
for $0<y<y^{\mathcal H}$, where $(\sigma,\gamma)\in\reals^{+}\times\reals$,
$y^{\mathcal H}=\infty$ if $\gamma\ge0$ and $y^{\mathcal H}=-\sigma/\gamma$ if
$\gamma<0$. The tail index $\gamma$ classifies the tail: $\gamma<0$ (bounded
support, Weibull domain), $\gamma=0$ (exponential tail, Gumbel domain) and
$\gamma>0$ (heavy tail, Fr\'echet domain).
 
The POT approach is asymptotic in $u$ and carries no information about the bulk
$\{Y\le u\}$. In finite samples the estimator $\widehat\gamma(u)$ suffers from
the bias--variance trade-off: raising $u$ reduces the approximation bias in
\eqref{eq:pbdh} but discards data and inflates the variance. One way to relax
this trade-off is to embed the GPD in a larger family that is valid on the whole
positive half-line while preserving the tail index $\gamma$. Following
\citet{papastathopoulos2013extended}, we set
\begin{equation}\label{eq:pit}
  Y=\mathcal H^{-1}(W;\sigma,\gamma),\qquad W\sim K_W(\cdot;\boldsymbol\psi),
  \qquad \supp W\subseteq[0,1],
\end{equation}
so that the bulk is reshaped by the generator $K_W$. The distribution and
density functions of $Y$ are then
\begin{equation}\label{eq:base}
  \mathcal F(y)=K_W\bigl(\mathcal H(y;\sigma,\gamma);\boldsymbol\psi\bigr),
  \qquad
  f(y)=k_W\bigl(\mathcal H(y;\sigma,\gamma);\boldsymbol\psi\bigr)\,h(y;\sigma,\gamma),
  \qquad 0<y<y^{\mathcal H}.
\end{equation}
To keep the upper tail asymptotically GPD and the lower tail well behaved
\citep{naveau2016modeling, gamet2022flexible}, the generator density $k_W$ is
required to satisfy, for some constant $a\in(0,\infty)$,
\begin{align}
  C_1:&\quad \lim_{w\uparrow1}k_W(w;\boldsymbol\psi)=a
       &&\text{(upper-tail matching),}\label{eq:C1}\\
  C_2:&\quad {0<k_W(0;\boldsymbol\psi)<\infty}
       &&\text{({finite,} positive density at the origin),}\label{eq:C2}\\
  C_3:&\quad \lim_{w\uparrow1}k_W'(w;\boldsymbol\psi)=0
       &&\text{({smoothness at the upper end point}).}\label{eq:C3}
\end{align}
{Condition $C_1$ is the upper-tail condition of \citet{naveau2016modeling}. By continuity, it gives
$\bar K_W(1-v)/v\to a$ as $v\downarrow0$, so that $Y$ has the tail of a GPD
(Proposition~\ref{prop:uppertail}). Condition $C_2$ replaces their lower-tail condition, which allows the
density at the origin to be zero or infinite, by the requirement of a finite, positive density at the
origin; this is the natural requirement for excesses of a positive threshold when the data have a
continuous, positive density there. Condition $C_3$ is an additional requirement. It removes the
quadratic term from the expansion of $\bar K_W$ at $w=1$ (Lemma~\ref{lem:secondorder}), and this
controls how quickly the tail of $Y$ approaches that of the GPD (Theorem~\ref{prop:secondorder}).}
 
\subsection{The truncated logistic generator}

We now propose a generator $K_W$ that satisfies $C_1$--$C_3$ with a single bulk
parameter. The idea is to truncate a logistic distribution centred at $w=1$ to
the interval $[0,1]$. Because the logistic density is smooth and symmetric about
its centre, its slope vanishes at $w=1$, which gives $C_3$, and it is positive and
finite on the whole interval, which gives $C_1$ and $C_2$. The density increases
on $[0,1]$, so small values of $W$, and hence small excesses, receive less weight
than under the GPD, while values near $w=1$, which govern the upper tail, receive
more. 

\begin{mydefinition}[Truncated logistic generator]\label{def:tl}
For $\kappa>0$, let $W$ be supported on $[0,1]$ with distribution and density
functions
\begin{align}
  K_W(w;\kappa)&=\frac1Z\left(\frac{1}{1+e^{-\kappa(w-1)}}-\frac{1}{1+e^{\kappa}}\right),
       \label{eq:tl_cdf}\\[0.4ex]
  k_W(w;\kappa)&=\frac1Z\,\frac{\kappa\,e^{-\kappa(w-1)}}{\bigl[1+e^{-\kappa(w-1)}\bigr]^2},
       \qquad w\in[0,1],\label{eq:tl_pdf}
\end{align}
where $Z:=\tfrac12-(1+e^{\kappa})^{-1}$. This is the logistic law with location
$1$ and scale $\kappa^{-1}$ truncated to $[0,1]$.
\end{mydefinition}
 
{All results below are expressed through the logistic distribution function and its density,
\begin{equation}\label{eq:logistic}
  \ell(x):=\frac{1}{1+e^{-x}},\qquad
  \ell'(x)=\ell(x)\{1-\ell(x)\}=\frac{e^{-x}}{(1+e^{-x})^2},\qquad x\in\reals,
\end{equation}
so that $Z=\ell(\kappa)-\tfrac12$. We write the constants a and $a_0$ as}
\begin{equation}\label{eq:a_a0}
  a:=\frac{\kappa}{4Z}={\frac{\kappa\,(e^{\kappa}+1)}{2\,(e^{\kappa}-1)}},
  \qquad
  a_0:={\frac{2\kappa}{e^{\kappa}-e^{-\kappa}}},
\end{equation}
and the survival function of $K_W$ as $\bar K_W:=1-K_W$.
 
\begin{lemma}[{Logistic form}]\label{lem:hyper}
For every $\kappa>0$, {$Z=\ell(\kappa)-\tfrac12=(e^{\kappa}-1)/\{2(e^{\kappa}+1)\}>0$} and, for $w\in[0,1]$,
\begin{equation}\label{eq:hyper}
  \bar K_W(w;\kappa)={\frac{\ell\bigl(\kappa(1-w)\bigr)-\tfrac12}{\ell(\kappa)-\tfrac12}},
  \qquad
  k_W(w;\kappa)={\frac{\kappa\,\ell'\bigl(\kappa(1-w)\bigr)}{Z}=4a\,\ell'\bigl(\kappa(1-w)\bigr)}.
\end{equation}
Consequently $K_W(\cdot;\kappa)$ is a $C^\infty$, strictly increasing
distribution function on $[0,1]$ with $K_W(0)=0$, $K_W(1)=1$, and $k_W$ is
strictly increasing on $[0,1]$, so $W$ has its mode at $w=1$.
\end{lemma}
 
 
Substituting \eqref{eq:tl_cdf}--\eqref{eq:tl_pdf} into \eqref{eq:base} yields
the eGPD-tlogistic with parameter
$\boldsymbol\theta=(\sigma,\gamma,\kappa)\in\reals^{+}\times\reals\times\reals^{+}$:
for $0<y<y^{\mathcal H}$,
\begin{align}
  \mathcal F(y;\sigma,\gamma,\kappa)
    &=\frac1Z\left(\frac{1}{1+e^{-\kappa(\mathcal H(y)-1)}}-\frac{1}{1+e^{\kappa}}\right),
      \label{eq:egpd_cdf}\\[0.4ex]
  f(y;\sigma,\gamma,\kappa)
    &=\frac1Z\,\frac{\kappa\,e^{-\kappa(\mathcal H(y)-1)}}
      {\bigl[1+e^{-\kappa(\mathcal H(y)-1)}\bigr]^2}\,h(y;\sigma,\gamma),
      \label{eq:egpd_pdf}
\end{align}
where $\mathcal H$ and $h$ are given in \eqref{eq:gpd}; $\sigma$ is a scale
parameter, $\gamma$ the upper-tail index and $\kappa$ the {bulk}
parameter. Let $v(y):=\bar{\mathcal H}(y;\sigma,\gamma)=1-\mathcal H(y;\sigma,\gamma)$,
Lemma~\ref{lem:hyper} give the compact form
\begin{equation}\label{eq:Fbar_closed}
  \bar{\mathcal F}(y;\sigma,\gamma,\kappa)=1-\mathcal F(y;\sigma,\gamma,\kappa)
  ={\frac{\ell\bigl(\kappa\,v(y)\bigr)-\tfrac12}{\ell(\kappa)-\tfrac12}
  =\frac{\bigl(1-e^{-\kappa v(y)}\bigr)\bigl(1+e^{-\kappa}\bigr)}{\bigl(1+e^{-\kappa v(y)}\bigr)\bigl(1-e^{-\kappa}\bigr)}} .
\end{equation}
As $\kappa\downarrow0$, {$\{\ell(\kappa v)-\tfrac12\}/\{\ell(\kappa)-\tfrac12\}\to v$} for every
$v\in[0,1]${, because $\ell(x)-\tfrac12=x/4+\Oh(x^3)$ as $x\to0$}, so $K_W(w;\kappa)\to w$ and the {eGPD} reduces to the GPD; the value
$\kappa=0$ is understood in this limiting sense.
 
\begin{figure}[t!]
  \centering
  \includegraphics[width=0.40\linewidth, height=0.35\linewidth]{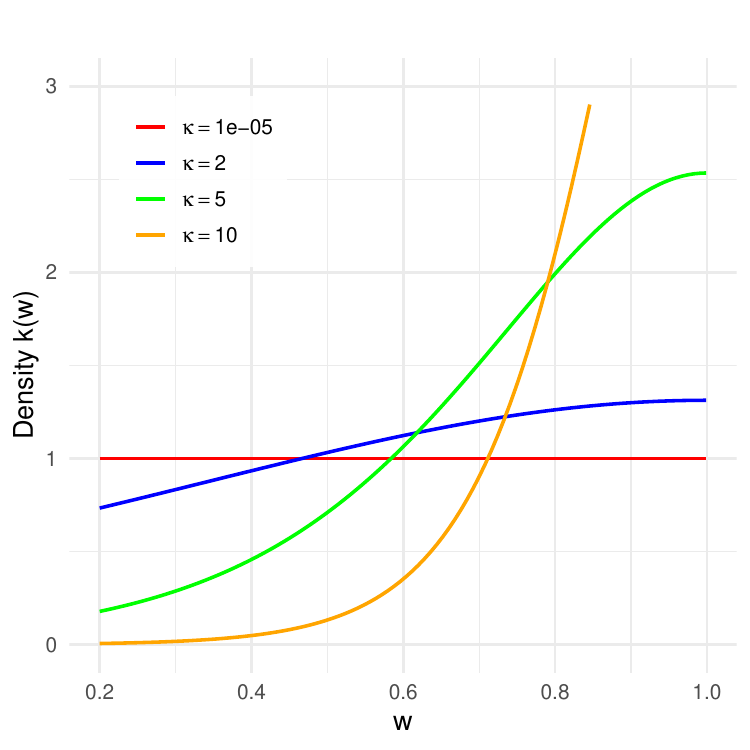}
  \includegraphics[width=0.45\linewidth, height=0.30\linewidth]{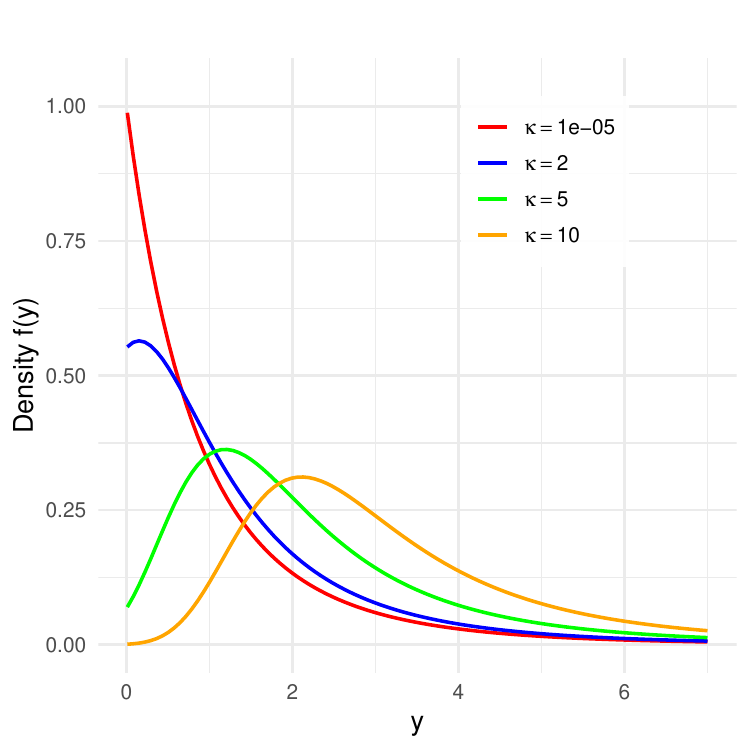}
  \caption{(a) Density of the truncated logistic generator on $[0,1]$ for
  several values of $\kappa$. (b) Corresponding eGPD density for $\sigma=1$ and
  $\gamma=0.2$.}
  \label{fig:den_plot}
\end{figure}

Figure~\ref{fig:den_plot} displays the generator density \eqref{eq:tl_pdf} and
the eGPD density \eqref{eq:egpd_pdf} for {$\kappa\in\{10^{-5},2,5,10\}$ 
} with
$\sigma=1$ and $\gamma=0.2$.
 
\begin{proposition}[Validity of the {generator}]\label{prop:validity}
For every $\kappa>0${, the generator density} \eqref{eq:tl_pdf} satisfies $C_1$--$C_3$ in
\eqref{eq:C1}--\eqref{eq:C3}, with
\[
  k_W(1;\kappa)=a={\frac{\kappa\,(e^{\kappa}+1)}{2\,(e^{\kappa}-1)}},\qquad
  k_W(0;\kappa)=a_0={\frac{2\kappa}{e^{\kappa}-e^{-\kappa}}}.
\]
\end{proposition}
 
 
\subsection{First-order upper-tail behaviour}
 We now show that the truncated logistic eGPD has the two properties that
motivated its construction. First, its upper tail is that of the GPD with the
same shape parameter. By condition $C_1$, the bulk parameter $\kappa$ enters the
tail only through a multiplicative constant, so it does not change the rate of
decay (Propositions~\ref{prop:uppertail} and~\ref{prop:rv}). Second, by
condition $C_2$, its density at the threshold is finite and positive, and smaller
than that of the GPD (Proposition~\ref{prop:lowertail}). These results
show how $\kappa$ reshapes the distribution of small and moderate excesses while
leaving the extreme tail intact. The second-order behaviour, which determines how
quickly the GPD tail is reached, is studied in Section~\ref{sec:secondorder}.
\begin{proposition}[First-order tail equivalence]\label{prop:uppertail}
For every $\gamma\in\reals$, as $y\uparrow y^{\mathcal H}$,
\begin{equation}\label{eq:firstorder}
  \bar{\mathcal F}(y;\sigma,\gamma,\kappa)\sim a\,\bar{\mathcal H}(y;\sigma,\gamma),
  \qquad a={\frac{\kappa\,(e^{\kappa}+1)}{2\,(e^{\kappa}-1)}} .
\end{equation}
In particular, for $\gamma>0$,
$\bar{\mathcal F}(y)\sim a(\gamma y/\sigma)^{-1/\gamma}$ as $y\to\infty$.
\end{proposition}
 
 
Thus $\kappa$ affects the extreme tail only through the multiplicative constant
$a$; the rate of tail decay, and hence the tail index, is that of the GPD.
 
\begin{proposition}[Regular variation
]\label{prop:rv}
Let $\gamma>0$. Then $\bar{\mathcal F}\in\RV_{-1/\gamma}$: explicitly,
$\bar{\mathcal F}(y)=y^{-1/\gamma}L(y)$ with
$L(y)\to c:=a(\sigma/\gamma)^{1/\gamma}\in(0,\infty)$, and for every $t>0$
\begin{equation}\label{eq:rvlimit}
  \lim_{y\to\infty}\frac{\bar{\mathcal F}(ty)}{\bar{\mathcal F}(y)}=t^{-1/\gamma}.
\end{equation}
\end{proposition}
 
 
 
 
\begin{proposition}[Behaviour at the origin]\label{prop:lowertail}
For every $\gamma\in\reals$,
\begin{equation}\label{eq:f0}
  f(0^+;\sigma,\gamma,\kappa)=\frac{a_0}{\sigma}=\frac{1}{\sigma}\,{\frac{2\kappa}{e^{\kappa}-e^{-\kappa}}}
  \in(0,\infty),
\end{equation}
and $\mathcal F(y;\sigma,\gamma,\kappa)=\sigma^{-1}a_0\,y+\oh(y)$ as $y\downarrow0$.
Moreover $f(0^+)/h(0^+)={a_0}\in(0,1)$ and
${a_0}\to1$ as $\kappa\downarrow0$.
\end{proposition}
 
 
The density at the threshold is therefore finite and positive, and the
distribution function grows linearly for small exceedances. Relative to the GPD,
the density at the origin is multiplied by ${a_0}<1$, so increasing
$\kappa$ moves mass from the region near the threshold towards the moderate
tail, while $\kappa\downarrow0$ continuously recovers the GPD behaviour at the
origin. {More generally, since $v\mapsto{\{\ell(\kappa v)-\tfrac12\}/\{\ell(\kappa)-\tfrac12\}}$ is concave on
$[0,1]$ with the same end points as the identity, \eqref{eq:Fbar_closed} gives
$\bar{\mathcal F}(y;\sigma,\gamma,\kappa)\ge \bar{\mathcal H}(y;\sigma,\gamma)$ for all $y${. Thus,} for given
$(\sigma,\gamma)$, $\kappa>0$ always shifts probability from small to larger excesses. The truncated
logistic eGPD is therefore suited to excesses that are less concentrated near the threshold than a
GPD, which is the typical situation when the density of the data is positive and not decreasing too
fast at the threshold. Excess distributions with more mass near the threshold than {the GPD with
the same scale and shape}, such as
excesses of a gamma variable with shape below one over a low threshold, cannot be captured by
$\kappa$; for such data a generator with $k_W(0)>k_W(1)$, for example the power generator with
$\kappa<1$~\citep{naveau2016modeling}, is a better choice.}
 
\subsection{Threshold stability}\label{sec:stability}

The GPD is a threshold stable model. That is, suppose $Y\sim\mathrm{GPD}(\sigma,\gamma)$, then
$Y-u\mid Y>u\sim\mathrm{GPD}(\sigma+\gamma u,\gamma)$ for every $u$ in the support. This property
is what makes the POT approach consistent across thresholds. The truncated logistic eGPD has an
analogous property, which is the basis for the use of several threshold quantiles in
Sections~\ref{sec:meth}--\ref{real-app}.

\begin{proposition}[Threshold stability]\label{prop:stability}
Let $Y\sim\mathrm{eGPD}(\sigma,\gamma,\kappa)$ with distribution function \eqref{eq:egpd_cdf} and
let $0\le u<y^{\mathcal H}$. Then
\begin{equation}\label{eq:stability}
  Y-u\mid Y>u\;\sim\;\mathrm{eGPD}(\sigma_u,\gamma,\kappa_u),\qquad
  \sigma_u=\sigma+\gamma u,\qquad
  \kappa_u=\kappa\,\bar{\mathcal H}(u;\sigma,\gamma)\in(0,\kappa].
\end{equation}
In particular, $\kappa_u\downarrow0$ as $u\uparrow y^{\mathcal H}$, and the Kolmogorov distance between the
excess distribution and the GPD with the same scale and shape satisfies
\begin{equation}\label{eq:kolmogorov}
  \sup_{y\ge0}\Bigl|\pr(Y-u>y\mid Y>u)-\bar{\mathcal H}(y;\sigma_u,\gamma)\Bigr|
  =\frac{\kappa_u^2}{18\sqrt3}+\Oh(\kappa_u^4),\qquad \kappa_u\downarrow0 .
\end{equation}
\end{proposition}


Proposition~\ref{prop:stability} has two consequences for modelling. First, if the eGPD holds above a
threshold $u_1$, it also holds above every higher threshold, with the same shape $\gamma$, the scale
changed exactly as for the GPD, and a smaller bulk parameter. Fits at different thresholds are
therefore mutually consistent, as for the GPD. Second, the departure of the excess distribution from the GPD is of order
$\kappa_u^2$, and $\kappa_u$ decreases with the exceedance probability. With quantile thresholds, the
reduction is explicit.

\begin{corollary}[Bulk parameter across threshold quantiles]\label{cor:kappa-tau}
Let $0<\tau_1<\tau_2<1$, let $u_{\tau_1}<u_{\tau_2}$ be the corresponding quantiles of a continuous
variable $Z$, and suppose that $Z-u_{\tau_1}\mid Z>u_{\tau_1}\sim\mathrm{eGPD}(\sigma_1,\gamma,\kappa_1)$.
Then $Z-u_{\tau_2}\mid Z>u_{\tau_2}\sim\mathrm{eGPD}(\sigma_2,\gamma,\kappa_2)$ with
$\sigma_2=\sigma_1+\gamma(u_{\tau_2}-u_{\tau_1})$ and
\begin{equation}\label{eq:kappa-tau}
  \kappa_2={\logit\Bigl[\frac12+\frac{1-\tau_2}{1-\tau_1}\Bigl\{\ell(\kappa_1)-\frac12\Bigr\}\Bigr]}
  \;\le\;\frac{1-\tau_2}{1-\tau_1}\,\kappa_1 ,
\end{equation}
{where $\logit(p)=\log\{p/(1-p)\}$ is the inverse of $\ell$.}
with equality in the limit $\kappa_1\downarrow0$.
\end{corollary}


The bulk parameter
therefore matters at low and moderate thresholds and becomes negligible at high thresholds. This is the
behavior observed in the simulation study and wind gust application (Section~\ref{sec:application}).

\subsection{Second-order tail structure
}\label{sec:secondorder}
 
First-order equivalence (Proposition~\ref{prop:uppertail}) identifies the
limiting tail but not the rate at which it is approached. {Proposition~\ref{prop:stability}
describes the distance between the excess distribution and the GPD at a fixed threshold. Here we
describe the rate at which the tail of $Y$ itself approaches its Pareto limit. This rate determines,
for example, the bias of tail-index estimators based on the largest observations and the accuracy of
the extrapolation $\bar{\mathcal F}(y)\approx c\,y^{-1/\gamma}$ \citep[Ch.~3]{dehaan2006extreme}.} We use
second-order regular variation.
 
\begin{mydefinition}[Second-order regular variation; {\citealp[Sec.~2.3]{dehaan2006extreme}}]
\label{def:2rv}
Let $\bar G\in\RV_{-\alpha}$ with $\alpha>0$. We write
$\bar G\in2\RV_{-\alpha,\rho}$, with second-order parameter $\rho\le0$, if
there exists a function $A$ of constant sign near infinity with $A(t)\to0$ and
$|A|\in\RV_{\rho}$ such that, for all $x>0$,
\begin{equation}\label{eq:2rv}
  \lim_{t\to\infty}\frac{1}{A(t)}
  \left(\frac{\bar G(tx)}{\bar G(t)}-x^{-\alpha}\right)
  =x^{-\alpha}\,\frac{x^{\rho}-1}{\rho},
\end{equation}
the right-hand side being read as $x^{-\alpha}\log x$ when $\rho=0$. The closer
$\rho$ is to $0$, the slower the convergence in \eqref{eq:2rv}. If
$\bar G\in2\RV_{-\alpha,\rho}$ with $\rho<0$, the tail quantile function
$U=(1/\bar G)^{\leftarrow}$ is second-order regularly varying with first-order
index $1/\alpha$ and second-order parameter $\rho/\alpha$
\citep[Thm.~2.3.9]{dehaan2006extreme}.
\end{mydefinition}
 
\begin{lemma}[Bulk model expansion at the mode]\label{lem:secondorder}
For every $\kappa>0$,
\begin{equation}\label{eq:derivs}
  K_W'(1;\kappa)=a,\qquad K_W''(1;\kappa)=0,\qquad
  K_W'''(1;\kappa)=-\frac{\kappa^2a}{2}=-\frac{\kappa^3}{8Z},
\end{equation}
and, as $v\downarrow0$,
\begin{equation}\label{eq:Kbar_expansion}
  \bar K_W(1-v;\kappa)=a\,v\Bigl(1-\frac{\kappa^2}{12}\,v^2+\Oh(v^4)\Bigr).
\end{equation}
Moreover $0<\bar K_W(1-v;\kappa)<a\,v$ for every $v\in(0,1]$.
\end{lemma}
 
 
The vanishing of $K_W''(1)$ removes the quadratic term from the expansion of the
generator at its mode. Therefore, the first departure from exact proportionality
$\bar K_W(1-v)=av$ is cubic in $v$. A bulk model with $K_W''(1)\neq0$ would
instead give $\bar K_W(1-v)=av\{1+\Oh(v)\}$, a correction of one order larger. {Although the GPD is not exactly a Pareto-like tail, its survival function approaches the limit
$x^{-1/\gamma}$ at a rate of its own. To separate the effect of the generator from this
rate, we first state the second-order behaviour of the GPD, a standard result
\citep[Sec.~2.3]{dehaan2006extreme}, which serves as the benchmark in
Theorem~\ref{prop:secondorder}.}
 
\begin{lemma}[Second-order structure of the GPD]\label{lem:gpd2rv}
Let $\gamma>0$, $\alpha:=1/\gamma$ and $v(y)=(1+\gamma y/\sigma)^{-1/\gamma}$.
Then, as $t\to\infty$, uniformly for $x$ in compact subsets of $(0,\infty)$,
\begin{equation}\label{eq:gpd_ratio}
  \frac{v(tx)}{v(t)}=x^{-\alpha}\Bigl(1+A_{\mathcal H}(t)\,\frac{x^{-1}-1}{-1}
  +\Oh(t^{-2})\Bigr),
  \qquad A_{\mathcal H}(t):=\frac{\sigma}{\gamma^{2}t}.
\end{equation}
Hence $\bar{\mathcal H}\in2\RV_{-1/\gamma,-1}$ with auxiliary function
$A_{\mathcal H}\in\RV_{-1}$. Equivalently, the GPD tail quantile function has
second-order parameter $\rho'_{\mathrm{GPD}}=-\gamma$.
\end{lemma}
 
 
\begin{theorem}[Second-order structure of the eGPD]\label{prop:secondorder}
Let $\gamma>0$, $\alpha=1/\gamma$ and $v(y)=(1+\gamma y/\sigma)^{-1/\gamma}$. Then,
as $y\to\infty$,
\begin{equation}\label{eq:Fbar_second}
  \bar{\mathcal F}(y;\sigma,\gamma,\kappa)
  =a\,v(y)\Bigl(1-\frac{\kappa^2}{12}\,v(y)^2+\Oh\bigl(v(y)^4\bigr)\Bigr).
\end{equation}
Define
\[
  A_{\mathcal H}(t)=\frac{\sigma}{\gamma^2t}\in\RV_{-1},\qquad
  A_K(t)=\frac{\kappa^2}{6\gamma}\,v(t)^2\in\RV_{-2/\gamma}.
\]
Then, for every $x>0$, as $t\to\infty$,
\begin{equation}\label{eq:egpd_ratio}
  \frac{\bar{\mathcal F}(tx)}{\bar{\mathcal F}(t)}-x^{-\alpha}
  =x^{-\alpha}\Bigl\{A_{\mathcal H}(t)\,\frac{x^{-1}-1}{-1}
  +A_K(t)\,\frac{x^{-2/\gamma}-1}{-2/\gamma}\Bigr\}
  +\oh\bigl(A_{\mathcal H}(t)+A_K(t)\bigr).
\end{equation}
Consequently $\bar{\mathcal F}\in2\RV_{-1/\gamma,\rho}$ with
\begin{equation}\label{eq:rho_egpd}
  \rho=\max\Bigl(-1,-\frac{2}{\gamma}\Bigr)=
  \begin{cases}
    -1, & 0<\gamma\le2,\\[0.2ex]
    -2/\gamma, & \gamma>2,
  \end{cases}
  \qquad
  A(t)\sim
  \begin{cases}
    A_{\mathcal H}(t), & 0<\gamma<2,\\[0.2ex]
    A_{\mathcal H}(t)+A_K(t), & \gamma=2,\\[0.2ex]
    A_K(t), & \gamma>2.
  \end{cases}
\end{equation}
In particular, for $0<\gamma<2$ the eGPD has the same second-order parameter
and, to leading order, the same auxiliary function as the GPD and the
generator-induced correction $A_K(t)\asymp t^{-2/\gamma}$ is
$\oh(A_{\mathcal H}(t))$.
\end{theorem}
 

{\paragraph{Remark (identifiability of $\kappa$ near the GPD).} {Expanding \eqref{eq:Fbar_closed} in $\kappa$
for fixed $y$ shows that the}
departure of the eGPD from the GPD is of order $\kappa^2$ as $\kappa\downarrow0$:
$\bar{\mathcal F}(y)=\bar{\mathcal H}(y)\{1+\kappa^2(1-\bar{\mathcal H}(y)^2)/12\}+\Oh(\kappa^4)$. The log-likelihood is
therefore flat in {$\kappa$ near $\kappa=0$, and the score for $\kappa$ vanishes there}. Consequently,
$\kappa$ is only weakly identified when the excess distribution is close to a GPD{, and a
likelihood-ratio test of $\kappa=0$ is non-standard, because the null value lies on the boundary of the
parameter space~\citep{SelfLiang1987}. We therefore compare models by AIC. 
In regression models this calls for a simpler structure for
$\kappa$ than for $\sigma$ and $\gamma$. {Together with Proposition~\ref{prop:stability}, which
shows that $\kappa_u\to0$ as the threshold increases,} it explains why penalized smooths for $\kappa$ are shrunk
towards a constant at high thresholds (Section~\ref{sec:application}).}

\section{{Spatio-temporal extended GPD regression}}\label{sec:meth}

In many environmental applications, the distribution of the data varies in space, through the
seasons, through the day or with other covariates. Under such non-stationarity, a single
eGPD~\eqref{eq:egpd_pdf} gives an inadequate description of both the bulk and the tail.
\citet{davison1990models} proposed letting the GPD parameters depend on covariates, and later work
used more flexible formulations, in particular generalized additive models
\citep{chavez2005generalized, YeeStephenson2007, youngman2019generalized, carrer2022distributional}.
We follow this approach for the eGPD, because smooth functions capture nonlinear effects of space
and time without a prescribed parametric form. This section describes the model, the threshold,
the additive predictors, estimation, uncertainty quantification, model checking and return levels.
The same steps are used in the simulation study (Section~\ref{sec:simulation_study}) and in both
applications (Section~\ref{real-app}).

\subsection{Data structure and model}\label{sec:meth-model}

Let $Z_t(s)$ denote the observation at station $s\in\mathcal S=\{s_1,\dots,s_J\}$ and time
$t\in\mathcal T=\{1,\dots,T\}$, and let $\boldsymbol x_t(s)$ be a vector of covariates available at
every station and time, for example the station coordinates and elevation, the day of the year and
the hour of the day. For a threshold $u_t(s)$, which may be much lower than required for the GPD
approximation, we define the excess $Y_t(s)=Z_t(s)-u_t(s)$ for $Z_t(s)>u_t(s)$ and assume that
\begin{equation}
  Y_t(s)\mid Z_t(s)>u_t(s),\,\boldsymbol x_t(s) \;\sim\;
  \mathrm{eGPD}\bigl(\sigma_t(s),\,\gamma_t(s),\,\kappa_t(s)\bigr),
  \label{eq:egpd-reg}
\end{equation}
with density~\eqref{eq:egpd_pdf}. The three parameters are linked to additive predictors
(Equation~\ref{eq:gam}) by
\begin{equation}\label{eq:links}
  \log\sigma_t(s)=\eta_\sigma(s,t),\qquad
  \gamma_t(s)=\eta_\gamma(s,t),\qquad
  \log\kappa_t(s)=\eta_\kappa(s,t).
\end{equation}
The log links keep $\sigma_t(s)$ and $\kappa_t(s)$ positive. The identity link for the shape allows
both bounded ($\gamma<0$) and heavy ($\gamma>0$) tails; when $\gamma_t(s)<0$, the likelihood is
positive only if $1+\gamma_t(s)y_t(s)/\sigma_t(s)>0$ for every observed excess, and this constraint is
checked during the optimization. The parameters have distinct interpretations: $\sigma_t(s)$ is a
scale in the units of the data, $\gamma_t(s)$ is the tail index, and $\kappa_t(s)$ measures how much
less mass the excess distribution places near the threshold than a GPD with the same scale and
shape (Proposition~\ref{prop:lowertail}). By Proposition~\ref{prop:stability}, $\kappa_t(s)$ refers to a
given threshold, and values estimated at different thresholds are related by
Corollary~\ref{cor:kappa-tau}.

The distribution function of $Z_t(s)$ above the threshold is
\begin{equation}\label{eq:Fabove}
  F_t(z;s)=1-\zeta_t(s)\,\bar F_{\mathrm{eGPD}}\bigl(z-u_t(s);\sigma_t(s),\gamma_t(s),\kappa_t(s)\bigr),
  \qquad z>u_t(s),
\end{equation}
where $\zeta_t(s)=\pr\{Z_t(s)>u_t(s)\}$ is the exceedance probability. With a quantile-regression
threshold, $\zeta_t(s)=1-\tau$ by construction. With a fixed
threshold, $\zeta_t(s)$ is a further unknown, which can be estimated by a binomial GAM for the
exceedance indicators with the same covariates.

As is standard in GAMs for extremes, the excesses are treated as
conditionally independent given the covariates. Excesses at nearby stations on the same day are,
however, dependent. The log-likelihood used below is then an independence (composite)
log-likelihood. Its maximizer remains consistent under spatial dependence, but standard errors
derived from its curvature are too small \citep{ChandlerBate2007, Varin2011}. Serial dependence must
be handled explicitly. For hourly precipitation (Section~\ref{sec:application_norway}), we decluster
the exceedances at each station by the runs method and keep only the cluster maxima
\citep{davison1990models}. For daily wind gusts (Section~\ref{sec:application}), we model all
exceedances and account for clustering through the extremal index when computing return levels
\citep{FerroSegers2003, youngman2019generalized}.


The threshold is either a fixed value or a covariate-dependent quantile. A fixed value is natural for
hourly precipitation, where a small value such as $0.5$~mm separates measurable rain from trace
amounts \citep{naveau2016modeling}. For a quantile threshold,
\citet{kysely2010estimating} and \citet{northrop2011threshold} use quantile regression to obtain a
threshold with a fixed exceedance probability, \citet{sigauke2017modelling} a cubic smoothing spline,
and \citet{youngman2019generalized} a GAM. We follow \citet{youngman2019generalized} and estimate the
$\tau$-quantile $u_t(s)$ by maximizing the asymmetric Laplace (ALD) likelihood
\begin{equation}
  Z_t(s) \sim \mathrm{ALD}\bigl(u_t(s),\psi_t(s);\tau\bigr)
  \label{eq:thresh}
\end{equation}
with an identity link for
$u_t(s)$ and a log link for the scale $\psi_t(s)>0$. Both are additive predictors of the form
\eqref{eq:gam}. The ALD is used only as a working likelihood, because for fixed $\psi$ its maximizer in
$u_t(s)$ minimizes the check loss of quantile regression \citep{Koenker2005, Yu2001}, so that
$u_t(s)$ estimates the conditional $\tau$-quantile without assuming that the data follow an ALD. The
exceedance probability is then $1-\tau$ by construction.



Each predictor $\eta_\Psi$, $\Psi\in\{u,\psi,\sigma,\gamma,\kappa\}$, has the form
\begin{equation}
  \eta_\Psi(s,t) = \beta_0 + \sum_{j=1}^{g}f_j\{\boldsymbol x_{jt}(s)\},\qquad
  f_j(\boldsymbol x)=\sum_{d=1}^{D_j}\beta_{jd}\, b_{jd}(\boldsymbol x),
  \label{eq:gam}
\end{equation}
where $\boldsymbol x_{jt}(s)$ is the covariate (or the pair of covariates) of the $j$th smooth term,
$\beta_0$ and $\beta_{jd}\in\reals$ are unknown coefficients, $b_{jd}$ are known basis functions, and
$D_j$ is the basis dimension of the $j$th term \citep{wood2017generalized}. We use three types of
basis. Spatial effects are represented by thin plate regression splines in longitude and latitude,
which are isotropic and need no choice of knot locations. Effects of the time of year are
represented by cyclic cubic regression splines when the data cover the whole year, so that the effect
is continuous between 31 December and 1 January, and by natural cubic regression splines when they
cover a single season. Effects of scalar covariates such as elevation or mean wind speed are
represented by natural cubic regression splines. Space--time interaction is represented by tensor
product smooths $\tilde h(f_1,f_2)$, whose basis functions are the products
$b_{1d}(\boldsymbol x_1)\,b_{2e}(x_2)$ of the marginal bases and whose penalty has one smoothing
parameter for each margin, so that the spatial and the seasonal smoothness are estimated separately
\citep[Sec.~5.6]{wood2017generalized}. A daily cycle in local solar time $h$ enters as the linear term
$\beta_1\sin(2\pi h/24)+\beta_2\cos(2\pi h/24)$, which is continuous between 23 and 0~h. Each smooth
term is centred (subject to a sum-to-zero constraint) to separate it from the intercept, so that a
term with basis dimension $D$ has at most $D-1$ effective degrees of freedom (edf); for a tensor
product of a $D_1$-dimensional spatial basis and a cyclic basis with $D_2$ knots, the maximum is
$D_1(D_2-1)-1$. The basis dimensions must be large enough to represent the true variation, and we
check this by verifying that the estimated edf of each term is clearly below its maximum.


We consider $\boldsymbol\beta$ the vector of all coefficients of the three predictors in
\eqref{eq:links}, and $\theta_t(s)=(\sigma_t(s),\gamma_t(s),\kappa_t(s))$ for the parameters implied by
$\boldsymbol\beta$. By \eqref{eq:egpd_pdf} and Lemma~\ref{lem:hyper}, the eGPD log-density {is
\begin{equation}\label{eq:loglik-point}
  \log f(y;\sigma,\gamma,\kappa)=\log\frac{\kappa}{Z(\kappa)}-\kappa\,v(y)-2\log\bigl\{1+e^{-\kappa v(y)}\bigr\}
  -\log\sigma-\Bigl(1+\frac1\gamma\Bigr)\log\Bigl(1+\frac{\gamma y}{\sigma}\Bigr),
\end{equation}
where $v(y)=(1+\gamma y/\sigma)^{-1/\gamma}$ and $Z(\kappa)=(1-e^{-\kappa})/\{2(1+e^{-\kappa})\}$.} The
log-likelihood is
\begin{equation}\label{eq:loglik}
  \ell(\boldsymbol\beta)=\sum_{(s,t):\,Z_t(s)>u_t(s)}\log f\bigl(y_t(s);\theta_t(s)\bigr).
\end{equation}
Expression~\eqref{eq:loglik-point} is numerically stable for all parameter values of interest. 
The coefficients maximize the penalized log-likelihood
\begin{equation}
  \ell_p(\boldsymbol\beta) = \ell(\boldsymbol\beta)
  - \tfrac12\sum_{j}\lambda_j\,\boldsymbol\beta^\top \boldsymbol S_j\,\boldsymbol\beta,
  \label{eq:penlik}
\end{equation}
where the $\boldsymbol S_j$ are known penalty matrices measuring the roughness of the smooth terms and
the $\lambda_j\ge0$ are smoothing parameters. 
\paragraph{Return levels.}
The $N$-year return level $z_N(s)$ at station $s$ solves
\begin{equation}
  \prod_{t\in\mathcal{T}_1} F_t\bigl(z_N(s);s\bigr)^{\theta(s)} = 1-\frac1N,
  \label{eq:rl}
\end{equation}
where $F_t$ is given by \eqref{eq:Fabove}, $\mathcal{T}_1$ contains the time points of one year, and
$\theta(s)\in(0,1]$ is the extremal index, with $\theta(s)=1$ for independent data
\citep{coles2001introduction, FerroSegers2003, youngman2019generalized}.

\section{Simulation Study}\label{sec:simulation_study}
{We assessed the accuracy of return levels in a simulation experiment that follows the spatial
design of \citet{youngman2019generalized}; the full design and results are given in
Section~\ref{sec:supp-sim} of the Supplementary Material. We simulated 30 years of daily data
($10{,}950$ time points) at 100 stations placed uniformly at random on the unit square. The margins
are Weibull distributions whose scale and shape vary smoothly in space as log-Gaussian processes,
and spatial dependence is introduced through a Gaussian copula with exponential correlation, while the resulting Gaussian processes are independent across time. The
Weibull distribution lies in the Gumbel domain of attraction, and its excesses converge slowly to
the GPD, so excesses of a low threshold are clearly not GPD distributed. For each threshold quantile
$\tau\in\{0.50,0.60,0.70,0.80,0.90,0.95,0.98\}$, the threshold was estimated by quantile regression
\eqref{eq:thresh}, the GPD and the eGPD were fitted with all parameters varying in space, and the
100-year return level was estimated on a regular $100\times100$ grid. At each grid point we
computed the root mean squared error (RMSE) of the estimated return level over the $R=1000$ simulation
replicates, and Figure~\ref{fig:sim_rmse} shows the distribution of these location-wise RMSEs
for each threshold and also reports the aggregated RMSEs.

\begin{figure}[t]
  \centering
  \includegraphics[width=\textwidth]{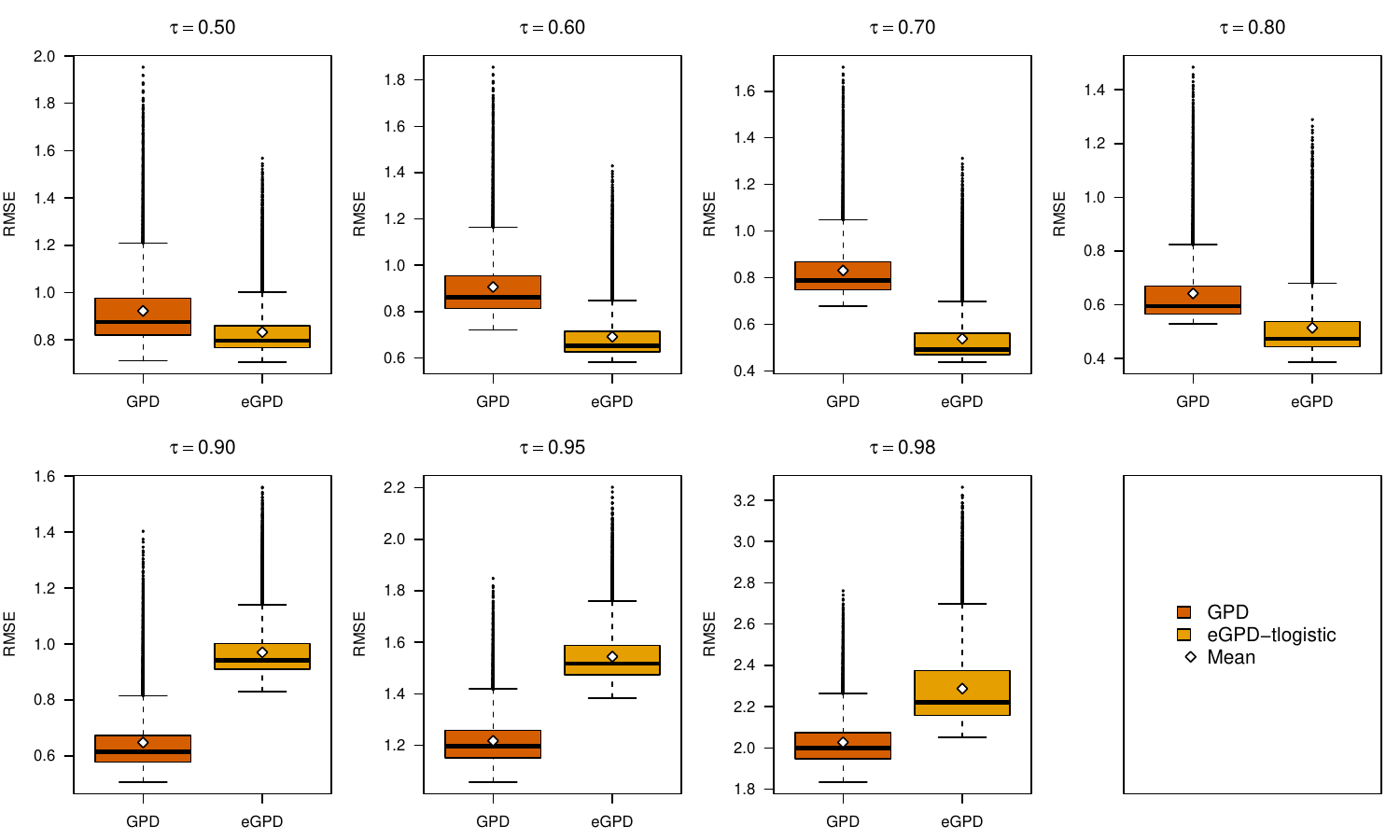} 
  \caption{Location-wise RMSE of the estimated 100-year return level over the
  $100\times100$ grid for the GPD and the eGPD, for each threshold quantile $\tau$. The white diamonds mark the mean RMSE over the entire space. 
  }
  \label{fig:sim_rmse}
\end{figure}

{At low and moderate thresholds, the eGPD gave clearly more accurate return levels
(Figure~\ref{fig:sim_rmse}). For $\tau\le0.80$ its mean RMSE was 10--35\% smaller than that of
the GPD, for example $0.83$ against $0.92$ at $\tau=0.50$, $0.54$ against $0.83$ at $\tau=0.70$
and $0.51$ against $0.64$ at $\tau=0.80$. The improvement was not confined to a few locations, as
the whole distribution of location-wise RMSE was shifted downwards and was also narrower, so
the eGPD errors varied less across space. The lowest RMSE of all fits was obtained by the eGPD
at $\tau=0.80$, about 20\% below the best GPD fit. The ordering reversed at higher thresholds.
At $\tau=0.90$ the eGPD error {increased} sharply to $0.97$, against $0.65$ for the GPD, and at
$\tau=0.95$ and $0.98$ the errors of both models increased, with the GPD remaining more
accurate ($1.22$ against $1.55$ and $2.03$ against $2.29$). For both models, the location-wise
RMSE was right-skewed, with a small number of locations having errors well above the median.
This is the usual bias--variance trade-off; however, at high thresholds the GPD approximation to the
excesses is adequate, and the GPD is no longer noticeably misspecified, whereas the additional
parameter of the eGPD brings no reduction in bias. 
{This agrees with Proposition~\ref{prop:stability} as at high thresholds the bulk
parameter of the excess distribution is close to zero, so the extra parameter estimates a quantity that
is nearly known.} The eGPD was more accurate than the GPD at every threshold up to
$\tau=0.80$ and attained the smallest error overall at a lower threshold than the GPD, which
motivates the low thresholds used in the two applications below.}

\begin{table}[htbp]
\centering
\caption{Effective degrees of freedom {(maximum in brackets)} for smooth terms in {the} GPD for varying {threshold quantile} levels $\tau$. }
\begin{tabular}{lcccc}
\hline
$\tau$&Smooth term & $\sigma(s,t)$ & $\gamma(s,t)$  \\
\hline
0.50&$\tilde{h}(h^{*}_{tp,\ast}(s), h^{*}_{cc,\ast}(t_{cyc}))$ 
& 146.93    (159) & 108.2 (119)  \\

&$h^{*}_{nc,\ast}(mws(s))$ 
& 13.13     (14) & --- (---)  \\

0.60&$\tilde{h}(h^{*}_{tp,\ast}(s), h^{*}_{cc,\ast}(t_{cyc}))$ 
& 143.99    (159) &  103.4 (119)  \\

&$h^{*}_{nc,\ast}(mws(s))$ 
& 13.28     (14) & --- (---)  \\

0.70&$\tilde{h}(h^{*}_{tp,\ast}(s), h^{*}_{cc,\ast}(t_{cyc}))$ 
& 141.52   (159) & 98.88  (119)  \\

&$h^{*}_{nc,\ast}(mws(s))$ 
&  12.80     (14) & --- (---)  \\

0.80&$\tilde{h}(h^{*}_{tp,\ast}(s), h^{*}_{cc,\ast}(t_{cyc}))$ 
& 139.62   (159) & 91.81(119)  \\

&$h^{*}_{nc,\ast}(mws(s))$ 
& 12.65     (14) & --- (---)  \\

0.90&$\tilde{h}(h^{*}_{tp,\ast}(s), h^{*}_{cc,\ast}(t_{cyc}))$ 
&131.65    (159) & 73.59  (119)  \\

&$h^{*}_{nc,\ast}(mws(s))$ 
& 12.07     (14) & --- (---)  \\

0.95&$\tilde{h}(h^{*}_{tp,\ast}(s), h^{*}_{cc,\ast}(t_{cyc}))$ 
& 111.57     (159) & 45.03 (119)  \\

&$h^{*}_{nc,\ast}(mws(s))$ 
& 10.22     (14) & --- (---)  \\

0.97&$\tilde{h}(h^{*}_{tp,\ast}(s), h^{*}_{cc,\ast}(t_{cyc}))$ 
& 85.78    (159) & 11.08(119)  \\

&$h^{*}_{nc,\ast}(mws(s))$ 
& 11.80      (14) & --- (---)  \\

\hline
\end{tabular}\label{tab:EDF-GPD}
\end{table}

\begin{table}[htbp]
\centering
\caption{Effective degrees of freedom {(maximum in brackets)} for smooth terms in {the} eGPD-tlogistic for varying {threshold quantile} levels $\tau$.}
\begin{tabular}{lccccc}
\hline
$\tau$&Smooth term & $\sigma(s,t)$ & $\gamma(s,t)$ &  $\kappa(s,t)$ \\
\hline
0.50&$\tilde{h}(h^{*}_{tp,\ast}(s), h^{*}_{cc,\ast}(t_{cyc}))$ 
& 145.14 (159) & 104.07 (119) & 153.41 (159)  \\ 

&$h^{*}_{nc,\ast}(mws(s))$ 
& 12.88 (14) & --- (---) & --- (---)  \\

0.60&$\tilde{h}(h^{*}_{tp,\ast}(s), h^{*}_{cc,\ast}(t_{cyc}))$ 
& 143.20 (159) & 100.93 (119) & 145.77    (159)  \\

&$h^{*}_{nc,\ast}(mws(s))$ 
& 13.08 (14) & --- (---) & --- (---)   \\

0.70&$\tilde{h}(h^{*}_{tp,\ast}(s), h^{*}_{cc,\ast}(t_{cyc}))$ 
& 153.41 (159) & 93.74 (119) & 92.85 (159)  \\

&$h^{*}_{nc,\ast}(mws(s))$ 
& 13.90(14) & --- (---) & --- (---) \\

0.80&$\tilde{h}(h^{*}_{tp,\ast}(s), h^{*}_{cc,\ast}(t_{cyc}))$ 
& 136.23  (159) & 87.86 (119) & 111.33 (159)  \\

&$h^{*}_{nc,\ast}(mws(s))$ 
& 12.52 (14) & --- (---) & --- (---)  \\

0.90&$\tilde{h}(h^{*}_{tp,\ast}(s), h^{*}_{cc,\ast}(t_{cyc}))$ 
& 130.81  (159) & 72.19 (119) & 25.73 (159)  \\

&$h^{*}_{nc,\ast}(mws(s))$ 
& 11.88 (14) & --- (---) & --- (---) \\

0.95&$\tilde{h}(h^{*}_{tp,\ast}(s), h^{*}_{cc,\ast}(t_{cyc}))$ 
& 113.14 (159) & 56.75 (119) & 1.73 (159)  \\

&$h^{*}_{nc,\ast}(mws(s))$ 
& 10.09 (14) & --- (---) & --- (---)  \\

0.97&$\tilde{h}(h^{*}_{tp,\ast}(s), h^{*}_{cc,\ast}(t_{cyc}))$ 
& 119.19(159) & 6.09 (119) & 0.09(159)  \\

&$h^{*}_{nc,\ast}(mws(s))$ 
& 10.40 (14) & --- (---) & --- (---)  \\

\hline
\end{tabular}\label{tab:EDF-eGPD-tl}
\end{table}









\section{Case studies}\label{real-app}

%

\subsection{Application to U.S.\ wind gusts}\label{sec:application}

In this section, we use the eGPD to model extreme wind gusts over the  United States.
We use the wind gust data and spatio-temporal GAM specification, 
which allows a direct comparison with GPD-based analysis of~\citet{youngman2019generalized} from low to high threshold choices. {In the analysis, we want to observe} whether the eGPD fitted above a lower threshold than is customary for the GPD provides a
better description of the data and how its parameters vary over space and through the year.




The dataset comprises daily maximum wind gust speeds (m\,s$^{-1}$). 
The data 
are sourced from the NCDC Global Surface Summary of the Day (GSOD) database for the period 1997 to 2016. We model gust speeds, rather than sustained wind speeds, because they are more closely associated with damage to buildings and infrastructure. We retain stations only if at least $60\%$ of their daily gust measurements are non-missing; for a few states, such as Florida and Washington, we relax this criterion to $50\%$ to ensure adequate spatial coverage near the study-domain boundary.  The mean wind speed at each station, $\mathrm{mws}(s)$ (m\,s$^{-1}$), is used as a spatial covariate. For more details about the data, we recommend, see, e.g.,~\citet[Sec.~5.1]{youngman2019generalized}. Wind gusts in the United States are generated by several different meteorological mechanisms: extratropical cyclones and downslope winds in the cold season, convective thunderstorms in late spring and summer, and tropical cyclones along the Gulf and Atlantic coasts between June and November. As a result, both the level and shape of the gust distribution vary strongly in space and through the year. This strongly motivates a spatio-temporal model in which all parameters of the considered models vary smoothly with location $s$ and time of year. 


\noindent\textbf{Model specification and fitting.} Let $Z_t(s)$ denote the daily maximum gust at station $s$ on day $t$, and let
$t_{\text{cyc}}$ 
denote the time of year. The analysis proceeds in two steps, as in
Section~\ref{sec:meth}.
For a given threshold quantile $\tau$, the threshold $u_{\tau, t}(s)$ is
estimated by
~\eqref{eq:thresh} with the following specification
\begin{align*}
  u_{\tau, t}(s)        &= \tilde h\bigl(h_{u,\text{tp},60}(s), h_{u,\text{cc},6}(t_{\text{cyc}})\bigr)
                        + h_{u,\text{nc},15}\bigl(\mathrm{mws}(s)\bigr), \\
  \log \psi_{\tau, t}(s) &= \tilde h\bigl(h_{\psi,\text{tp},40}(s), h_{\psi,\text{cc},6}(t_{\text{cyc}})\bigr)
                        + h_{\psi,\text{nc},15}\bigl(\mathrm{mws}(s)\bigr),
\end{align*}
where $h_{\cdot,\text{tp},D}$, $h_{\cdot,\text{cc},D}$ and $h_{\cdot,\text{nc},D}$ denote thin plate,
cyclic cubic, and natural cubic regression splines with basis dimension $D$, and $\tilde h$ denotes
their tensor product. The cyclic spline ensures that the seasonal cycle is continuous between
31 December and 1 January. 

The exceedances $Z_t(s) - u_{\tau, t}(s)$ for $Z_t(s) > u_{\tau, t}(s)$ are
modelled by the GPD and by the eGPD with the following form
\begin{align*}
  \log \sigma_t(s)  &= \tilde h\bigl(h_{\sigma,\text{tp},40}(s), h_{\sigma,\text{cc},5}(t_{\text{cyc}})\bigr)
                      + h_{\sigma,\text{nc},15}\bigl(\mathrm{mws}(s)\bigr), \\
  \gamma_t(s)          &= \tilde h\bigl(h_{\gamma,\text{tp},30}(s), h_{\gamma,\text{cc},5}(t_{\text{cyc}})\bigr), \\
  \log \kappa_t(s)  &= \tilde h\bigl(h_{\kappa,\text{tp},40}(s), h_{\kappa,\text{cc},5}(t_{\text{cyc}})\bigr),
\end{align*}
where the $\log \kappa_t(s) $ applies only to the eGPD specification. 

Besides the truncated logistic generator proposed in Section~\ref{egpd-logis} (eGPD-tlogistic), we also fit the
eGPD with three existing generators, i.e., the power generator $K_W(w;\kappa) = w^\kappa$
(eGPD-power; \citealp{papastathopoulos2013extended, naveau2016modeling}), and the truncated beta and truncated
normal generators (eGPD-tbeta and eGPD-tnormal; \citealp{gamet2022flexible}). For the truncated
logistic generator, $\kappa \to 0$ gives a uniform generator and hence the GPD, so $\kappa_t(s)$
measures how far the distribution of the excesses near the threshold departs from the GPD; large
values of $\kappa$ put less mass on small excesses than the GPD does.
{All models are fitted by the procedure of Section~\ref{sec:meth}:} the GPD with the \texttt{evgam} package
\citep{youngman2020evgam}, and {the} eGPD families 
{with the} \texttt{egpd} package~\citep{AhmadFrost_egpd}\footnote{\url{https://github.com/sdwfrost/egpd}}, which has similar functionality to \texttt{evgam}. The eGPD-tlogistic implementation is currently not available in \texttt{egpd} families and will be included in an upcoming update of the package.
To study the effect of the threshold, all models are fitted
for $\tau \in \{0.50, 0.60, 0.70, 0.80, 0.90, 0.95, 0.97\}$. 


Since the GPD and all eGPD variants are fitted to the same exceedances for a given $\tau$, they
can be compared {by $\Delta\mathrm{AIC}_m=\mathrm{AIC}_m-\min_{m'}\mathrm{AIC}_{m'}$}, {computed separately for each $\tau$} and the best model has $\Delta\mathrm{AIC}=0$. 
Figure~\ref{fig:DAIC} shows $\Delta\mathrm{AIC}$ for the five models. At the lowest threshold, $\tau = 0.50$,
the differences are seen to be very large. The GPD has $\Delta\mathrm{AIC} =5{,}294$, eGPD-power and
eGPD-tbeta about $2{,}422$ and $2{,}179$, and eGPD-tnormal about $900$, whereas eGPD-tlogistic
attains the smallest AIC. The eGPD-tlogistic remains the best model for all thresholds below 
$\tau =0.90$, and the GPD remains the least effective, with $\Delta\mathrm{AIC} =3{,}247$ at
$\tau = 0.60$ and about $1{,}051$--$1{,}273$ at $\tau = 0.70$ and $0.80$. The existing eGPD
bulk generators improve considerably on the GPD but are still clearly inferior to the truncated
logistic generator at these thresholds; eGPD-tnormal is closest, with
$\Delta\mathrm{AIC} = 95.0$ at $\tau = 0.60$. 
As $\tau$ increases, the differences between the models shrink rapidly. For $\tau \ge 0.90$, all
$\Delta\mathrm{AIC}$ values are below about $250$, and eGPD-power has a slightly smaller AIC
than eGPD-tlogistic. At $\tau = 0.95$ and $0.97$, the five models are almost indistinguishable.

These results agree with the simulation study and with the construction of the eGPD. At high
thresholds, the exceedances are close to their GPD limit, so the additional parameter $\kappa$
brings little improvement, and the generators, which all share the GPD upper tail, give similar
fits. At low thresholds the exceedances include a large part of the bulk of the gust distribution,
which the GPD cannot describe, and the flexibility of the generator near the threshold becomes
decisive. Among the generators considered, the truncated logistic generator describes this part of
the distribution best by a wide margin. Hence, the eGPD-tlogistic allows a much lower threshold
to be used. For instance, at $\tau = 0.80$, it uses more than six times as many exceedances as the GPD at
$\tau = 0.97$.
\begin{figure}
    \centering
\includegraphics[width=0.80\linewidth, height=0.50\linewidth]{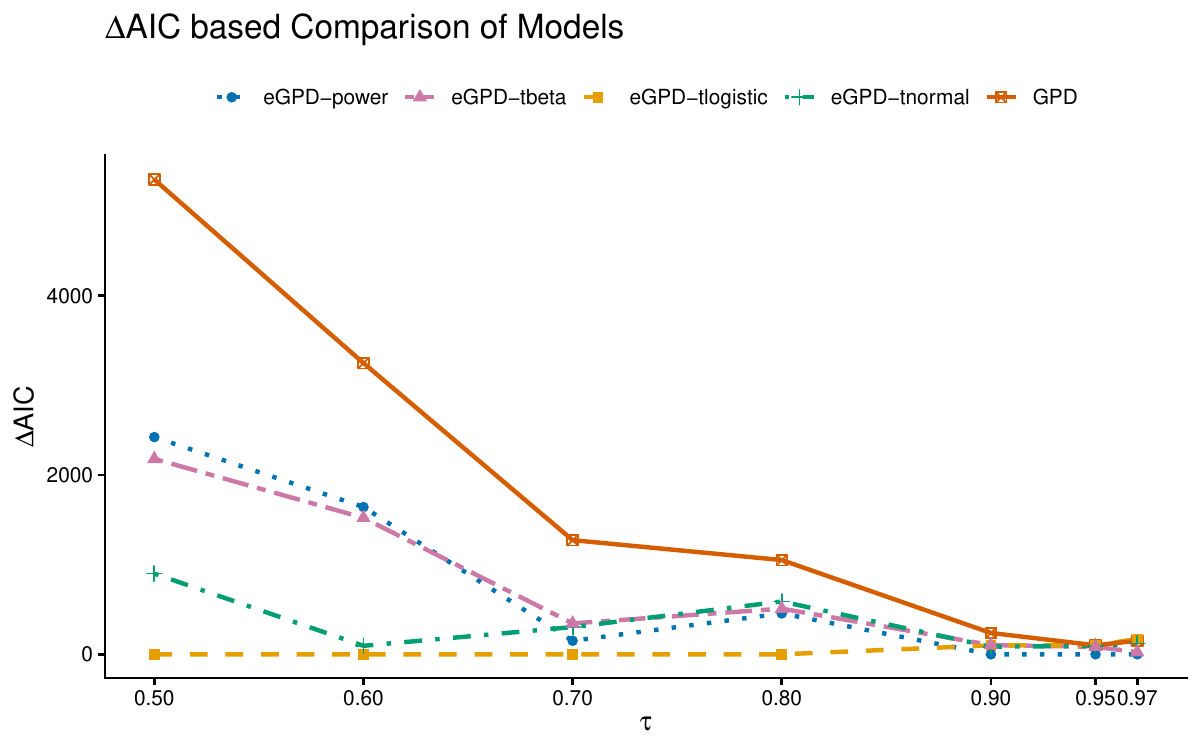
}
    \caption{{$\Delta\mathrm{AIC}$ of the GPD and the four eGPDs relative to the best model at each threshold quantile $\tau$.}}
    \label{fig:DAIC}
\end{figure}
Tables~\ref{tab:EDF-GPD} and~\ref{tab:EDF-eGPD-tl} give the edf of the smooth terms of the GPD and
the eGPD-tlogistic for each threshold; the corresponding results for the other models are
given in Tables~\ref{tab:EDF-power}--\ref{tab:EDF-beta} of the Supplementary Material. All edfs are below their maximum
possible values, which indicates that the chosen basis dimensions are large enough. For both models, the edfs of $\sigma_{t}(s)$ and $\gamma_{t}(s)$ {generally} decrease as $\tau$ increases. This was
expected, as with fewer exceedances, the penalized likelihood supports less spatio-temporal structure. The decrease is most marked for the shape parameter; for the GPD, the edf of
$\gamma_{t}(s)$ falls from $108.2$ at $\tau = 0.50$ to $11.1$ at $\tau = 0.97$.
The edf of $\kappa_{t}(s)$ in the eGPD-tlogistic is particularly informative. It is high for
$\tau \le 0.80$ (between $93$ and $153$), showing that the departure of the excess distribution
from the GPD near the threshold varies substantially over space and through the year. For
$\tau \ge 0.90$ it drops sharply to $25.7$, $1.7$ and $0.1$ at $\tau = 0.90$, $0.95$ and $0.97$.
Thus, at high thresholds $\kappa_{t}(s)$ is effectively shrunk to a constant, and the eGPD-tlogistic
behaves like a GPD{, consistent with the small} $\Delta\mathrm{AIC}$ differences in Figure~\ref{fig:DAIC}. {This is the
behaviour predicted by Corollary~\ref{cor:kappa-tau}: from $\tau=0.80$ to $\tau=0.97$ the bulk parameter
should fall at least by the factor $0.15$, that is, from at most about $3.5$ (Figure~\ref{fig:kappa-tl-tau80}) to below
about $0.3$ everywhere.} The
eGPD-tnormal shows similar behavior (edf of $\kappa$ about $2$ for $\tau \ge 0.90$). 
Further, the {QQ plots at exponential scale 
for {twelve randomly selected} stations in Figure~\ref{fig:qq-tl-tau80} are used to assess the fit of the nonstationary eGPD-tlogistic. All stations show an adequate fit and indicate that the eGPD-tlogistic model captures the body of the exceedance distribution well, even {at this low threshold}.  Minor departures occur only in the upper
tail, involving a few of the largest observations, with no systematic
direction across stations.
\begin{figure}
    \centering
\includegraphics[width=1\linewidth, height=0.80\linewidth]{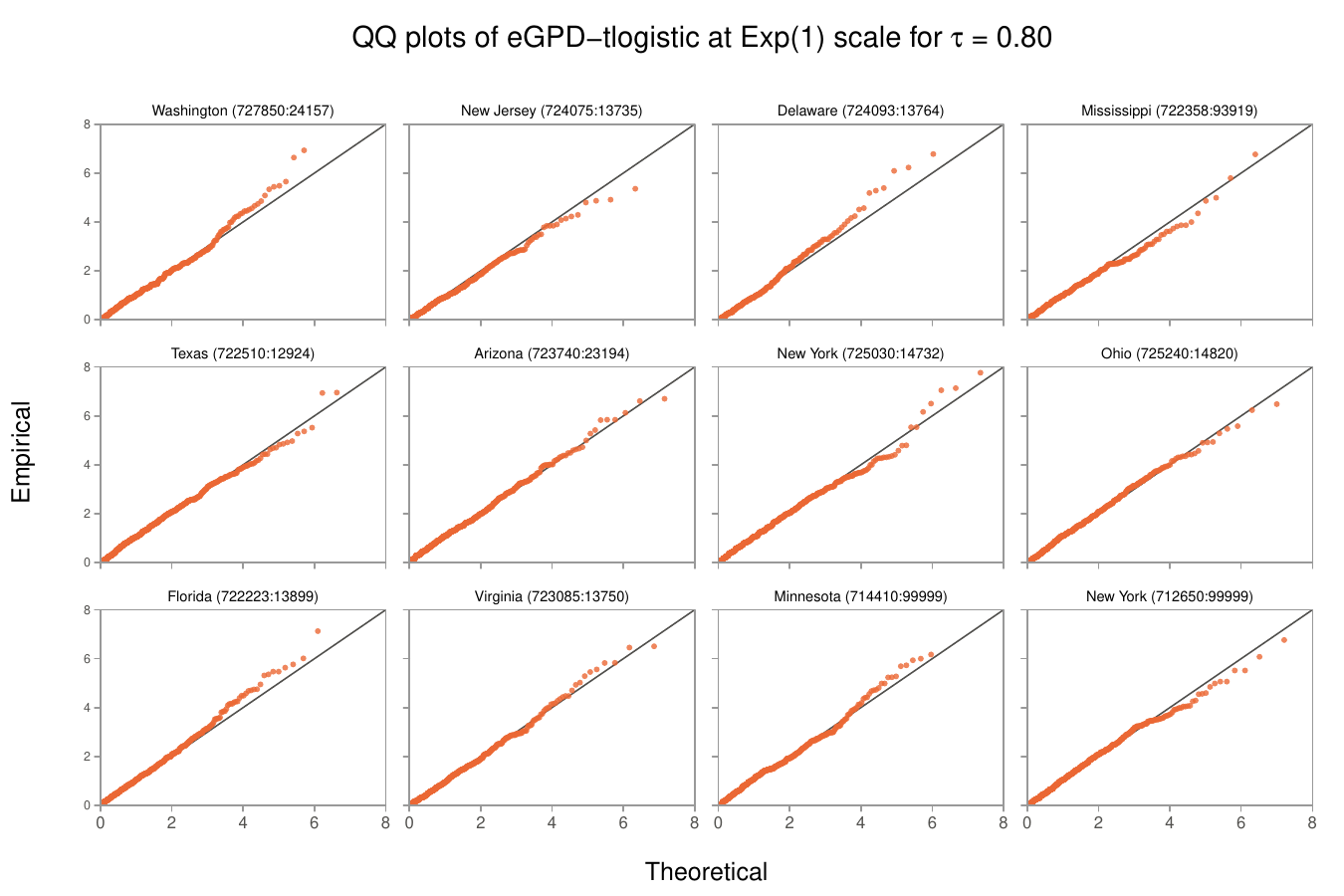}

    \caption{QQ plots of the fitted eGPD-tlogistic on the unit exponential scale at twelve {randomly selected} stations for {the threshold} quantile level $\tau=0.80$. 
    }
    \label{fig:qq-tl-tau80}
\end{figure}

We now describe the estimates from the eGPD-tlogistic with $\tau = 0.80$, the highest threshold
at which this model is clearly preferred to all others. Figures~\ref{fig:thresh-tau80}--\ref{fig:kappa-tl-tau80} show the estimated threshold and eGPD parameters on the tenth day of each month.

 \begin{figure}
  \centering

  \includegraphics[width=1\linewidth, height=0.60\linewidth]{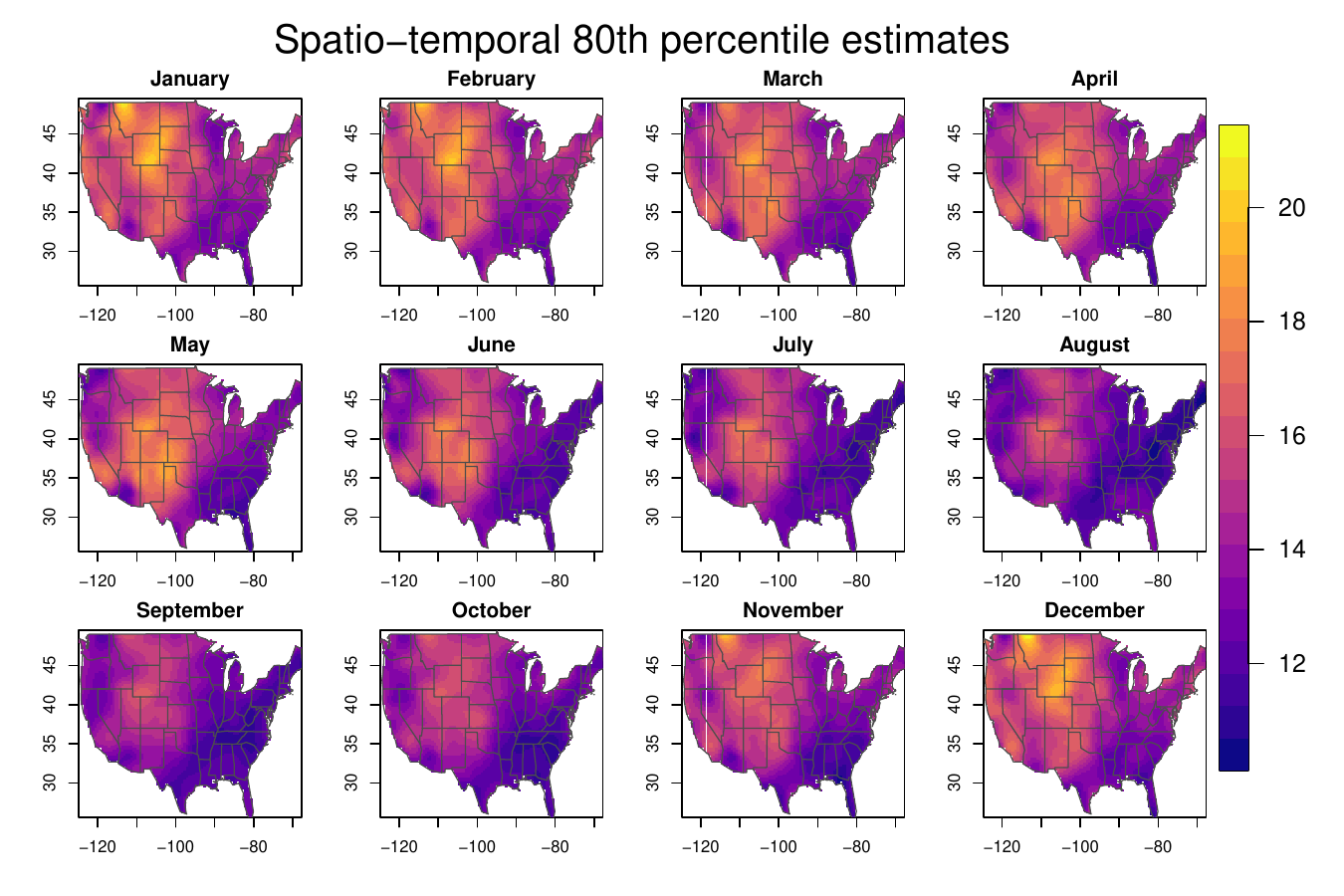}
    \caption{Spatio-temporal estimate of the threshold for a fixed quantile level $\tau=0.80$ }
    \label{fig:thresh-tau80}

  \vspace{0.5cm}

  \includegraphics[width=1\linewidth, height=0.60\linewidth]{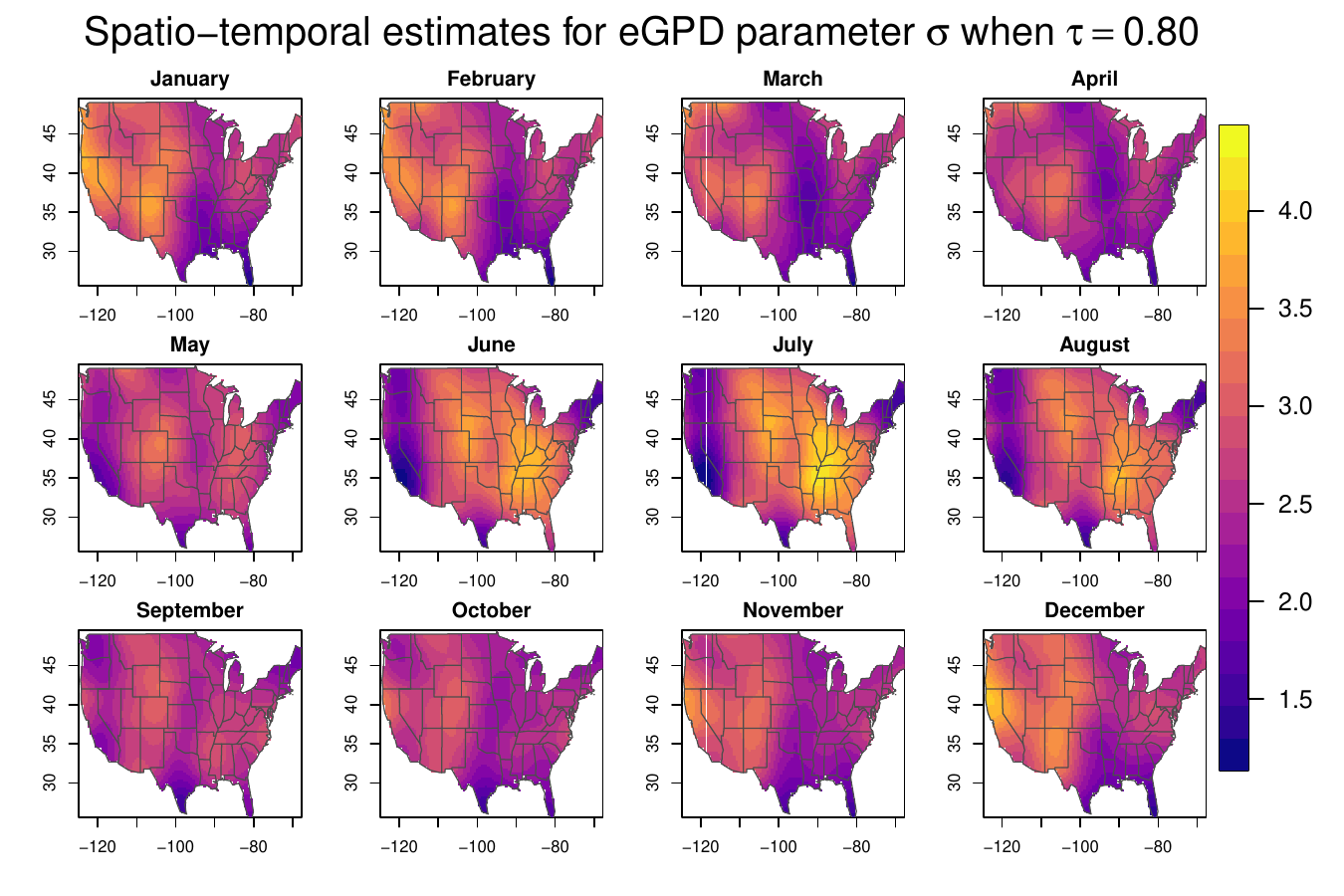}
    \caption{Spatio-temporal estimate for the scale parameter of eGPD-tlogistic at a fixed quantile level $\tau=0.80$.  }
    \label{fig:sigma-tl-tau80}

\end{figure}

 The estimated 80th percentile $u_{0.80, t}(s)$ (Figure~\ref{fig:thresh-tau80}) ranges from about $11$ to $21$\,m\,s$^{-1}$. The highest values occur in winter (November to February) over the northern Rocky Mountain states and the adjacent High Plains, particularly Wyoming and Montana, where downslope winds and strong pressure gradients are common. In spring and early summer
(April to June) larger values extend over the Great Plains, whereas the smaller values, about
$11$--$12$\,m\,s$^{-1}$ occur over the southeastern and eastern US and the Pacific
Northwest in late summer (July to September). The winter maximum east of the Rocky Mountains and
the late-summer minima in the Northeast and Northwest agree with the 97th percentile estimates of
\citet{youngman2019generalized}, which are naturally at a higher level (about $15$--$30$\,m\,s$^{-1}$). 

The eGPD scale $\sigma_{t}(s)$ (Figure~\ref{fig:sigma-tl-tau80}) varies between about $1$ and
$4.5$\,m\,s$^{-1}$ and shows a clear east--west contrast that reverses through the year. From
November to April the scale is largest over the West and Southwest, including California and
the Great Basin, and smallest over the Southeast and Florida. From June to August the largest
values, around $4$\,m\,s$^{-1}$, are found over the Southeast and the Ohio and Tennessee valleys,
while the scale is smallest along the California coast. Summer maximum in the East coincides
with the season of convective thunderstorms and, later, tropical cyclones, which produce large
variability in gust speeds above the threshold. 

\begin{figure}[t]
    \centering
\includegraphics[width=1\linewidth, height=0.60\linewidth]{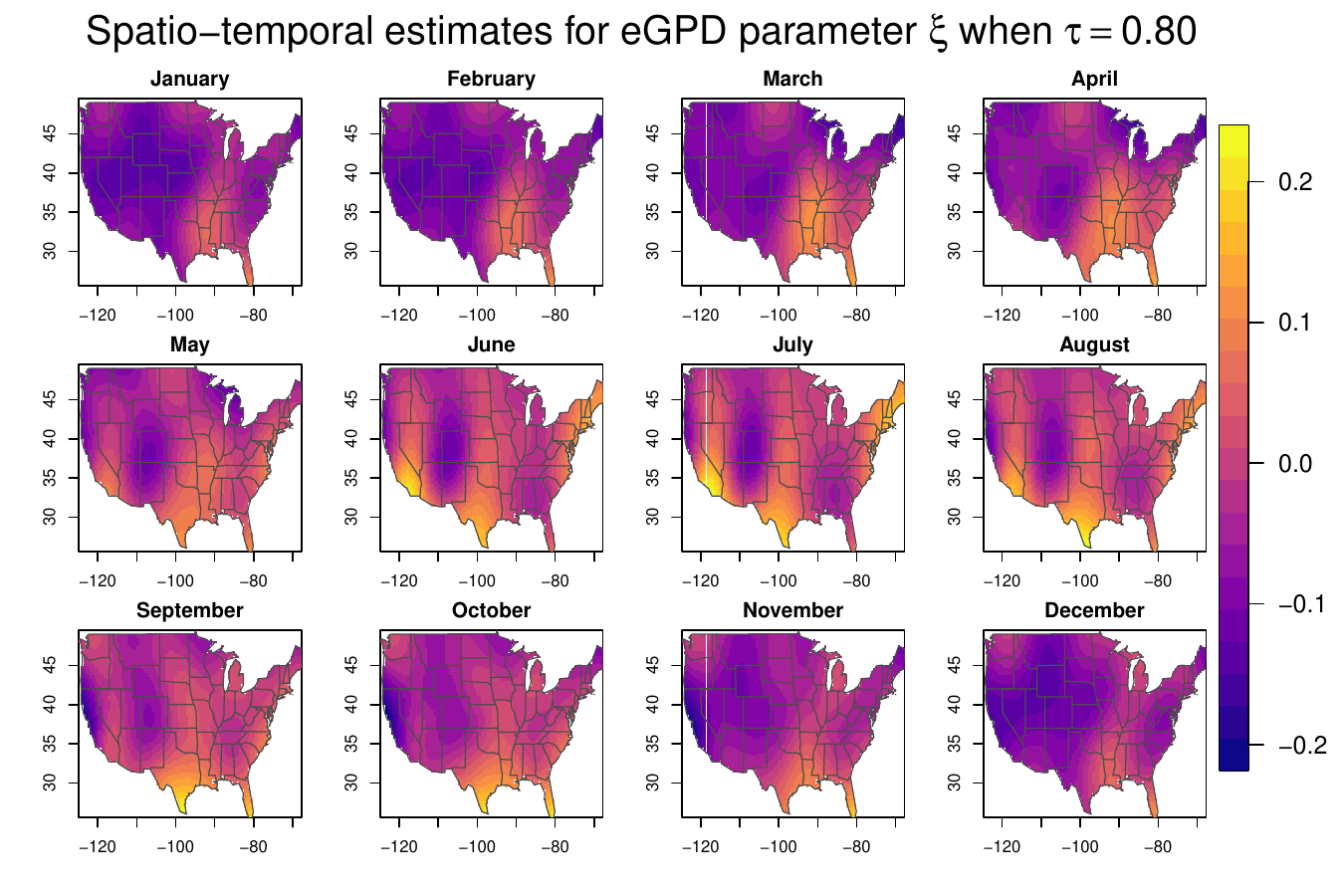}
    \caption{Spatio-temporal estimate for the shape parameter of eGPD-tlogistic at a fixed quantile level $\tau=0.80$.  }
    \label{fig:shape-tl-tau80}
\end{figure}

\begin{figure}
    \centering
\includegraphics[width=1\linewidth, height=0.60\linewidth]{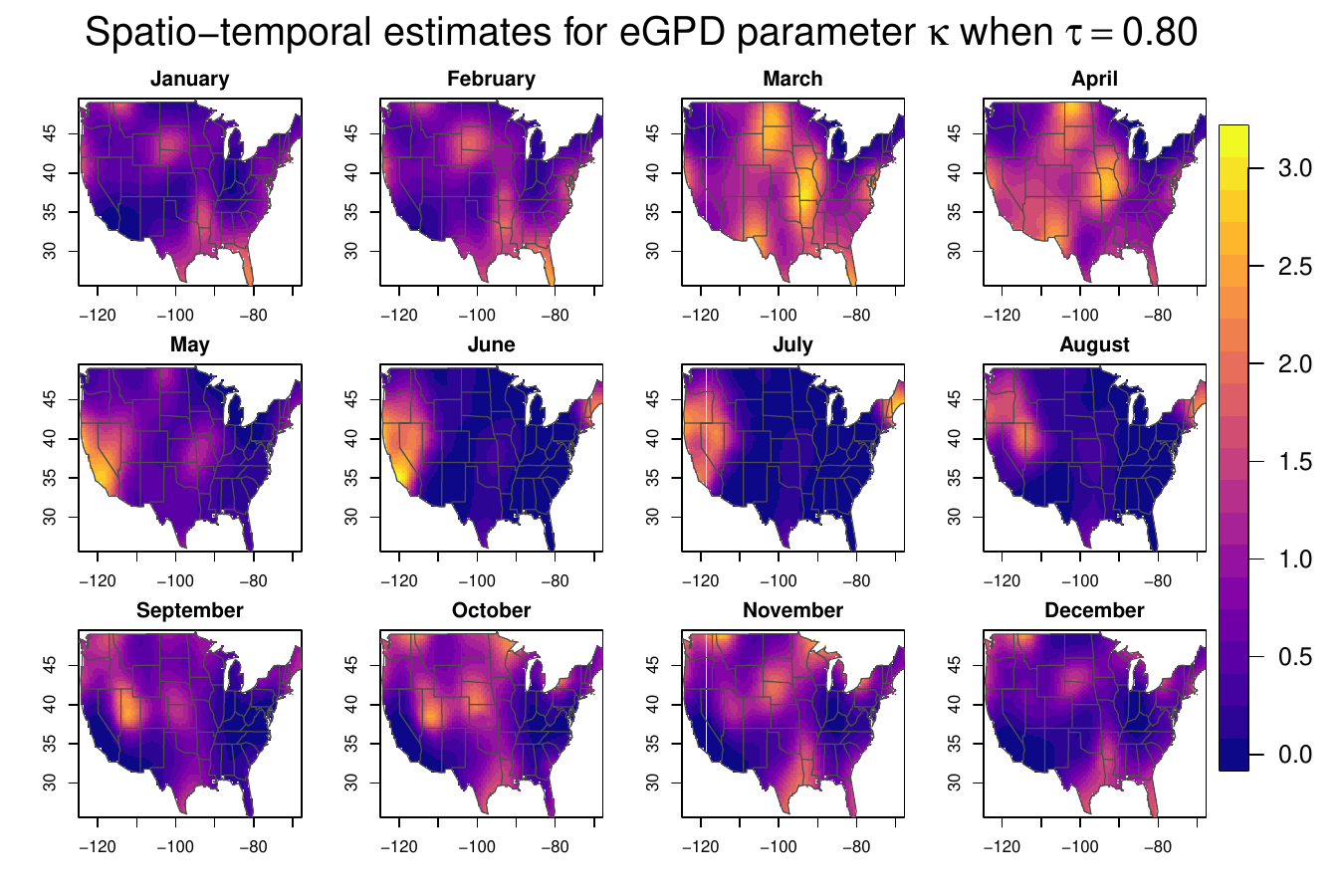}
    \caption{ Spatio-temporal estimate for the bulk parameter {$\kappa_t(s)$} of eGPD-tlogistic at a fixed quantile level $\tau=0.80$. }
    \label{fig:kappa-tl-tau80}
\end{figure}

The shape parameter $\gamma_t(s)$ (Figure~\ref{fig:shape-tl-tau80}) lies between about $-0.23$ and
$0.25$. Negative values indicate a bounded upper tail, dominating over the interior West and the
northern Plains, particularly in winter. Positive values occur in the Southeast and Florida in
spring, over southern California and Arizona in summer, along the Texas and Gulf coasts and in
Florida from August to October, and along the Northeast coast in summer. The positive values in
the Southeast and along the Gulf coast in late summer and autumn coincide with the peak of the
hurricane season and are consistent with heavier tails due to tropical cyclones. 



The parameter $\kappa_t(s)$ (Figure~\ref{fig:kappa-tl-tau80}) ranges from about $0$ to $3.5$
and shows where, and when, the distribution of the excesses departs from the GPD. Over large
parts of the eastern and southeastern United States, and over the Southwest,  $\kappa$ is close to
zero in summer (June to August). This means that eGPD is close to a GPD there even at $\tau = 0.80$.
Large values ($2$--$3.5$) occur over California and Nevada between May and October, over the central
Plains and the upper Midwest in March and April, over Florida in winter and along the Northeast
coast in early summer. In these regions and seasons, small excesses are less frequent than the
GPD implies, and a GPD fitted at $\tau = 0.80$ would be misspecified. The strong spatial and
seasonal variation of $\kappa_t(s)$ also explains its high edf at this threshold (Table~\ref{tab:EDF-eGPD-tl}), and it
shows that a single, global value of $\kappa$ would not be adequate for these data.

Figure~\ref{fig:rl_egpd_real} shows the eGPD-tlogistic estimates of the 10-, 50- and 100-year return levels of daily maximum wind gusts. At the 10-year level, the return levels are mostly in the range {28--35}\,m\,s$^{-1}$ and vary very little in space with slightly higher values over the Great Plains and the northern Rockies. The same spatial pattern is evident as the return level increases, though it becomes more pronounced. This indicates that the regional ordering is stable {across return periods, while the differences between regions grow with the return period}. At the 100-year level, the highest return-level estimates occur at {45--48}\,m\,s$^{-1}$ east of the Rocky Mountains, running from southern Texas through Oklahoma, Kansas, and Nebraska to the Dakotas. This region is most frequently impacted by severe convective storms (thunderstorm outflows, derechos, and tornadoes), which produce the most extreme gusts~\citep{james2017unified}. Return levels are also higher along the mid-Atlantic coast and in southern Florida{, consistent with exposure to tropical cyclones and coastal storms~\citep{feehan2024ecosystem}, and in Montana}. The lowest return levels (around {30--34}\,m\,s$^{-1}$ at the 100-year level) occur along the Pacific coast, in the Great Basin, around the Great Lakes, and in the interior Northeast and the Appalachians, where extreme gusts are predominantly driven by synoptic-scale systems or are reduced by sheltering topography.

\begin{figure}[t]
  \centering
  \includegraphics[width=\textwidth]{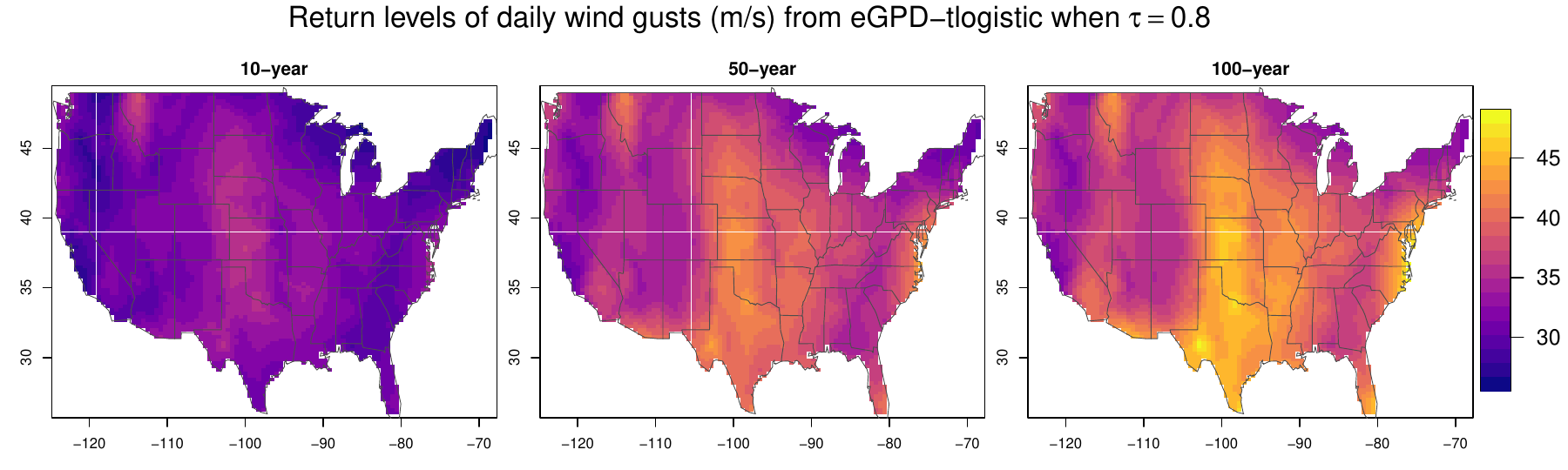} 
  \caption{Estimated 10-, 50- and 100-year return levels (m/s) of daily maximum
  US wind gusts from the eGPD-tlogistic fitted above the $\tau = 0.80$ quantile threshold.
  }
  \label{fig:rl_egpd_real}
\end{figure}

\subsection{Hourly precipitation data from {Western} Norway}\label{sec:application_norway}



Our second application uses hourly precipitation observations from the station network of the Norwegian Meteorological Institute, retrieved through the Frost API (\url{https://frost.met.no}). 
The variable is the accumulated precipitation over the preceding hour (Frost element \texttt{sum(precipitation\_amount PT1H)}), recorded in mm with a resolution of 0.1~mm. We consider Western Norway (Vestlandet) as the study region and  
stations were selected using the county attribute in the Frost station metadata. Every station in the region with an hourly precipitation series between 1~January~2010 and 31~December~2022 was retrieved. The region has one of the steepest precipitation {gradients} in Europe.  The coastline of the region faces the predominant south-westerly flow from the North Atlantic, and the terrain rises from sea level to more than 1500\,m within a few tens of kilometers, cut by long, deep fjords such as the Sognefjord and the Hardangerfjord. This complex topography makes the region well suited to studying how the intensity of hourly precipitation varies in space.

We restrict the analysis to the summer months, June to August. In summer, intense hourly precipitation is mostly convective or produced by convection embedded in weather systems. Summer has a distinct daily cycle and drives short-duration flooding and stormwater problems. We exclude other seasons to avoid mixing different precipitation-generating mechanisms in one distribution. It also avoids the undercatch of solid precipitation by gauges in winter. To ensure a minimum record length, only stations with at least 3000 valid summer hours 
were retained. The final data set consists of $162$ stations with {$2{,}023{,}512$} valid summer hours in total. Station elevations range from $1$ to {$1294$}\,m.
Figure~\ref{fig:study-region-norway} shows the station network, and the stations shown in circles were chosen randomly and will be used later for model validation.
\begin{figure}
    \centering
\includegraphics[width=1\linewidth, height=0.50\linewidth]{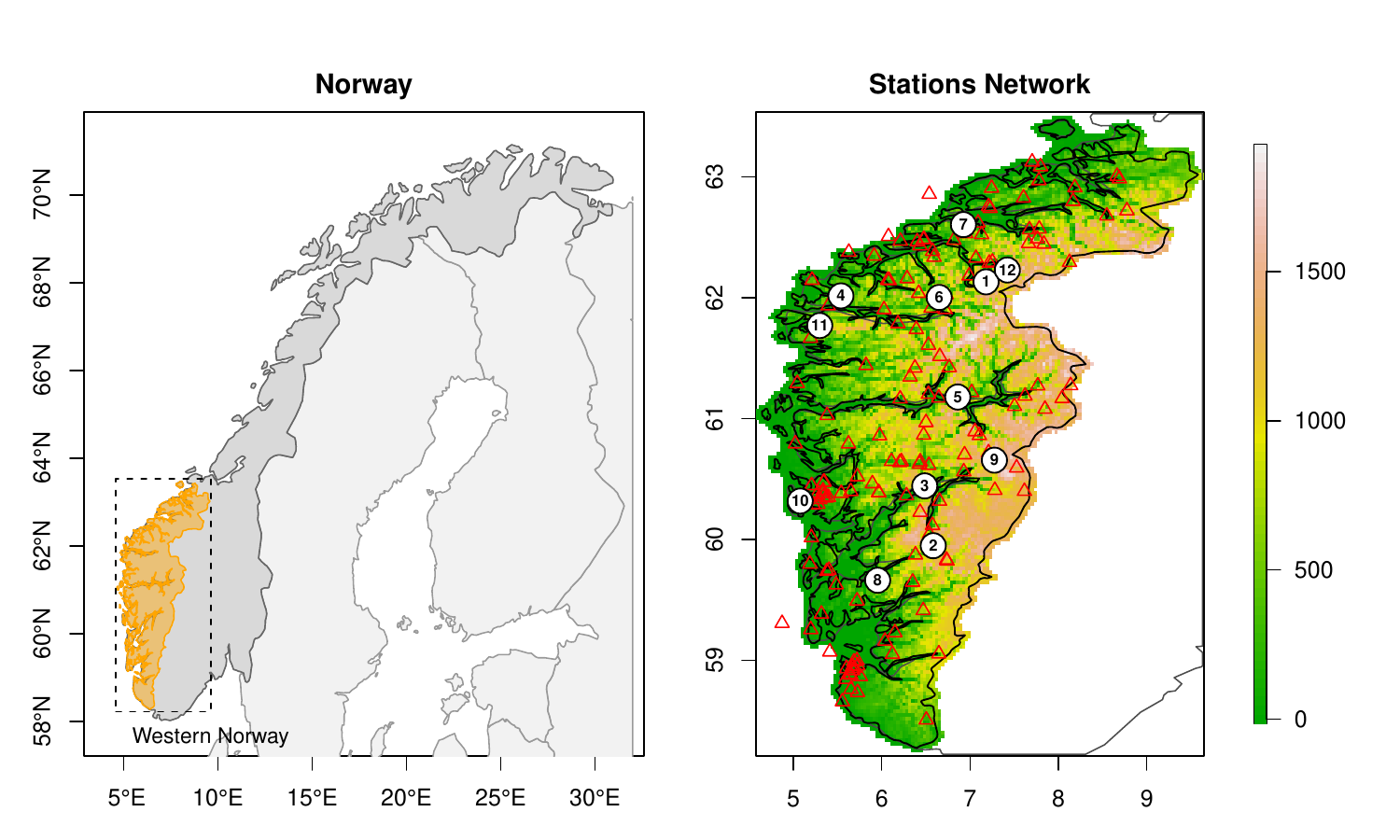}
\caption{Study region and station network. Location of the study area, Western Norway, highlighted in orange (left). Topography of Western Norway (elevation in m a.s.l.; colour scale) and the observed station network (right). The numbered white circles (1--12) indicate the randomly selected locations used for validation.}
    \label{fig:study-region-norway}
\end{figure}
Meteorological covariates such as temperature, humidity, wind speed, and sea-level pressure are measured at only a small subset of the precipitation stations, and the series are often incomplete. To avoid losing most of the network, the models therefore use only covariates that are available everywhere. These are the station coordinates and elevation, the day of the year, and the hour of the day. 
The hour of the day is converted from UTC to local solar time,
$
  h = (\text{hour}_{\text{UTC}} + \text{lon}/15) \bmod 24,
$
so that the daily cycle is comparable across stations. {It enters the model} through the pair $\{\sin(2\pi h/24), \cos(2\pi h/24)\}$, which keeps the daily cycle continuous from 23 to 0~h.

Excesses are defined for all hours with respect to a fixed low threshold of $u = 0.5$~mm{, a low threshold for hourly precipitation also used by~\citet{naveau2016modeling}} as the censoring level for the likelihood. 
Hourly precipitation is strongly time-dependent, since a single storm usually produces several consecutive wet hours. To obtain approximately independent observations, the exceedances were declustered with the runs method separately at each station. Exceedances separated by more than $r = 3$~hours are assigned to different clusters, and only the largest exceedance of each cluster (the storm peak) is kept.



\noindent\textbf{Model specification and fitting.} To model the {declustered storm peaks} by the GPD and by the eGPD, we {use} the following {specification of the predictors \eqref{eq:links}}
\begin{align*}
  \log \sigma_t(s) &= \tilde h\bigl(h_{\sigma,\text{tp},20}(s), h_{\sigma,\text{nc},5}(d_t)\bigr)
                    + h_{\sigma,\text{nc},8}\bigl(\mathrm{elev}(s)\bigr)
                    + \beta_1 \sin\!\left(\frac{2\pi h_t}{24}\right)
                    + \beta_2 \cos\!\left(\frac{2\pi h_t}{24}\right), \\
  \gamma_t(s)         &= \tilde h\bigl(h_{\gamma,\text{tp},10}(s), h_{\gamma,\text{nc},5}(d_t)\bigr), \\
  \log \kappa_t(s) &= h_{\kappa,\text{tp},10}(s)
                    + {\delta_1} \sin\!\left(\frac{2\pi h_t}{24}\right)
                    + {\delta_2} \cos\!\left(\frac{2\pi h_t}{24}\right),
\end{align*}
where $h_{\cdot,\text{tp},D}$ and $h_{\cdot,\text{nc},D}$ denote thin plate and natural
cubic regression splines with basis dimension $D$, $\tilde h$ denotes their tensor
product, and the spatial splines are functions of the station coordinates (longitude,
latitude). The equation for $\log \kappa_t(s)$ applies to the eGPD only. The tensor
products in the scale and shape allow the spatial pattern of the storm peaks to change
through the summer, for instance, a different seasonal timing of intense precipitation on
the coast and in the interior. Since only summer data are used, the day of the year
enters through an ordinary (non-cyclic) spline, in contrast to the cyclic spline used
for the full-year wind gust data. The daily cycle enters the scale and the {bulk}
parameter through the sine--cosine pairs, which keep the effect continuous between 23
and 0~h. The {bulk} parameter is given a simpler structure than the scale and shape,
because for the  eGPD-tlogistic it is only weakly identified when the distribution of
the excesses is close to a GPD.



We fitted the GPD and the eGPD-tlogistic, eGPD-power, eGPD-tbeta, and eGPD-tnormal with the above specification. All eGPD models achieve substantially lower AIC values than the GPD, while their AIC values are {very} close to one another. The corresponding AIC differences, defined as $\Delta\mathrm{AIC} = \mathrm{AIC}(\mathrm{GPD}) - \mathrm{AIC}(\mathrm{eGPD})$, are 628.477, 627.931, 627.741, and 627.821, respectively.
{The bulk parameter thus improves the fit substantially, whereas the four generators are practically indistinguishable for these data. We report results for the eGPD-tlogistic, whose bulk parameter has the interpretation of Section~\ref{egpd-logis} and is consistent across thresholds (Proposition~\ref{prop:stability}).}

Table~\ref{tab:EDF-norway} gives the effective degrees of freedom of the smooth terms of
the eGPD-tlogistic. The tensor product of space and day of the year uses 61.31 of its 99 degrees
of freedom for the scale, about {60\%} of its maximum flexibility. The precipitation intensity thus has a stronger spatial structure that changes through the summer. For the shape,
the tensor product uses only 18.98 of 49 degrees of freedom. The heaviness of the
upper tail varies in space and season, but much more smoothly than the scale, as
expected for a parameter that is informed only by the largest observations. The elevation effect is nearly linear (edf = 1.33) and Figure~\ref{fig:egpd-smooths-norway} indicates that, once the spatial and seasonal pattern is accounted for, storm-peak intensity increases gradually with height. More complex shapes are not supported by the data, partly because few stations lie above 800 m and partly because the space–season term already captures most of the large-scale variation linked to elevation.
The spatial term for the {bulk} parameter uses 5.59 of 9 degrees of freedom,
a moderate and smooth spatial variation, consistent with $\kappa$ being harder to
estimate than the scale and the shape. None of the terms reach their maximum degrees of
freedom, so the chosen basis dimensions are large enough.

\begin{table}[htbp]
\centering
\caption{Effective degrees of freedom (maximum degrees of freedom in brackets) for the
smooth terms of the {eGPD-tlogistic} fitted to the declustered summer storm peaks in
Western Norway, $u = 0.5$~mm. A dash means that the term is not included for that
parameter.}
\begin{tabular}{lccc}
\hline
Smooth term & $\sigma(s,t)$ & $\gamma(s,t)$ & $\kappa(s,t)$ \\
\hline
$\tilde{h}(h^{*}_{tp,\ast}(s), h^{*}_{nc,\ast}(d_t))$
     & 61.31 (99) & 18.98     (49) & --- \\
$h^{*}_{nc,\ast}(\mathrm{elev}(s))$
     & 1.33 (7)    & ---         & --- \\
$h^{*}_{tp,\ast}(s)$
     & ---         & ---         & 5.59 (9) \\
\hline
\end{tabular}\label{tab:EDF-norway}
\end{table}
\begin{figure}[t]
  \centering
  \includegraphics[width=0.55\linewidth, height=0.45\linewidth]{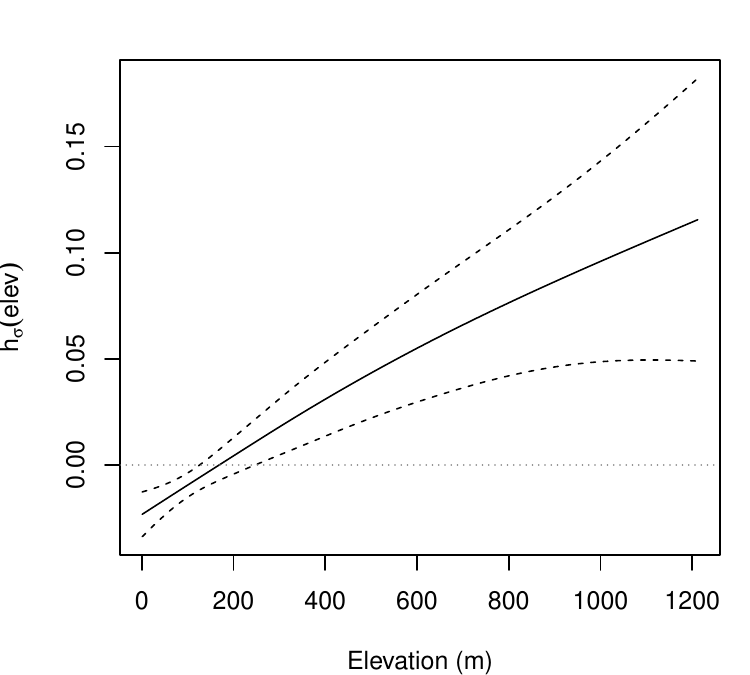}
  \caption{Estimated elevation effect on the log-scale of the {eGPD-tlogistic} for the
  declustered summer storm peaks, with pointwise 95\% confidence bands. The effect is
  nearly linear (edf $= 1.33$) and increases the scale by about 15\% between sea level
  and 1200~m; the bands widen above about 800~m, where few stations are available.}
  \label{fig:egpd-smooths-norway}
\end{figure}


Figure~\ref{fig:egpd-maps-norway} shows the estimated parameters for 29~July at 15:00
local solar time. The scale parameter varies substantially from the coast to the
interior (Figure~\ref{fig:egpd-maps-norway}, left). It is largest along the southern
coast of Rogaland, at approximately 2.3--2.5~mm, and remains high along the outer coast
of Hordaland, at around 1.8--2.0~mm. It decreases to approximately 1.0~mm in the inner
fjord districts and towards the mountains in the east, and is moderate, at around
1.2--1.5~mm, in M{\o}re og Romsdal. The scale parameter on the outer coast, which faces
the prevailing south-westerly winds from the North Atlantic, is thus about twice as
large as in the interior. This spatial pattern is consistent with the orographic setting
of the region. The humid south-westerly air masses release much of their moisture as they
are lifted over the coastal terrain so that the inner fjord districts and the eastern
{mountains lie in a rain shadow and receive less intense storm peaks.}
The scale parameter also has a modest but significant daily cycle. 
With the estimates $\hat\beta_1 = -0.02$
and $\hat\beta_2 = -0.02$, the scale reaches its maximum at about 14.5 local solar time
and its minimum at about 2.5~h. The scale of storm peaks in the afternoon is thus about
6\% larger than at night (ratio of maximum to minimum $1.06$), consistent with a
contribution of afternoon convection to summer precipitation extremes.
 \begin{figure}
  \centering
  \includegraphics[width=\linewidth]{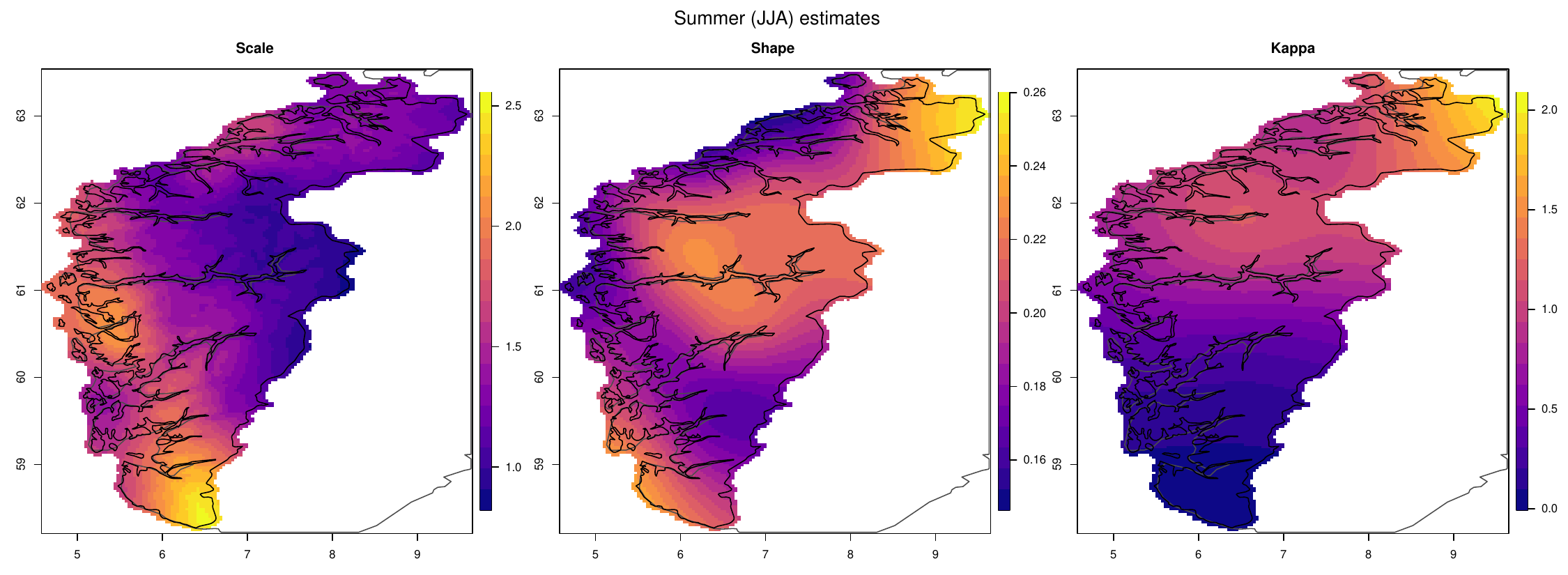}
  \caption{Spatio-temporal parameter estimates of the fitted eGPD-tlogistic
  on 29~July at 15 local solar time: scale
  $\hat\sigma(s)$ (left), shape $\hat\gamma(s)$ (middle), and {bulk} parameter
  $\hat\kappa(s)$ (right).
  }
  \label{fig:egpd-maps-norway}

  \vspace{0.5cm}

  \includegraphics[width=\linewidth]{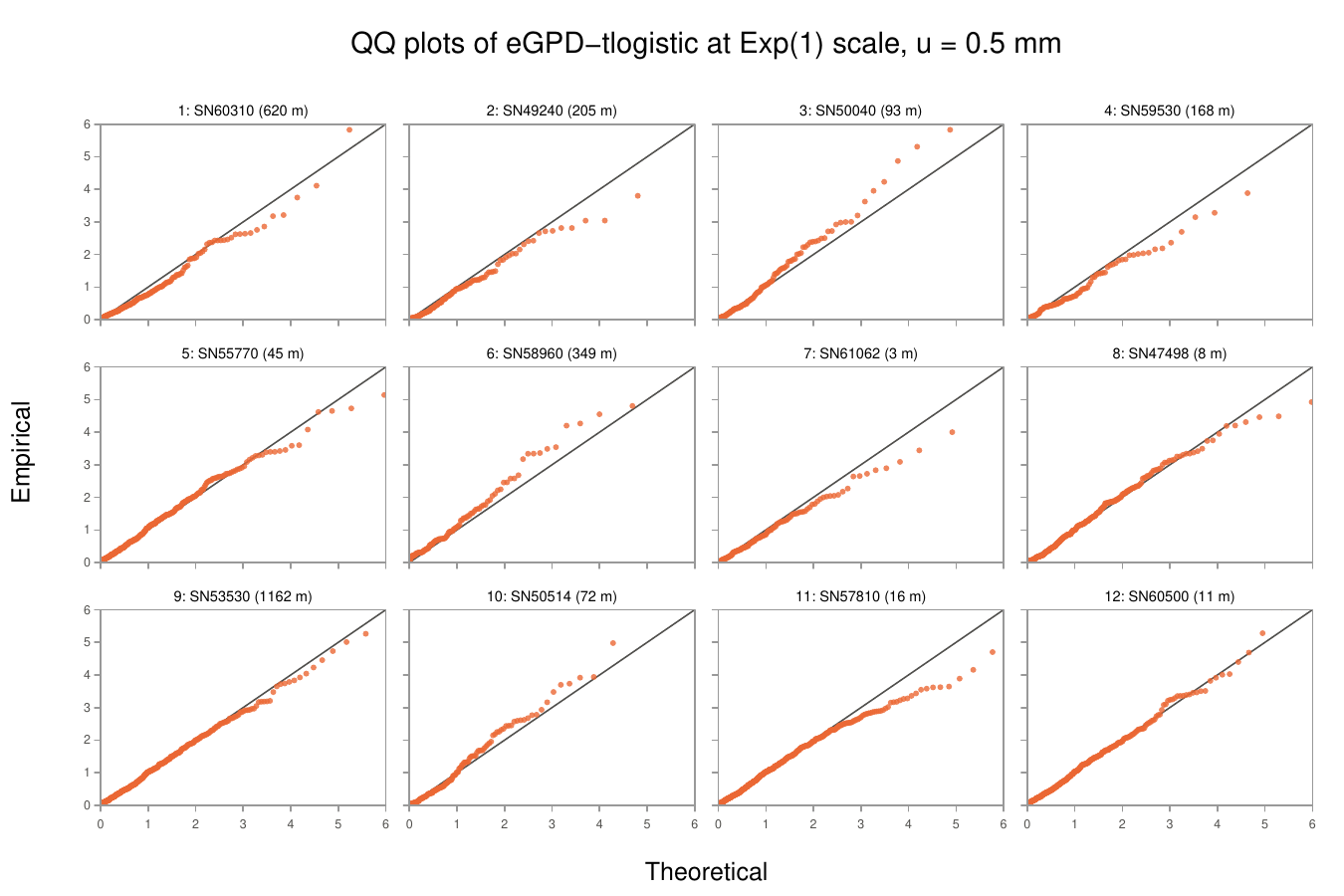}
  \caption{QQ plots of the declustered summer storm peaks on the standard exponential
  scale under the fitted {eGPD-tlogistic}, at the twelve validation stations shown in
  Figure~\ref{fig:study-region-norway} (station elevation in brackets).}
  \label{fig:qq-norway}
\end{figure}
The shape parameter is positive everywhere (Figure~\ref{fig:egpd-maps-norway}, middle), which is common in hourly precipitation applications,
so the distribution of exceedances of hourly precipitation has a heavy, unbounded upper tail throughout the
region. On 29~July, $\hat\gamma$ ranges from about $0.15$ along the coast of M{\o}re and
Romsdal and in parts of the south to about $0.20$--$0.23$ in the interior of Sogn. In
contrast to the scale, the shape does not follow the coast--interior variations. The
heaviest tails occur in parts of the interior, where storm peaks are typically smaller
but occasionally very large, which is characteristic of isolated convective events. The
largest values, up to about $0.26$, are found in the north-eastern corner of the region.


The {bulk} parameter increases from the south to the north
(Figure~\ref{fig:egpd-maps-norway}, right). In Rogaland and the south, $\hat\kappa$ is
close to zero, so the storm peaks there are essentially GPD distributed from the
threshold upwards. It increases to about 1--1.5 in Sogn and M{\o}re og Romsdal, where
the distribution of storm peaks departs more clearly from a GPD near the threshold, with
relatively fewer peaks just above $0.5$~mm. The {bulk} parameter also has a clear
daily cycle. 
With the estimates
${\hat\delta_1} = -0.19$ and ${\hat\delta_2} = 0.25$, $\hat\kappa$ reaches its maximum at about
21.5 local solar time and its minimum twelve hours later, at about 9.5~h, and is about
1.9 times larger in the evening than in the morning (ratio $1.86$). This spatial and
daily structure in the bulk of the distribution would be ignored by a GPD at the same
threshold, and explains the better fit of the eGPD model.

 The fit of the eGPD-tlogistic was assessed using QQ plots with an exponential scale in Figure~\ref{fig:qq-norway} at the twelve randomly chosen stations marked in
Figure~\ref{fig:study-region-norway}. The model fits well {at} almost all chosen stations, with deviations confined to the largest storm peaks and occurring in both directions. These deviations suggest local tail variability rather than systematic bias, and the model adequately captures the distribution of summer storm peaks across Western Norway.

\section{Conclusion}\label{conl}

{We have proposed an extended generalized Pareto distribution {based on a truncated logistic distribution} for modelling excesses of low thresholds and embedded it in the spatio-temporal GAM
framework. The construction gives the excesses a finite, positive density at the threshold,
keeps the tail index of the GPD and, for $0<\gamma<2$, its second-order tail behaviour, and contains
the GPD as the limit $\kappa\to0$. {It is closed under raising the threshold, with a bulk parameter
that decreases towards zero, so that fits at different thresholds are mutually consistent.} The bulk parameter $\kappa$ therefore has a clear
interpretation in the sense that it measures how much less mass the excess distribution places near the threshold
than a GPD does, and a smooth surface for $\kappa$ shows where and when the GPD is inadequate.}

{The simulation study and the two applications lead to consistent conclusions. At low and
moderate thresholds, the proposed eGPD gives more accurate return levels than the GPD. The RMSE of the 100-year return level in {the} simulation study was reduced by about {10--35\% for $\tau\le0.80$, and
the eGPD at $\tau=0.80$ attained the smallest error of all fits, about 20\% below the best GPD fit}. For the U.S.\ wind gusts, the eGPD-tlogistic had the smallest AIC of the five
models for all {$\tau\le0.80$}, by a wide margin over the GPD ($\Delta\mathrm{AIC}=5{,}294$ at
$\tau=0.50$) and clearly ahead of the power, truncated beta and truncated normal bulk candidates. At
$\tau=0.80$ it uses more than six times as many exceedances as the GPD at $\tau=0.97$. As the
threshold increases, the eGPD converges to the GPD{,} the differences in AIC vanish and the effective
degrees of freedom of $\kappa_t(s)$ fall from more than 90 to almost zero, in agreement with {Proposition~\ref{prop:stability} and Corollary~\ref{cor:kappa-tau}}. The model thus adapts to the threshold, and a too low threshold is penalized less than
with the GPD. For hourly summer precipitation in Western Norway, the eGPD fitted to declustered
storm peaks above $0.5$~mm had a smaller AIC than the GPD and gave physically interpretable
surfaces and a scale that is about twice as large on the exposed coast as in the inner fjord
districts and increases moderately with elevation, a heavy tail throughout the region
($\hat\gamma\approx0.15$--$0.26$), and a bulk parameter that increases from close to zero in the
south to about {$1$--$1.5$} in the north and has a clear daily cycle, with a maximum in the
evening. These features in the distribution of moderate storm peaks are invisible to a GPD fitted
at the same threshold.}

{Some limitations point to future work. First, $\kappa$ can only move mass away from the threshold
(Section~\ref{egpd-logis}); excess distributions that are more concentrated near the threshold than a
GPD would need another generator.} {Second,} the bulk parameter $\kappa$ is weakly
identified when the excesses are close to a GPD, so its smooth structure must be kept simpler
than that of the scale and the shape. {Third, the threshold is estimated in a separate first stage, and
its uncertainty is not propagated to the excess model or the return levels.}  The models treat excesses at different locations as
independent and handle serial dependence by declustering or through the extremal index; spatial
dependence of extremes, which matters for areal risk, was not modelled, and combining the eGPD
margins with spatial extremal dependence models is a natural extension for future work.

\section*{{Data availability statement}}
{The wind gust data are available from the NCDC Global Surface Summary of the Day database, and the
hourly precipitation data from the Norwegian Meteorological Institute through the Frost API
(\url{https://frost.met.no}). The \texttt{egpd} package is available at
\url{https://github.com/sdwfrost/egpd}. 
}

\section*{{Acknowledgements and funding}}
This work has received funding from the European Union's Horizon Europe research and innovation program under the Marie Sk\l{}odowska-Curie} grant agreement No. 101126636. The authors also acknowledge the support of the Research Council of Norway through its Centre of Excellence Integreat–The Norwegian Centre for Knowledge-driven Machine Learning, project number 332645.

\section*{Authors' Contributions} T. Ahmad developed the initial idea and methodology, performed formal analysis, and wrote the original draft; T. L. Thorarinsdottir reviewed and corrected the original draft.

\section*{Competing interests} The authors declare no competing interests.

\section*{Declaration of generative AI use} The corresponding author {used} Claude Opus 5.5 for language editing. Following its use, the authors carefully reviewed and revised the manuscript as necessary and accept full responsibility for the final content of the publication.

\bibliographystyle{apalike}  

\begin{center}
    \bibliography{References}
\end{center}


 \input{sup-cl}
 \end{document}

%% file: sup-cl.tex
\newpage

\renewcommand{\thetable}{S.\arabic{table}}
\setcounter{table}{0}
\renewcommand{\thefigure}{S.\arabic{figure}}
\setcounter{figure}{0}

\renewcommand{\theequation}{S.\arabic{equation}}
\setcounter{equation}{0}
\renewcommand{\thesection}{S.\arabic{section}}
\setcounter{section}{0}
\setcounter{page}{1}

\setlength{\emergencystretch}{2em}
\newenvironment{suppresult}[1]{\par\medskip\noindent\textbf{#1.}\ \itshape\ignorespaces}%
  {\par\medskip}

 \begin{center}
 	\section*{Supplementary material for \\ ``{Modelling low-threshold exceedances with truncated logistic extended generalized Pareto GAMs}''}
 \end{center}

Sections~\ref{sec:supp-hyper}--\ref{sec:supp-second} contain the proofs of the
results of Section~\ref{egpd-logis}. The notation is that of
Section~\ref{egpd-logis}, and each result is restated, with its number in the
main text, before its proof. {Section~\ref{sec:supp-sim} gives the full design and results of the
simulation study, and} Section~\ref{sec:supp-app} contains additional
tables and figures for the application in Section~\ref{sec:application}.

\paragraph{Properties of the GPD used throughout.}
For every $\gamma\in\reals$, the distribution function $\mathcal H(\cdot;\sigma,\gamma)$
in \eqref{eq:gpd} is continuous and strictly increasing on $[0,y^{\mathcal H})$,
with $\mathcal H(0)=0$ and $\mathcal H(y)\uparrow1$ as $y\uparrow y^{\mathcal H}$,
and the density $h(\cdot;\sigma,\gamma)$ is continuous on $[0,y^{\mathcal H})$
with $h(0)=1/\sigma$ (for $\gamma=0$, $\mathcal H(y)=1-e^{-y/\sigma}$ and
$h(y)=\sigma^{-1}e^{-y/\sigma}$). Hence $v(y)=\bar{\mathcal H}(y;\sigma,\gamma)$ is
a continuous strictly decreasing bijection of $[0,y^{\mathcal H})$ onto $(0,1]$.
For $\gamma>0$, $v(y)=(1+\gamma y/\sigma)^{-1/\gamma}$, with inverse
\begin{equation}\label{eq:supp-yofv}
  y(v)=\frac{\sigma}{\gamma}\bigl(v^{-\gamma}-1\bigr),\qquad v\in(0,1).
\end{equation}

\section{Proof of Lemma~\ref{lem:hyper} and of expression \eqref{eq:Fbar_closed} in the main text}
\label{sec:supp-hyper}

\paragraph{Properties of the logistic function used throughout.}
Let $\ell(x)=(1+e^{-x})^{-1}$ as in \eqref{eq:logistic}. Then
\begin{equation}\label{step-1}
  \ell(-x)=\frac{1}{1+e^{x}}=\frac{e^{-x}}{e^{-x}+1}=1-\ell(x),
  \qquad
  \ell(x)-\frac12=\frac{1-e^{-x}}{2(1+e^{-x})},
\end{equation}
so $\ell-\tfrac12$ is odd. Its derivatives are
\begin{equation}\label{eq:supp-lderivs}
  \ell'=\ell(1-\ell),\qquad
  \ell''=\ell'(1-2\ell),\qquad
  \ell'''=\ell'(1-2\ell)^2-2(\ell')^2,
\end{equation}
so that $\ell'(0)=\tfrac14$, $\ell''(0)=0$ and $\ell'''(0)=-\tfrac18$. By the first identity in \eqref{step-1},
$\ell'$ is even. Since $\ell(x)>\tfrac12$ for $x>0$, $\ell''(x)<0$ for $x>0$, so $\ell'$ is strictly
decreasing on $[0,\infty)$, and $\ell$ is concave there. Because $\ell-\tfrac12$ is odd and smooth,
Taylor's theorem at $0$ gives
\begin{equation}\label{eq:supp-lseries}
  \ell(x)-\frac12=\frac{x}{4}-\frac{x^3}{48}+\Oh(x^5),\qquad x\to0 .
\end{equation}

\begin{suppresult}{Lemma~\ref{lem:hyper} ({Logistic form})}
For every $\kappa>0$, $Z=\ell(\kappa)-\tfrac12=(e^{\kappa}-1)/\{2(e^{\kappa}+1)\}>0$ and, for $w\in[0,1]$,
\begin{equation*}
  \bar K_W(w;\kappa)=\frac{\ell\bigl(\kappa(1-w)\bigr)-\tfrac12}{\ell(\kappa)-\tfrac12},
  \qquad
  k_W(w;\kappa)=\frac{\kappa\,\ell'\bigl(\kappa(1-w)\bigr)}{Z}=4a\,\ell'\bigl(\kappa(1-w)\bigr).
  \tag{\ref{eq:hyper}}
\end{equation*}
Consequently $K_W(\cdot;\kappa)$ is a $C^\infty$, strictly increasing
distribution function on $[0,1]$ with $K_W(0)=0$, $K_W(1)=1$, and $k_W$ is
strictly increasing on $[0,1]$, so $W$ has its mode at $w=1$.
\end{suppresult}

\begin{proof}
Since $(1+e^{\kappa})^{-1}=\ell(-\kappa)=1-\ell(\kappa)$ by \eqref{step-1},
\begin{equation}\label{step-2}
  Z=\frac12-\ell(-\kappa)=\ell(\kappa)-\frac12=\frac{1-e^{-\kappa}}{2(1+e^{-\kappa})}
  =\frac{e^{\kappa}-1}{2(e^{\kappa}+1)},
\end{equation}
which is positive because $\kappa>0$. In particular
$a=\kappa/(4Z)=\kappa(e^{\kappa}+1)/\{2(e^{\kappa}-1)\}$ is normalizing constant  as stated in \eqref{eq:a_a0}.

\emph{Survival function.} By \eqref{eq:tl_cdf}, $K_W(w)=\{\ell(\kappa(w-1))-\ell(-\kappa)\}/Z$. Using
$Z+\ell(-\kappa)=\tfrac12$ and \eqref{step-1},
\[
  \bar K_W(w)=\frac{Z+\ell(-\kappa)-\ell(-\kappa(1-w))}{Z}
  =\frac{\tfrac12-\{1-\ell(\kappa(1-w))\}}{Z}
  =\frac{\ell(\kappa(1-w))-\tfrac12}{\ell(\kappa)-\tfrac12},
\]
the first identity in \eqref{eq:hyper}.

\emph{Density.} Differentiating \eqref{eq:tl_cdf} gives $k_W(w)=\kappa\,\ell'(\kappa(w-1))/Z$. Since
$\ell'$ is even, $\ell'(\kappa(w-1))=\ell'(\kappa(1-w))$, and $\kappa/Z=4a$; this is the second identity in
\eqref{eq:hyper}. It agrees with \eqref{eq:tl_pdf} because $\ell'(x)=e^{-x}/(1+e^{-x})^2$.

\emph{Properties.} $\bar K_W(1)=\{\ell(0)-\tfrac12\}/Z=0$ and $\bar K_W(0)=1$, so $K_W(1)=1$ and
$K_W(0)=0$. Since $k_W(w)=\kappa\ell'(\kappa(1-w))/Z>0$, $K_W$ is strictly increasing on $[0,1]$; it is
$C^\infty$ as a composition of $C^\infty$ functions. Finally, $\ell'$ is strictly decreasing on
$[0,\infty)$ and $w\mapsto\kappa(1-w)$ is strictly decreasing from $\kappa$ to $0$, so $k_W$ is strictly
increasing on $[0,1]$ and attains its maximum at $w=1$.
\end{proof}

\paragraph{Derivation of \eqref{eq:Fbar_closed}.}
By \eqref{eq:base}, $\bar{\mathcal F}(y)=\bar K_W(\mathcal H(y))$, and $1-\mathcal H(y)=v(y)$; hence
\eqref{eq:hyper} with $w=\mathcal H(y)$ gives
$\bar{\mathcal F}(y)=\{\ell(\kappa v(y))-\tfrac12\}/\{\ell(\kappa)-\tfrac12\}$, and the second identity in
\eqref{step-1} gives the exponential form in \eqref{eq:Fbar_closed}. Since $v$ is a continuous strictly
decreasing bijection of $[0,y^{\mathcal H})$ onto $(0,1]$, and
$v\mapsto\{\ell(\kappa v)-\tfrac12\}/\{\ell(\kappa)-\tfrac12\}$ is continuous and strictly increasing on
$[0,1]$, equal to $1$ at $v=1$ and tending to $0$ as $v\downarrow0$, it follows that $\mathcal F$ is
continuous and strictly increasing on $[0,y^{\mathcal H})$, with $\mathcal F(0)=0$ and
$\mathcal F(y)\uparrow1$ as $y\uparrow y^{\mathcal H}$. In particular, $\bar{\mathcal F}$ is a continuous
strictly decreasing bijection of $[0,y^{\mathcal H})$ onto $(0,1]$. The map
$v\mapsto\{\ell(\kappa v)-\tfrac12\}/\{\ell(\kappa)-\tfrac12\}$ is concave on $[0,1]$ because $\ell$ is
concave on $[0,\infty)$; this is the concavity used in Section~\ref{egpd-logis}.

\section{Proof of Proposition~\ref{prop:validity}}\label{sec:supp-validity}

\begin{suppresult}{Proposition~\ref{prop:validity} (Validity of the {generator})}
For every $\kappa>0${, the generator density} \eqref{eq:tl_pdf} satisfies $C_1$--$C_3$ in
\eqref{eq:C1}--\eqref{eq:C3}, with
\[
  k_W(1;\kappa)=a=\frac{\kappa\,(e^{\kappa}+1)}{2\,(e^{\kappa}-1)},\qquad
  k_W(0;\kappa)=a_0=\frac{2\kappa}{e^{\kappa}-e^{-\kappa}}.
\]
\end{suppresult}

\begin{proof}
Throughout, we put $x=x(w):=\kappa(1-w)$, so that $x(1)=0$, $x(0)=\kappa$ and $x'(w)=-\kappa$. By
Lemma~\ref{lem:hyper}, $k_W(w)=\kappa\,\ell'(x)/Z$.

\emph{$C_1$.} $k_W$ is continuous on $[0,1]$, so
$\lim_{w\uparrow1}k_W(w)=k_W(1)=\kappa\,\ell'(0)/Z=\kappa/(4Z)=a$. Since $\kappa>0$ and $Z>0$,
$a\in(0,\infty)$.

\emph{$C_2$.} At $w=0$, by \eqref{eq:supp-lderivs} and \eqref{step-2},
\[
  k_W(0)=\frac{\kappa\,\ell'(\kappa)}{Z}
  =\frac{\kappa\,e^{-\kappa}}{(1+e^{-\kappa})^2}\cdot\frac{2(1+e^{-\kappa})}{1-e^{-\kappa}}
  =\frac{2\kappa\,e^{-\kappa}}{1-e^{-2\kappa}}=\frac{2\kappa}{e^{\kappa}-e^{-\kappa}}=a_0,
\]
which is positive and finite since $\kappa>0$.

\emph{$C_3$.} By the chain rule and \eqref{eq:supp-lderivs},
\begin{equation}\label{eq:supp-kprime}
  k_W'(w)=-\frac{\kappa^2}{Z}\,\ell''(x)=-\frac{\kappa^2}{Z}\,\ell'(x)\{1-2\ell(x)\}.
\end{equation}
This is continuous on $[0,1]$, and at $w=1$ (that is, $x=0$) it equals $0$ because $\ell(0)=\tfrac12$.
Hence $\lim_{w\uparrow1}k_W'(w)=k_W'(1)=0$.
\end{proof}

\section{Proofs of Propositions~\ref{prop:uppertail} and~\ref{prop:rv}}
\label{sec:supp-first}

\begin{suppresult}{Proposition~\ref{prop:uppertail} (First-order tail equivalence)}
For every $\gamma\in\reals$, as $y\uparrow y^{\mathcal H}$,
\begin{equation*}
  \bar{\mathcal F}(y;\sigma,\gamma,\kappa)\sim a\,\bar{\mathcal H}(y;\sigma,\gamma),
  \qquad a={\frac{\kappa\,(e^{\kappa}+1)}{2\,(e^{\kappa}-1)}} .
  \tag{\ref{eq:firstorder}}
\end{equation*}
In particular, for $\gamma>0$,
$\bar{\mathcal F}(y)\sim a(\gamma y/\sigma)^{-1/\gamma}$ as $y\to\infty$.
\end{suppresult}

\begin{proof}
As $y\uparrow y^{\mathcal H}$, $v=v(y)=\bar{\mathcal H}(y)\downarrow0$ for every
$\gamma\in\reals$. By \eqref{eq:Fbar_closed} and {$aZ=\kappa/4$},
\[
  \frac{\bar{\mathcal F}(y)}{a\,v}
  ={\frac{\ell(\kappa v)-\tfrac12}{aZ\,v}
  =\frac{\ell(\kappa v)-\tfrac12}{\kappa v/4}}\longrightarrow1,
\]
because {$\{\ell(x)-\tfrac12\}/(x/4)\to4\ell'(0)=1$ as $x\to0$}. Since $v=\bar{\mathcal H}(y)$, this is
\eqref{eq:firstorder}.

For $\gamma>0$,
\[
  v(y)=\Bigl(1+\frac{\gamma y}{\sigma}\Bigr)^{-1/\gamma}
  =\Bigl(\frac{\gamma y}{\sigma}\Bigr)^{-1/\gamma}
   \Bigl(1+\frac{\sigma}{\gamma y}\Bigr)^{-1/\gamma},
\]
and the last factor tends to $1$ as $y\to\infty$. Therefore
$v(y)\sim(\gamma y/\sigma)^{-1/\gamma}$, and, as $\sim$ is transitive,
$\bar{\mathcal F}(y)\sim a(\gamma y/\sigma)^{-1/\gamma}$.
\end{proof}

\begin{suppresult}{Proposition~\ref{prop:rv} (Regular variation)
}
Let $\gamma>0$. Then $\bar{\mathcal F}\in\RV_{-1/\gamma}$: explicitly,
$\bar{\mathcal F}(y)=y^{-1/\gamma}L(y)$ with
$L(y)\to c:=a(\sigma/\gamma)^{1/\gamma}\in(0,\infty)$, and for every $t>0$
\begin{equation*}
  \lim_{y\to\infty}\frac{\bar{\mathcal F}(ty)}{\bar{\mathcal F}(y)}=t^{-1/\gamma}.
  \tag{\ref{eq:rvlimit}}
\end{equation*}
\end{suppresult}

\begin{proof}
By Proposition~\ref{prop:uppertail},
$\bar{\mathcal F}(y)\sim a(\gamma/\sigma)^{-1/\gamma}y^{-1/\gamma}
=a(\sigma/\gamma)^{1/\gamma}y^{-1/\gamma}=c\,y^{-1/\gamma}$. Hence
$L(y):=y^{1/\gamma}\bar{\mathcal F}(y)\to c\in(0,\infty)$. A function with a
positive finite limit is slowly varying, because for fixed $t>0$,
$L(ty)/L(y)\to c/c=1$; thus $L\in\RV_0$. Therefore
\[
  \frac{\bar{\mathcal F}(ty)}{\bar{\mathcal F}(y)}
  =\frac{(ty)^{-1/\gamma}L(ty)}{y^{-1/\gamma}L(y)}
  =t^{-1/\gamma}\frac{L(ty)}{L(y)}\longrightarrow t^{-1/\gamma}.
\]


\end{proof}

\section{Proof of Proposition~\ref{prop:lowertail}}\label{sec:supp-origin}

\begin{suppresult}{Proposition~\ref{prop:lowertail} (Behaviour at the origin)}
For every $\gamma\in\reals$,
\begin{equation*}
  f(0^+;\sigma,\gamma,\kappa)=\frac{a_0}{\sigma}=\frac{1}{\sigma}\,{\frac{2\kappa}{e^{\kappa}-e^{-\kappa}}}
  \in(0,\infty),
  \tag{\ref{eq:f0}}
\end{equation*}
and $\mathcal F(y;\sigma,\gamma,\kappa)=\sigma^{-1}a_0\,y+\oh(y)$ as $y\downarrow0$.
Moreover $f(0^+)/h(0^+)={a_0}\in(0,1)$ and
${a_0}\to1$ as $\kappa\downarrow0$.
\end{suppresult}

\begin{proof}
\emph{Density at the origin.} For every $\gamma\in\reals$, $\mathcal H$ and $h$
are continuous on $[0,y^{\mathcal H})$ with $\mathcal H(0)=0$ and
$h(0)=1/\sigma$, and $k_W$ is continuous on $[0,1]$. By \eqref{eq:base},
\[
  f(0^+)=\lim_{y\downarrow0}k_W(\mathcal H(y))\,h(y)=k_W(0)\cdot\frac1\sigma
  =\frac{a_0}{\sigma},
\]
using Proposition~\ref{prop:validity}. This is finite and positive.

Extended $f$ to $[0,y^{\mathcal H})$ by $f(0):=f(0^+)$; it
is then continuous. Since $\mathcal F(0)=0$ (Section~\ref{sec:supp-hyper}), for
$0<y<y^{\mathcal H}$,
\[
  \bigl|\mathcal F(y)-f(0^+)\,y\bigr|
  =\Bigl|\int_0^y\{f(s)-f(0^+)\}\,ds\Bigr|
  \le y\sup_{0\le s\le y}|f(s)-f(0^+)|,
\]
and the supremum tends to $0$ as $y\downarrow0$ by continuity of $f$ at $0$.
Hence $\mathcal F(y)=f(0^+)\,y+\oh(y)=\sigma^{-1}a_0\,y+\oh(y)$.
$h(0^+)=1/\sigma$, so $f(0^+)/h(0^+)=a_0={2\kappa/(e^{\kappa}-e^{-\kappa})}$.
{For $\kappa>0$, the series $e^{\kappa}-e^{-\kappa}=2\sum_{j\ge0}\kappa^{2j+1}/(2j+1)!$ has only positive
terms, so $e^{\kappa}-e^{-\kappa}>2\kappa$ and hence $0<a_0<1$. Finally
$a_0=1/\{1+\kappa^2/6+\Oh(\kappa^4)\}\to1$ as $\kappa\downarrow0$.}
\end{proof}

\section{Proofs of Proposition~\ref{prop:stability} and Corollary~\ref{cor:kappa-tau}}\label{sec:supp-stability}

\begin{suppresult}{Proposition~\ref{prop:stability} (Threshold stability)}
Let $Y\sim\mathrm{eGPD}(\sigma,\gamma,\kappa)$ and $0\le u<y^{\mathcal H}$. Then
$Y-u\mid Y>u\sim\mathrm{eGPD}(\sigma_u,\gamma,\kappa_u)$ with $\sigma_u=\sigma+\gamma u$ and
$\kappa_u=\kappa\bar{\mathcal H}(u;\sigma,\gamma)\in(0,\kappa]$. In particular $\kappa_u\downarrow0$ as
$u\uparrow y^{\mathcal H}$, and
\begin{equation*}
  \sup_{y\ge0}\Bigl|\pr(Y-u>y\mid Y>u)-\bar{\mathcal H}(y;\sigma_u,\gamma)\Bigr|
  =\frac{\kappa_u^2}{18\sqrt3}+\Oh(\kappa_u^4),\qquad\kappa_u\downarrow0.
  \tag{\ref{eq:kolmogorov}}
\end{equation*}
\end{suppresult}

\begin{proof}
Let $v(y)=\bar{\mathcal H}(y;\sigma,\gamma)$. The GPD is a threshold stable model,  for
$0\le u<y^{\mathcal H}$ and $0\le y<y^{\mathcal H}-u$,
\begin{equation}\label{eq:supp-gpdstab}
  \frac{v(u+y)}{v(u)}=\Bigl(\frac{\sigma+\gamma u+\gamma y}{\sigma+\gamma u}\Bigr)^{-1/\gamma}
  =\bar{\mathcal H}(y;\sigma_u,\gamma),
\end{equation}
with the usual reading $e^{-(u+y)/\sigma}/e^{-u/\sigma}=e^{-y/\sigma}$ when $\gamma=0$; here
$\sigma_u=\sigma+\gamma u>0$ because $u<y^{\mathcal H}$, and $y^{\mathcal H}-u$ is the right end point of
$\mathcal H(\cdot;\sigma_u,\gamma)$. By \eqref{eq:Fbar_closed} and \eqref{eq:supp-gpdstab}, with
$\kappa_u:=\kappa v(u)$ and $w:=\bar{\mathcal H}(y;\sigma_u,\gamma)$,
\[
  \pr(Y-u>y\mid Y>u)=\frac{\bar{\mathcal F}(u+y)}{\bar{\mathcal F}(u)}
  =\frac{\ell\{\kappa v(u)w\}-\tfrac12}{\ell\{\kappa v(u)\}-\tfrac12}
  =\frac{\ell(\kappa_u w)-\tfrac12}{\ell(\kappa_u)-\tfrac12} .
\]
By \eqref{eq:Fbar_closed}, the right-hand side is the survival function at $y$ of
$\mathrm{eGPD}(\sigma_u,\gamma,\kappa_u)$. Since $v(u)\in(0,1]$ and $v(u)\downarrow0$ as
$u\uparrow y^{\mathcal H}$, we have $\kappa_u\in(0,\kappa]$ and $\kappa_u\downarrow0$.

Since $w=\bar{\mathcal H}(y;\sigma_u,\gamma)$ maps $[0,y^{\mathcal H}-u)$ onto
$(0,1]$, the supremum equals $\sup_{w\in(0,1]}\{g(\kappa_u,w)-w\}$, where
$g(k,w):=\{\ell(kw)-\tfrac12\}/\{\ell(k)-\tfrac12\}$; the difference is non-negative by concavity
(Section~\ref{sec:supp-hyper}). We write $q(x):=4\{\ell(x)-\tfrac12\}/x$, $q(0):=1$, which is even and analytic for
$|x|<\pi$, because the poles of $\ell$ nearest to the origin are at $x=\pm i\pi$. Then
$g(k,w)=w\,q(kw)/q(k)$ is, for $(k,w)\in[-1,1]\times[0,1]$, a $C^\infty$ function that is even in
$k$. Taylor's theorem in $k$ at $k=0$, with the fourth derivative bounded on this compact set, gives
\[
  g(k,w)-w=c_2(w)\,k^2+R(k,w),\qquad |R(k,w)|\le Ck^4,
\]
uniformly in $w\in[0,1]$. From \eqref{eq:supp-lseries}, $q(x)=1-x^2/12+\Oh(x^4)$, so
\[
  g(k,w)=w\,\frac{1-k^2w^2/12+\Oh(k^4)}{1-k^2/12+\Oh(k^4)}
  =w\Bigl\{1+\frac{k^2}{12}(1-w^2)\Bigr\}+\Oh(k^4),
\]
so $c_2(w)=w(1-w^2)/12$. The function $w\mapsto w(1-w^2)$ has its maximum on $[0,1]$ at $w=1/\sqrt3$, with
value $2/(3\sqrt3)$. Hence $\sup_w\{g(k,w)-w\}=k^2/(18\sqrt3)+\Oh(k^4)$, and with $k=\kappa_u$ this is
\eqref{eq:kolmogorov}.
\end{proof}

\begin{suppresult}{Corollary~\ref{cor:kappa-tau} (Bulk parameter across threshold quantiles)}
If $Z-u_{\tau_1}\mid Z>u_{\tau_1}\sim\mathrm{eGPD}(\sigma_1,\gamma,\kappa_1)$ and $\tau_1<\tau_2$, then
$Z-u_{\tau_2}\mid Z>u_{\tau_2}\sim\mathrm{eGPD}(\sigma_2,\gamma,\kappa_2)$ with
$\sigma_2=\sigma_1+\gamma(u_{\tau_2}-u_{\tau_1})$ and
\begin{equation*}
  \kappa_2=\logit\Bigl[\frac12+\frac{1-\tau_2}{1-\tau_1}\Bigl\{\ell(\kappa_1)-\frac12\Bigr\}\Bigr]
  \le\frac{1-\tau_2}{1-\tau_1}\,\kappa_1 .
  \tag{\ref{eq:kappa-tau}}
\end{equation*}
\end{suppresult}

\begin{proof}
Let $Y=Z-u_{\tau_1}$ given $Z>u_{\tau_1}$ and $y_0:=u_{\tau_2}-u_{\tau_1}>0$. Since
$\{Z>u_{\tau_2}\}\subseteq\{Z>u_{\tau_1}\}$, the excess $Z-u_{\tau_2}$ given $Z>u_{\tau_2}$ has the law
of $Y-y_0$ given $Y>y_0$. Proposition~\ref{prop:stability} with $u=y_0$ gives the eGPD with
$\sigma_2=\sigma_1+\gamma y_0$ and $\kappa_2=\kappa_1v_0$, where $v_0=\bar{\mathcal H}(y_0;\sigma_1,\gamma)$.
Because $Z$ is continuous,
\[
  p:=\pr(Y>y_0)=\frac{\pr(Z>u_{\tau_2})}{\pr(Z>u_{\tau_1})}=\frac{1-\tau_2}{1-\tau_1},
\]
and by \eqref{eq:Fbar_closed}, $p=\{\ell(\kappa_1v_0)-\tfrac12\}/\{\ell(\kappa_1)-\tfrac12\}$. Hence
$\ell(\kappa_2)=\tfrac12+p\{\ell(\kappa_1)-\tfrac12\}$, which lies in $(\tfrac12,1)$; applying $\logit$, the
inverse of $\ell$, gives the equality in \eqref{eq:kappa-tau}. For the inequality, put
$L(x):=\logit\{(1+x)/2\}=\log\{(1+x)/(1-x)\}$ for $x\in[0,1)$. Then $L(0)=0$,
$L'(x)=2/(1-x^2)$ and $L''(x)=4x/(1-x^2)^2\ge0$, so $L$ is convex and $L(px)\le pL(x)$ for
$p\in[0,1]$. With $x=2\ell(\kappa_1)-1$ we have $L(x)=\kappa_1$ and $L(px)=\kappa_2$, so
$\kappa_2\le p\kappa_1$. Finally, $L(px)/\{pL(x)\}\to L'(0)/L'(0)=1$ as $x\downarrow0$, which gives equality
in the limit $\kappa_1\downarrow0$.
\end{proof}

\section{Proofs of Lemmas~\ref{lem:secondorder}--\ref{lem:gpd2rv} and
Theorem~\ref{prop:secondorder}}\label{sec:supp-second}

\begin{suppresult}{Lemma~\ref{lem:secondorder} (Bulk model expansion at the mode)}
For every $\kappa>0$,
\begin{equation*}
  K_W'(1;\kappa)=a,\qquad K_W''(1;\kappa)=0,\qquad
  K_W'''(1;\kappa)=-\frac{\kappa^2a}{2}=-\frac{\kappa^3}{8Z},
  \tag{\ref{eq:derivs}}
\end{equation*}
and, as $v\downarrow0$,
\begin{equation*}
  \bar K_W(1-v;\kappa)=a\,v\Bigl(1-\frac{\kappa^2}{12}\,v^2+\Oh(v^4)\Bigr).
  \tag{\ref{eq:Kbar_expansion}}
\end{equation*}
Moreover $0<\bar K_W(1-v;\kappa)<a\,v$ for every $v\in(0,1]$.
\end{suppresult}

\begin{proof}
{By \eqref{eq:hyper} with $w=1-v$,
$\bar K_W(1-v)=\{\ell(\kappa v)-\tfrac12\}/Z$. The series \eqref{eq:supp-lseries} with $x=\kappa v$ gives
\[
  \bar K_W(1-v)=\frac{1}{Z}\Bigl(\frac{\kappa v}{4}
  -\frac{\kappa^3v^3}{48}+\Oh(v^5)\Bigr)
  =\frac{\kappa}{4Z}\,v\Bigl(1-\frac{\kappa^2}{12}v^2+\Oh(v^4)\Bigr),
\]
since $(\kappa^3/48)/(\kappa/4)=\kappa^2/12$. As $a=\kappa/(4Z)$,}
this is \eqref{eq:Kbar_expansion}.
{With $x=\kappa(1-w)$ and $x'(w)=-\kappa$:
$K_W'(w)=k_W(w)=\kappa\,\ell'(x)/Z$, so $K_W'(1)=\kappa/(4Z)=a$. Next,
$K_W''(w)=k_W'(w)=-\kappa^2\ell''(x)/Z$ by \eqref{eq:supp-kprime}, so $K_W''(1)=0$ because $\ell''(0)=0$.
Differentiating once more,
\[
  K_W'''(w)=k_W''(w)=\frac{\kappa^3}{Z}\,\ell'''(x),
\]
which equals $-\kappa^3/(8Z)$ at $x=0$ by \eqref{eq:supp-lderivs}. Since $a=\kappa/(4Z)$,
$\kappa^3/(8Z)=a\kappa^2/2$}, which proves \eqref{eq:derivs}. As a consistency
check, Taylor's theorem at $w=1$ gives
$\bar K_W(1-v)=K_W'(1)v-\tfrac12K_W''(1)v^2+\tfrac16K_W'''(1)v^3+\Oh(v^4)
=av-\tfrac{a\kappa^2}{12}v^3+\Oh(v^4)$, in agreement with \eqref{eq:Kbar_expansion}.

{For $x>0$, $\ell(x)-\tfrac12=\int_0^x\ell'(t)\,dt$, and $0<\ell'(t)<\ell'(0)=\tfrac14$ for
$t>0$ because $\ell'$ is strictly decreasing on $[0,\infty)$. Hence $0<\ell(x)-\tfrac12<x/4$. With $x=\kappa v$,
$v\in(0,1]$, and dividing by $Z>0$, $0<\bar K_W(1-v)<\kappa v/(4Z)=av$.}
\end{proof}

\begin{suppresult}{Lemma~\ref{lem:gpd2rv} (Second-order structure of the GPD)}
Let $\gamma>0$, $\alpha:=1/\gamma$ and $v(y)=(1+\gamma y/\sigma)^{-1/\gamma}$.
Then, as $t\to\infty$, uniformly for $x$ in compact subsets of $(0,\infty)$,
\begin{equation*}
  \frac{v(tx)}{v(t)}=x^{-\alpha}\Bigl(1+A_{\mathcal H}(t)\,\frac{x^{-1}-1}{-1}
  +\Oh(t^{-2})\Bigr),
  \qquad A_{\mathcal H}(t):=\frac{\sigma}{\gamma^{2}t}.
  \tag{\ref{eq:gpd_ratio}}
\end{equation*}
Hence $\bar{\mathcal H}\in2\RV_{-1/\gamma,-1}$ with auxiliary function
$A_{\mathcal H}\in\RV_{-1}$. Equivalently, the GPD tail quantile function has
second-order parameter $\rho'_{\mathrm{GPD}}=-\gamma$.
\end{suppresult}

\begin{proof}
Put $\varepsilon:=\sigma/(\gamma t)$, so $\varepsilon\to0$ as $t\to\infty$.
Dividing numerator and denominator by $\gamma t/\sigma$,
\[
  \frac{v(tx)}{v(t)}
  =\Bigl(\frac{1+\gamma tx/\sigma}{1+\gamma t/\sigma}\Bigr)^{-\alpha}
  =\Bigl(\frac{x+\varepsilon}{1+\varepsilon}\Bigr)^{-\alpha}
  =x^{-\alpha}\bigl(1+\varepsilon x^{-1}\bigr)^{-\alpha}(1+\varepsilon)^{\alpha}.
\]
Let $x\in[x_1,x_2]\subset(0,\infty)$. Then $\varepsilon x^{-1}\le\varepsilon/x_1\to0$
uniformly, and by the binomial expansion $(1+s)^{\beta}=1+\beta s+\Oh(s^2)$ as
$s\to0$,
\[
  \bigl(1+\varepsilon x^{-1}\bigr)^{-\alpha}(1+\varepsilon)^{\alpha}
  =\bigl\{1-\alpha\varepsilon x^{-1}+\Oh(\varepsilon^2)\bigr\}
   \bigl\{1+\alpha\varepsilon+\Oh(\varepsilon^2)\bigr\}
  =1+\alpha\varepsilon\bigl(1-x^{-1}\bigr)+\Oh(\varepsilon^2),
\]
with $\Oh(\cdot)$ uniform in $x\in[x_1,x_2]$. Now
$\alpha\varepsilon=\sigma/(\gamma^2t)=A_{\mathcal H}(t)$,
$1-x^{-1}=(x^{-1}-1)/(-1)$ and $\Oh(\varepsilon^2)=\Oh(t^{-2})$, which is
\eqref{eq:gpd_ratio}. Rearranging,
\[
  \frac{1}{A_{\mathcal H}(t)}\Bigl(\frac{v(tx)}{v(t)}-x^{-\alpha}\Bigr)
  =x^{-\alpha}\frac{x^{-1}-1}{-1}+\Oh(t^{-1})
  \longrightarrow x^{-\alpha}\frac{x^{-1}-1}{-1},
\]
which is \eqref{eq:2rv} with $\rho=-1$. $A_{\mathcal H}$ is positive, tends to
$0$, and $A_{\mathcal H}(tx)/A_{\mathcal H}(t)=x^{-1}$, so
$A_{\mathcal H}\in\RV_{-1}$. Hence $\bar{\mathcal H}\in2\RV_{-1/\gamma,-1}$ and,
by the last statement of Definition~\ref{def:2rv}, the quantile-scale parameter
is $\rho/\alpha=-\gamma$.

As a direct check: $1/\bar{\mathcal H}(y)=s$ gives $U(s)=(\sigma/\gamma)(s^\gamma-1)$,
and
\[
  \frac{U(sx)}{U(s)}-x^{\gamma}
  =\frac{x^\gamma s^\gamma-1-x^\gamma s^\gamma+x^\gamma}{s^\gamma-1}
  =x^{\gamma}\bigl(1-x^{-\gamma}\bigr)\frac{s^{-\gamma}}{1-s^{-\gamma}},
\]
whose rate $s^{-\gamma}/(1-s^{-\gamma})\sim s^{-\gamma}$ belongs to $\RV_{-\gamma}$.
\end{proof}

\begin{suppresult}{Theorem~\ref{prop:secondorder} (Second-order structure of the {eGPD})}
Let $\gamma>0$, $\alpha=1/\gamma$ and $v(y)=(1+\gamma y/\sigma)^{-1/\gamma}$. Then,
as $y\to\infty$,
\begin{equation*}
  \bar{\mathcal F}(y;\sigma,\gamma,\kappa)
  =a\,v(y)\Bigl(1-\frac{\kappa^2}{12}\,v(y)^2+\Oh\bigl(v(y)^4\bigr)\Bigr).
  \tag{\ref{eq:Fbar_second}}
\end{equation*}
Define
\[
  A_{\mathcal H}(t)=\frac{\sigma}{\gamma^2t}\in\RV_{-1},\qquad
  A_K(t)=\frac{\kappa^2}{6\gamma}\,v(t)^2\in\RV_{-2/\gamma}.
\]
Then, for every $x>0$, as $t\to\infty$,
\begin{equation*}
  \frac{\bar{\mathcal F}(tx)}{\bar{\mathcal F}(t)}-x^{-\alpha}
  =x^{-\alpha}\Bigl\{A_{\mathcal H}(t)\,\frac{x^{-1}-1}{-1}
  +A_K(t)\,\frac{x^{-2/\gamma}-1}{-2/\gamma}\Bigr\}
  +\oh\bigl(A_{\mathcal H}(t)+A_K(t)\bigr).
  \tag{\ref{eq:egpd_ratio}}
\end{equation*}
Consequently $\bar{\mathcal F}\in2\RV_{-1/\gamma,\rho}$ with $\rho$ and $A$ as in
\eqref{eq:rho_egpd}. In particular, for $0<\gamma<2$ the {eGPD} has the same
second-order parameter and, to leading order, the same auxiliary function as
the GPD: the generator-induced correction $A_K(t)\asymp t^{-2/\gamma}$ is
$\oh(A_{\mathcal H}(t))$.
\end{suppresult}

\begin{proof}
\emph{Step 0: preliminary rates.} By the proof of
Proposition~\ref{prop:uppertail}, $v(t)\sim(\gamma t/\sigma)^{-1/\gamma}$, so
$v(t)^2\sim(\gamma t/\sigma)^{-2/\gamma}$ and $A_K\in\RV_{-2/\gamma}$; also
$A_{\mathcal H}\in\RV_{-1}$. Both are positive and tend to $0$. Fix $x>0$ and
write $v_t:=v(t)$, $v_{tx}:=v(tx)$. By Lemma~\ref{lem:gpd2rv},
$v_{tx}/v_t\to x^{-\alpha}$, so $v_{tx}=\Oh(v_t)$.

\emph{Step 1: expansion \eqref{eq:Fbar_second}.} By \eqref{eq:base},
$\bar{\mathcal F}(y)=\bar K_W(\mathcal H(y))=\bar K_W(1-v(y))$, and
$v(y)\downarrow0$ as $y\to\infty$. Substituting $v=v(y)$ in
\eqref{eq:Kbar_expansion} gives \eqref{eq:Fbar_second}.

\emph{Step 2: the ratio.} By \eqref{eq:Fbar_second},
\[
  \frac{\bar{\mathcal F}(tx)}{\bar{\mathcal F}(t)}
  =\frac{v_{tx}}{v_t}\cdot\frac{1-r}{1-s},\qquad
  r:=\frac{\kappa^2}{12}v_{tx}^2+\Oh(v_{tx}^4),\quad
  s:=\frac{\kappa^2}{12}v_t^2+\Oh(v_t^4).
\]
Since $r,s\to0$ and $r,s=\Oh(v_t^2)$ by Step~0, the identity
$(1-s)^{-1}=1+s+\Oh(s^2)$ gives
\[
  \frac{1-r}{1-s}=(1-r)\bigl\{1+s+\Oh(s^2)\bigr\}
  =1-(r-s)+\Oh(|r||s|+s^2)
  =1-\frac{\kappa^2}{12}\bigl(v_{tx}^2-v_t^2\bigr)+\Oh(v_t^4).
\]

\emph{Step 3: the generator term.} Squaring \eqref{eq:gpd_ratio},
$v_{tx}^2=v_t^2x^{-2\alpha}\{1+\Oh(t^{-1})\}$. Hence
\[
  -\frac{\kappa^2}{12}\bigl(v_{tx}^2-v_t^2\bigr)
  =\frac{\kappa^2}{12}v_t^2\bigl(1-x^{-2\alpha}\bigr)+\Oh(v_t^2t^{-1}).
\]
Since $1-x^{-2\alpha}=2\alpha\cdot\frac{x^{-2\alpha}-1}{-2\alpha}$ and
$\frac{\kappa^2}{12}\cdot2\alpha=\frac{\kappa^2}{6\gamma}$, the leading term is
$A_K(t)\frac{x^{-2\alpha}-1}{-2\alpha}$, with $2\alpha=2/\gamma$. Therefore
\[
  \frac{1-r}{1-s}=1+A_K(t)\frac{x^{-2/\gamma}-1}{-2/\gamma}
  +\Oh\bigl(v_t^2t^{-1}+v_t^4\bigr).
\]

\emph{Step 4: combination.} Multiplying by \eqref{eq:gpd_ratio},
\[
  \frac{\bar{\mathcal F}(tx)}{\bar{\mathcal F}(t)}
  =x^{-\alpha}\Bigl(1+A_{\mathcal H}(t)\frac{x^{-1}-1}{-1}
  +A_K(t)\frac{x^{-2/\gamma}-1}{-2/\gamma}+R(t)\Bigr),
\]
where $R(t)=\Oh\bigl(t^{-2}+v_t^2t^{-1}+v_t^4+A_{\mathcal H}(t)A_K(t)\bigr)$
collects the remainders and the cross product. Each term is negligible:
$t^{-2}=\oh(A_{\mathcal H}(t))$ since $A_{\mathcal H}(t)\asymp t^{-1}$;
$v_t^2t^{-1}=\oh(A_{\mathcal H}(t))$ since $v_t\to0$;
$v_t^4=\oh(A_K(t))$ since $A_K(t)\asymp v_t^2$; and
$A_{\mathcal H}A_K=\oh(A_{\mathcal H})$ since $A_K\to0$. Hence
$R(t)=\oh(A_{\mathcal H}(t)+A_K(t))$, which proves \eqref{eq:egpd_ratio}.

\emph{Step 5: second-order parameter.} By Step~0,
$A_K(t)/A_{\mathcal H}(t)\asymp t^{1-2/\gamma}$. We distinguish three cases.
\begin{enumerate}[label=(\alph*)]
  \item $0<\gamma<2$: $A_K=\oh(A_{\mathcal H})$. Dividing \eqref{eq:egpd_ratio}
        by $A_{\mathcal H}(t)$, the right-hand side tends to
        $x^{-\alpha}(x^{-1}-1)/(-1)$, i.e.\ \eqref{eq:2rv} holds with $\rho=-1$
        and $A=A_{\mathcal H}\in\RV_{-1}$.
  \item $\gamma>2$: $A_{\mathcal H}=\oh(A_K)$. Dividing by $A_K(t)$ gives the
        limit $x^{-\alpha}(x^{-2/\gamma}-1)/(-2/\gamma)$, i.e.\ $\rho=-2/\gamma$
        and $A=A_K\in\RV_{-2/\gamma}$.
  \item $\gamma=2$: then $-2/\gamma=-1$, so the two shape functions in
        \eqref{eq:egpd_ratio} coincide and the bracket equals
        $\{A_{\mathcal H}(t)+A_K(t)\}(x^{-1}-1)/(-1)$. Dividing by
        $A:=A_{\mathcal H}+A_K$ gives the limit $x^{-\alpha}(x^{-1}-1)/(-1)$,
        i.e.\ $\rho=-1$. Here $v(t)^2=\sigma/(\sigma+2t)$, so
        $A_K(t)/A_{\mathcal H}(t)=\frac{\kappa^2}{12}\cdot\frac{\sigma}{\sigma+2t}\cdot\frac{4t}{\sigma}
        \to\kappa^2/6$, and $A\sim(1+\kappa^2/6)A_{\mathcal H}\in\RV_{-1}$.
\end{enumerate}
In each case $A$ is positive, $A(t)\to0$ and $A\in\RV_\rho$, so all
requirements of Definition~\ref{def:2rv} hold, with $\rho=\max(-1,-2/\gamma)$,
which is \eqref{eq:rho_egpd}.
\end{proof}

\clearpage
\section{{Simulation study}}\label{sec:supp-sim}

{This section gives the full design and results of the simulation study summarized in Section~\ref{sec:simulation_study} of the main text. It evaluates the eGPD fitted above a low threshold in terms of
return-level estimation, using the GAM methodology of Section~\ref{sec:meth}, and compares it with the GPD fitted in the same framework.}

Following the design of~\citet{youngman2019generalized}, which loosely mimics wind-gust applications, we generate data for $T_{\text{sim}} = 10{,}950$ time points (equivalent to 30 years of daily observations) across $J_{\text{sim}} = 100$ monitoring stations.  Station locations
$S_{\text{sim}} = \{s_1, \ldots, s_{J_{\text{sim}}}\}$ are {drawn independently and uniformly on} the unit square $S = [0,1]^2${, so that the stations are spatially random}.
{Observations are generated independently over time; consequently, no declustering or
extremal-index adjustment is required in the simulation analysis. Return levels are evaluated on a
test set $S_{\text{test}}$ consisting of a regular $100 \times 100$ grid on $S$.}

\begin{figure}[h]
    \centering
\includegraphics[width=1\linewidth, height=0.50\linewidth]{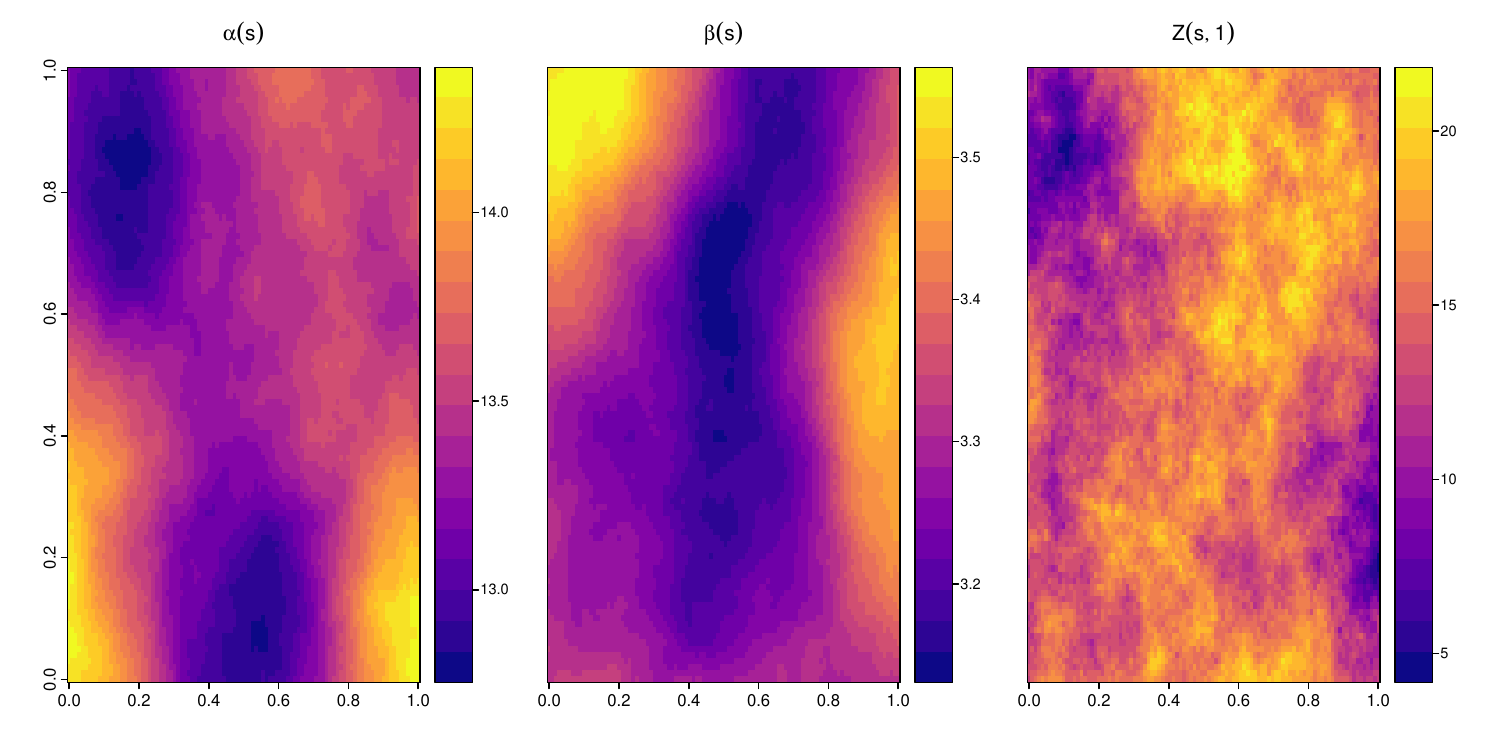}
    \caption{Realizations of $\alpha(s)$ and $\beta(s)$ from a single simulation, along with the corresponding realization of {$Z(s,1)$} at the initial time point.}
    \label{fig:realization-1}
\end{figure}

The data-generation mechanism proceeds as follows. For location $s$ and time $t$, define
\begin{equation*}
  W(s,t) := \Phi^{-1}\bigl\{ F_{\text{Weib}}\bigl(Z(s,t); \alpha(s), \beta(s)\bigr) \bigr\},
\end{equation*}
where $\Phi$ is the standard normal {distribution function} and $F_{\text{Weib}}$ is the
Weibull distribution function
\begin{equation*}
  F_{\text{Weib}}\bigl(z; \alpha(s), \beta(s)\bigr)
  = 1 - \exp\Bigl[ -\bigl\{ z/\alpha(s) \bigr\}^{\beta(s)} \Bigr], \qquad z > 0.
\end{equation*}
{Hence, marginally at each location, $Z(s,t)$ follows a Weibull distribution with scale
$\alpha(s)$ and shape $\beta(s)$.} The transformed process $W(s,t)$ is {a zero-mean,
unit-variance Gaussian process, independent across $t$,} with isotropic covariance
\begin{equation*}
  \operatorname{Cov}\bigl( W(s,t), W(s',t) \bigr)
  = \exp\biggl\{ -\Bigl( \frac{\lVert s - s' \rVert}{\varphi_{\text{res}}} \Bigr)^{\delta_{\text{res}}} \biggr\},
\end{equation*}
where $\varphi_{\text{res}} = 0.5$ and $\delta_{\text{res}} = 1${, i.e., an exponential
covariance function with non-differentiable sample paths}.
 
The spatially varying Weibull parameters $\alpha(s)$ and $\beta(s)$ are themselves generated from
log-Gaussian processes. In particular,
\begin{equation*}
  \log \alpha(s) \sim \operatorname{GP}\bigl( \mu_\alpha, \sigma_\alpha^2 \rho(s, \cdot\,; \varphi_\alpha, \delta_\alpha) \bigr),
\end{equation*}
with $\mu_\alpha = 2.6$, $\sigma_\alpha^2 = 0.002$, $\varphi_\alpha = 0.4$ and $\delta_\alpha = 1.9$.
Similarly,
\begin{equation*}
  \log \beta(s) \sim \operatorname{GP}\bigl( \mu_\beta, \sigma_\beta^2 \rho(s, \cdot\,; \varphi_\beta, \delta_\beta) \bigr),
\end{equation*}
with $\mu_\beta = 1.2$, $\sigma_\beta^2 = 0.003$, $\varphi_\beta = 0.5$ and $\delta_\beta = 1.9$. Here, the
correlation function takes the form
\begin{equation*}
  \rho(s, s'; \varphi, \delta) = \exp\biggl\{ -\Bigl( \frac{\lVert s - s' \rVert}{\varphi} \Bigr)^{\delta} \biggr\}.
\end{equation*}
These hyperparameter values were informed by {a} preliminary analysis of U.S.\ wind gusts~\citep{youngman2019generalized}.
 {They give $\alpha(s) \approx e^{2.6} \approx 13.5$ and
$\beta(s) \approx e^{1.2} \approx 3.3$ on average, with only moderate spatial variation. Since
$\beta(s) > 1$, the Weibull distribution has a light upper tail and lies in the Gumbel domain of
attraction ({$\gamma = 0$}). The convergence of its threshold excesses to the GPD limit is slow, so
excesses over a low threshold are clearly not GPD distributed. This makes the setting well-suited for
investigating the benefit of the eGPD at low thresholds.}
 
{The true 100-year return level $x_{100}(s)$ at location $s$ is defined as the level exceeded
on average once every 100 years, i.e.,
$
  \bigl[ F_{\text{Weib}}\bigl( x_{100}(s); \alpha(s), \beta(s) \bigr) \bigr]^{365} = 1 - {1}/{100}.
$
 {We fit the GAM model to the simulated data using the settings in Table~\ref{tab:sim-models}}. The 
$h_{\cdot,\text{tp},D}(s)$ denotes a thin plate regression spline in $s$ with basis dimension $D$.
First, the threshold $u(s)$ is estimated by the quantile regression model~{\eqref{eq:thresh}} with a spatially
varying location and a constant scale $\psi$. The GPD and the eGPD are then fitted to the
exceedances of $\widehat{u}(s)$, with all their parameters allowed to vary smoothly in space.} To
reduce the computational burden, we set $D = 20$, and the threshold quantile $\tau$ was varied over
$0.50, 0.60, 0.70, 0.80, 0.90, 0.95$ and $0.98$. {Since each station contributes
$T_{\text{sim}} = 10{,}950$ observations, the expected number of exceedances per station decreases
from about $5{,}475$ at $\tau = 0.50$ to about $219$ at $\tau = 0.98$.} {Given the fitted
parameters, the estimated distribution function above the threshold is
$
  \widehat{F}(x; s) = \tau + (1 - \tau)\, {F_m}\bigl( x - \widehat{u}(s); \widehat{\boldsymbol\theta}(s) \bigr), x > \widehat{u}(s),
$
where {$F_m$} is the GPD or the eGPD distribution function with estimated parameters
$\widehat{\boldsymbol\theta}(s)$, and the estimated return level $\widehat{x}_{100}(s)$ solves
$\{\widehat{F}(\widehat{x}_{100}(s); s)\}^{365} = 1 - 1/100$.} The complete procedure is
summarized in Algorithm~\ref{alg:sim}. {The whole procedure is repeated for $R=1000$ independent replicates, with new station locations,
parameter fields and data in each replicate. Writing $\widehat x_{100}^{(r)}(s)$ and $x_{100}^{(r)}(s)$ for the
estimated and true return levels in replicate $r$, the accuracy of each model at grid point
$s\in S_{\text{test}}$ is measured by the location-wise root mean squared error
\begin{equation*}
  \mathrm{RMSE}(s) = \biggl\{ \frac{1}{R} \sum_{r=1}^{R}
  \bigl( \widehat{x}_{100}^{(r)}(s) - x_{100}^{(r)}(s) \bigr)^2 \biggr\}^{1/2},
\end{equation*}
and Figure~\ref{fig:sim_rmse} of the main text shows the distribution of $\mathrm{RMSE}(s)$ over
$S_{\text{test}}$ together with its mean. 
}

\begin{figure}
    \centering
\includegraphics[width=1\linewidth, height=0.50\linewidth]{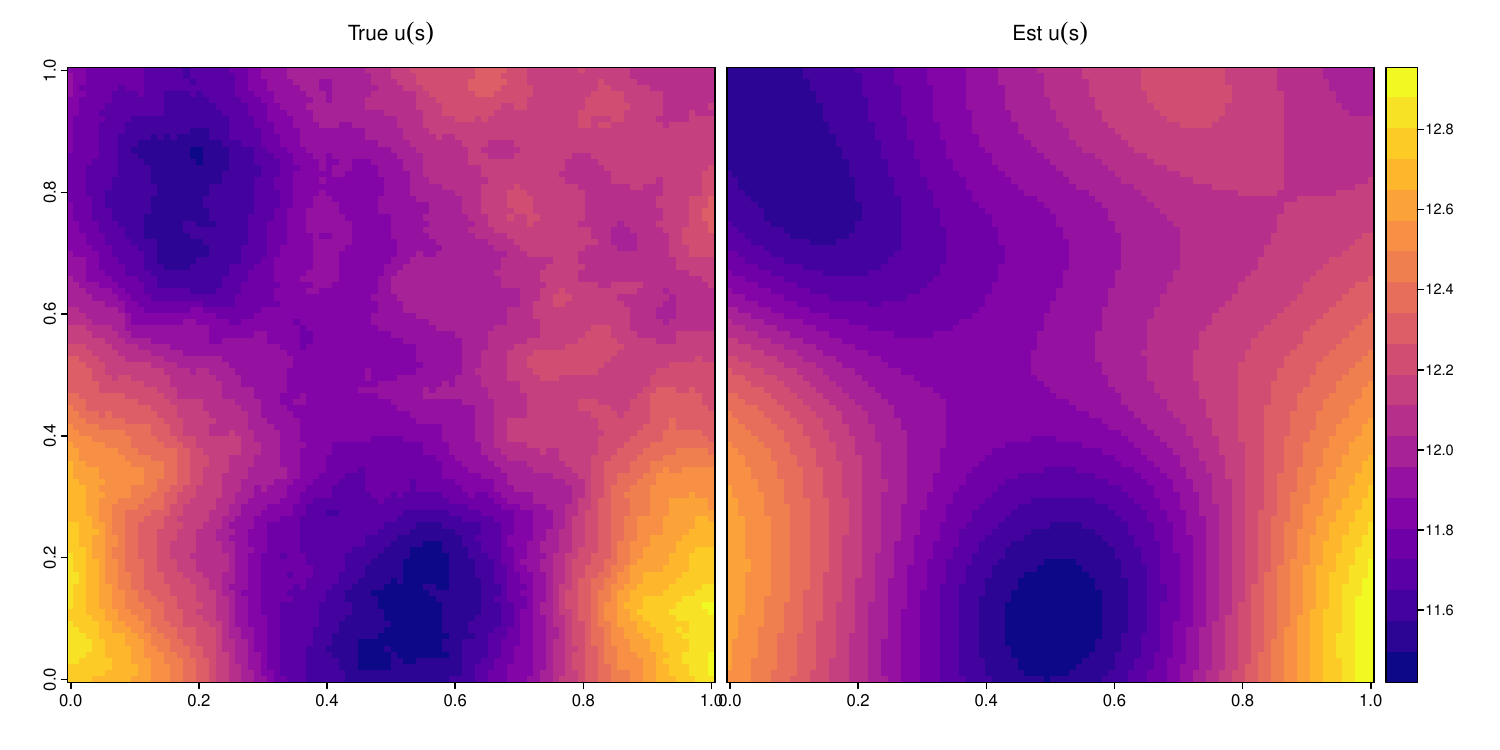}

    \caption{ True and estimated $u(s)$ corresponding to the threshold quantile  $\tau=0.50$. }
    \label{fig:thesh_tau_0.50}
\end{figure}

\begin{figure}
    \centering
\includegraphics[width=1\linewidth, height=0.50\linewidth]{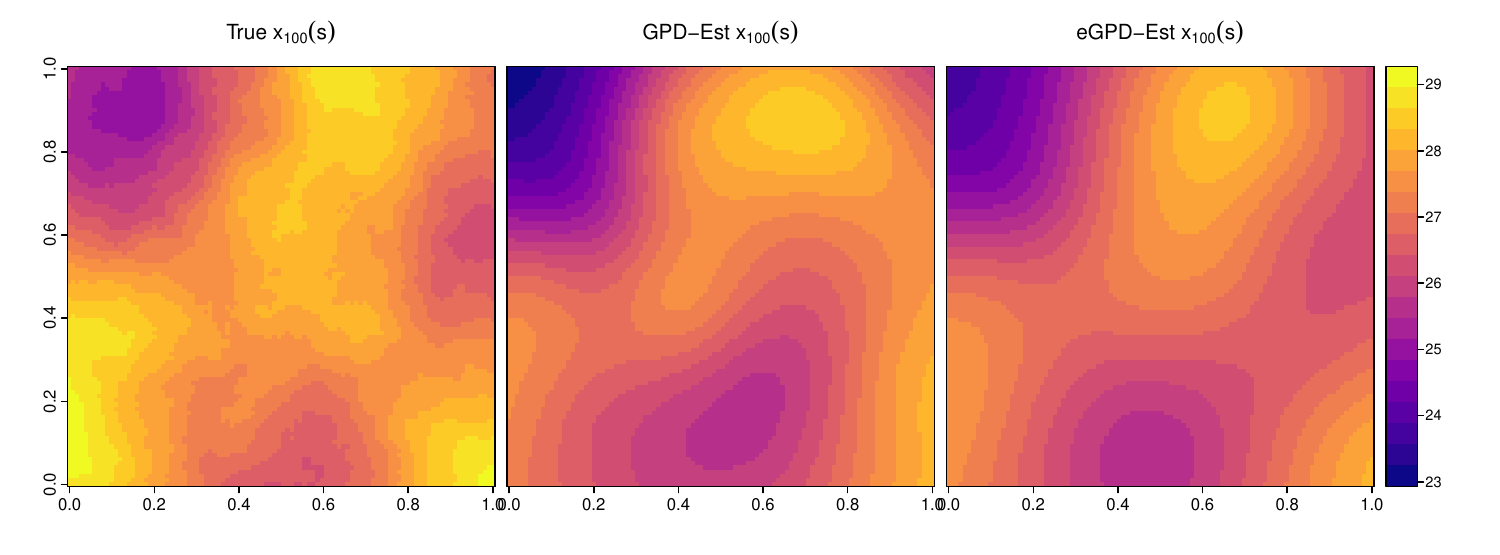}
    \caption{True and estimated 100-year return level $x_{100}(s)$ for GPD and eGPD when the threshold quantile at $\tau = 0.50$ is used.  }
    \label{fig:rl_tau_0.50}
\end{figure}


\begin{table}[t]
  \centering
  \caption{{Models} evaluated in {the} simulation{; $h_{\cdot,\text{tp},D}(s)$ denotes a
  thin plate regression spline with basis dimension $D$, and ``$1$'' a constant (intercept only).}}
  \label{tab:sim-models}
  \begin{tabular}{lcccc}
    \toprule
    Model & $u(s)$ & {$\log \psi(s)$ / $\log \sigma(s)$} & {$\gamma(s)$} & $\log \kappa(s)$ \\
    \midrule
    Quantile regression & $h_{u,\text{tp},D}(s)$ & $1$ & -- & -- \\
    GPD  & -- & $h_{\sigma,\text{tp},D}(s)$ & {$h_{\gamma,\text{tp},D}(s)$} & -- \\
    eGPD & -- & $h_{\sigma,\text{tp},D}(s)$ & {$h_{\gamma,\text{tp},D}(s)$} & $h_{\kappa,\text{tp},D}(s)$ \\
    \bottomrule
  \end{tabular}
\end{table}

\begin{algorithm}
  \caption{Simulation and estimation of spatial 100-year return levels}
  \label{alg:sim}
  \begin{algorithmic}[1]
    \Require Spatial domain $S$, test locations $S_{\text{test}} \subset S$, simulation length
      $T_{\text{sim}}${, threshold quantile $\tau$}
    \Ensure Estimated 100-year return levels $\widehat{x}_{100}(s)$ for $s \in S_{\text{test}}$
    \State {\textbf{for} $r=1,\dots,R$ \textbf{do} (replicates)}
    \State Generate locations $S_{\text{sim}} = \{s_1, \ldots, s_{J_{\text{sim}}}\}$ {independently and uniformly} on $S$
    \State Simulate {log-Gaussian} processes for $\alpha(s)$ and $\beta(s)$ at locations
      $s \in S_{\text{sim}} \cup S_{\text{test}}$
    \For{each $s \in S_{\text{test}}$}
      \State Compute the true 100-year return level $x_{100}(s)$ by
        $\bigl[F_{\text{Weib}}\bigl(x_{100}(s); \alpha(s), \beta(s)\bigr)\bigr]^{365} = 1 - 1/100$
    \EndFor
    \For{$t = 1, \ldots, T_{\text{sim}}$}
      \State Generate residuals $\{\tilde w(s,t) : s \in S_{\text{sim}}\}$ {from the zero-mean
        Gaussian process with covariance $\operatorname{Cov}(W(s,t), W(s',t))$}
      \For{each $s \in S_{\text{sim}}$}
        \State Compute observations
          $\tilde z(s,t) = F_{\text{Weib}}^{-1}\bigl(\Phi(\tilde w(s,t)); \alpha(s), \beta(s)\bigr)$
      \EndFor
    \EndFor
    \State Fit the quantile regression model to $\tilde z(s,t)$ for $s \in S_{\text{sim}}$,
      $t = 1, \ldots, T_{\text{sim}}$, and obtain thresholds $\widehat{u}(s)$
    \State Fit {the GPD and the eGPD models of Table~\ref{tab:sim-models}} to the exceedances
      $\tilde z(s,t) > \widehat{u}(s)$, $s \in S_{\text{sim}}$, obtaining
      {$\widehat{\sigma}(s)$ and {$\widehat{\gamma}(s)$}, and additionally $\widehat{\kappa}(s)$ for the eGPD}
    \For{each $s \in S_{\text{test}}$}
      \State Compute the estimated 100-year return level $\widehat{x}_{100}(s)$ {of each model}
        satisfying $\bigl\{\widehat{F}\bigl(\widehat{x}_{100}(s); s\bigr)\bigr\}^{365} = 1 - 1/100$
    \EndFor
    \State {\textbf{end for}}
    \State {Compute $\mathrm{RMSE}(s)$ over the $R$ replicates at each $s\in S_{\text{test}}$ for each model}
  \end{algorithmic}
\end{algorithm}

Figure~\ref{fig:realization-1} shows the true parameters $\alpha(s)$ and $\beta(s)$ of the {data-generating} model (i.e., the
Weibull distribution) over the grid, together with the realization of {$Z(s,1)$} for
$s \in S_{\text{test}}$.
{The scale field $\alpha(s)$ varies smoothly between roughly $12.8$ and $14.3$, with low values
in the north-west and in the lower centre of the domain and higher values along the eastern and
south-western edges. The shape field $\beta(s)$ lies between roughly $3.1$ and $3.6$; it is lowest in a
north--south band through the centre of the domain and highest near the western and eastern
edges. Because a large $\alpha(s)$ shifts the whole distribution upwards while a small $\beta(s)$
lengthens its upper tail, the spatial pattern of high quantiles is driven by the combination of the two
fields rather than by either one alone. In contrast to these smooth parameter surfaces, the single
realization $Z(s,1)$ is rough and noisy, reflecting the exponential covariance of the residual process
$W(s,t)$. This illustrates that the spatial signal of interest only becomes visible after aggregating
over many time points, which is what the GAM model will do here.}

Figure~\ref{fig:thesh_tau_0.50} presents the true and estimated threshold $u(s)$. The true threshold is defined as the
{median of the Weibull distribution at each location}, while the estimate is obtained from the
GAM-based quantile regression model specified in Table~\ref{tab:sim-models}, with $\tau = 0.50$.
The estimated threshold reproduces the largest features of the real surface in the northwest and lower center of the domain, as well as the high-threshold area in the south-east corner. Its range (approximately $11.6$ to $13.0$) is close to that of the true
surface. The estimate is visibly smoother and does not reproduce the small-scale fluctuations of
the true field, and the low region in the north-west is somewhat more pronounced in the estimate
than in the truth. These differences are small relative to the overall variation, so the threshold step
is not expected to be a major source of error in the subsequent return-level estimates.

Figure~\ref{fig:rl_tau_0.50} presents the true and estimated 100-year return level $x_{100}(s)$ for both GPD and eGPD
at $\tau = 0.50$.
{Since $u(s)$ and $x_{100}(s)$ are both quantiles of the same Weibull distribution at each
location, their spatial patterns are broadly similar, with low values in the north-west in both cases.
They are not identical, however, because the relative influence of the shape $\beta(s)$ increases with
the quantile level. The true $x_{100}(s)$ ranges from about $25.5$ to $29$, with its lowest values in the
north-west and near the east-centre of the domain and its highest values in a band running from
the top centre towards the south-west. Both models recover the dominant large-scale structure,
namely the low north-western corner, the high region in the upper centre and the moderate dip in
the lower centre. However, both estimates are shifted downwards relative to the truth: most of the
estimated surfaces lie between about $26$ and $28$, whereas most of the true surface lies between
$27$ and $29$. This downward bias is stronger for the GPD, which exaggerates the north-western
minimum (down to about $23$) and widens the low region in the lower centre. The eGPD estimate
is also smoother than the truth but stays closer to the true values, both in the north-west and along
the western edge, where it partly recovers the elevated return levels that the GPD misses. Hence,
at this low threshold the eGPD gives a visibly better reconstruction of the spatial pattern of
$x_{100}(s)$.}
{The reason for this difference is that the excesses of a Weibull variable over its median are far
from GPD distributed. As noted above, the convergence of Weibull excesses to the GPD limit is
slow, so a GPD fitted at $\tau = 0.50$ is misspecified and its bias is carried into the extrapolation to
the 100-year level. The eGPD, through the additional parameter $\kappa(s)$, models the behaviour of
the excesses close to the threshold separately from the tail, which absorbs much of this
sub-asymptotic misfit. This is in line with the second-order tail structure discussed in
{Section~\ref{sec:secondorder}}.}
 
\begin{figure}
    \centering
\includegraphics[width=0.45\linewidth, height=0.25\linewidth]{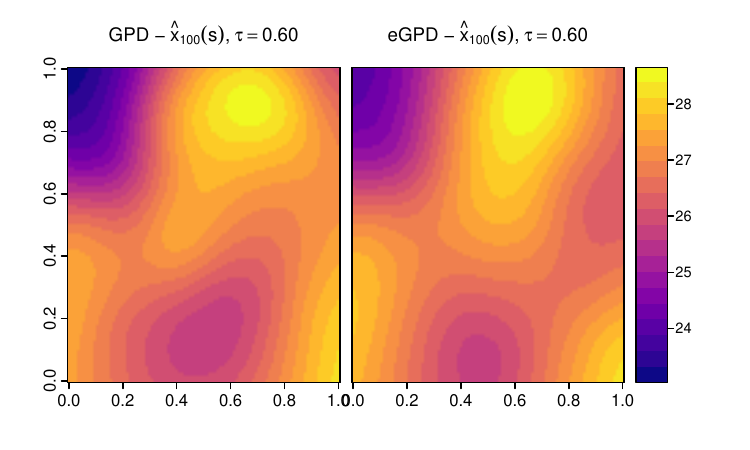}
\includegraphics[width=0.45\linewidth, height=0.25\linewidth]{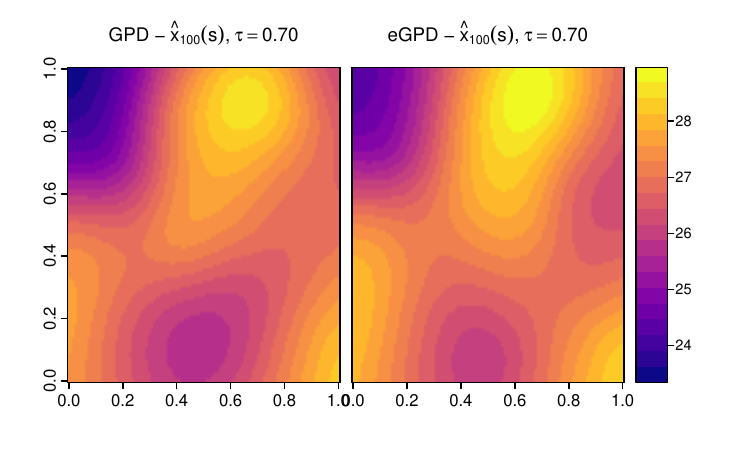}\\
\includegraphics[width=0.45\linewidth, height=0.25\linewidth]{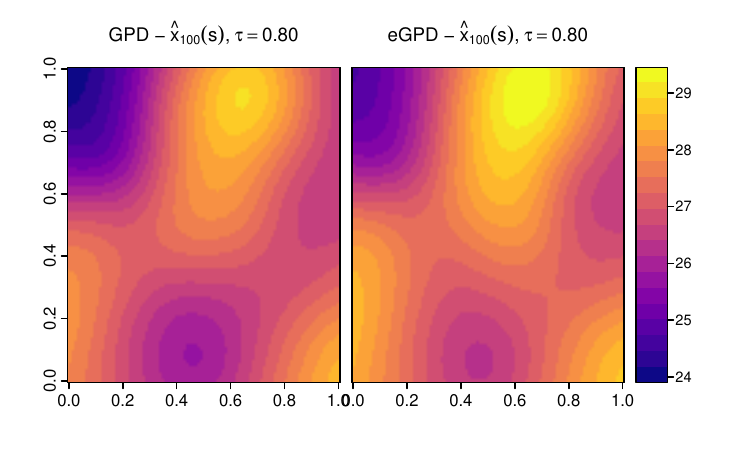}
\includegraphics[width=0.45\linewidth, height=0.25\linewidth]{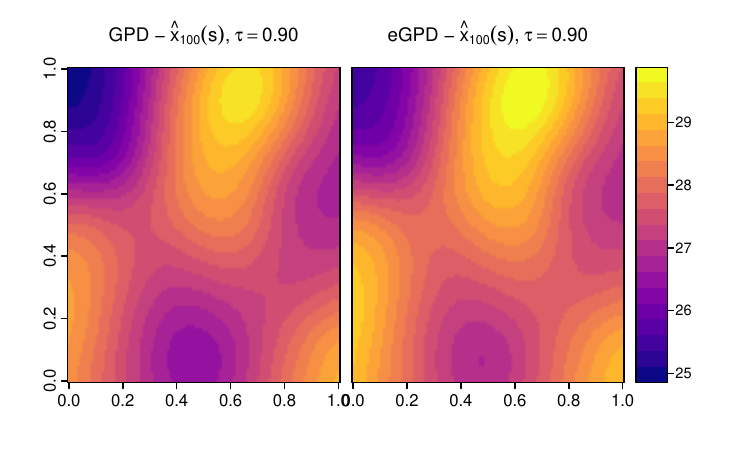}\\
\includegraphics[width=0.45\linewidth, height=0.25\linewidth]{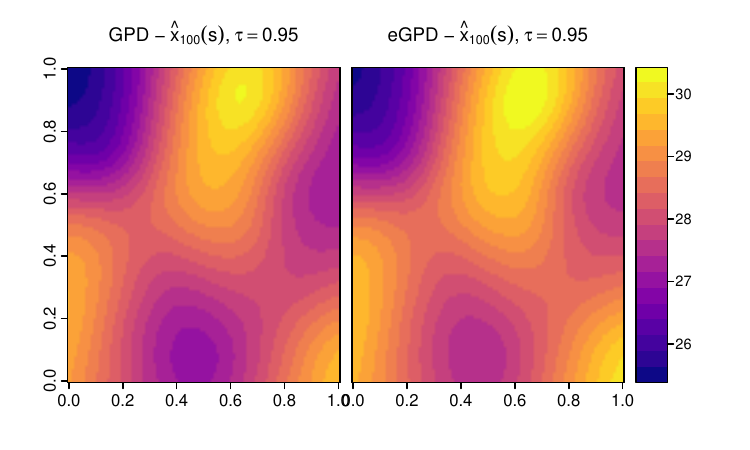}
\includegraphics[width=0.45\linewidth, height=0.25\linewidth]{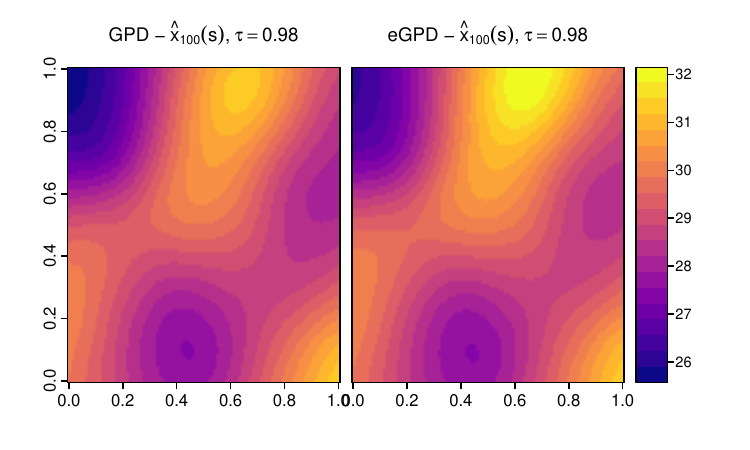}
    \caption{{Estimated 100-year return level $\widehat x_{100}(s)$ for the GPD and the eGPD for threshold quantiles $\tau=0.60, 0.70, 0.80, 0.90, 0.95, 0.98$ (one replicate).}}
    \label{fig:rl_vtau}
\end{figure}

Figure~\ref{fig:rl_vtau} extends this comparison across {the threshold quantiles
$\tau = 0.60, 0.70, 0.80, 0.90, 0.95, 0.98$}.
{For $\tau \le 0.70$ the GPD and eGPD surfaces differ in the same direction as in Figure~\ref{fig:rl_tau_0.50}.
The GPD shows a more pronounced low region in the lower centre and a weaker northeastern
maximum. As $\tau$ increases, the two estimated surfaces become progressively more similar, and
for $\tau \ge 0.80$ they are almost indistinguishable {in this replicate}. This is expected, because at high thresholds
the excesses are close to their GPD limit, so the extra flexibility of the eGPD is no longer needed
and the two models describe essentially the same tail. A second feature of Figure~\ref{fig:rl_vtau} is that the
overall level of the estimates increases with $\tau$. The upper end of the colour scale rises from
about $28.5$ at $\tau = 0.60$ to about $30$ at $\tau = 0.95$. The downward bias seen at low
thresholds therefore decreases as $\tau$ increases, but at the highest thresholds the north-eastern
maximum exceeds the largest true value of about $29$, indicating some overestimation of the
highest return levels. Together with the sharper local features near the upper boundary of the
domain for $\tau = 0.95$ and $0.98$, this points to increased estimation variability as the number of
exceedances decreases.}

\newpage
\section{Additional tables and figures for the application}\label{sec:supp-app}

\begin{table}[htbp]
\centering
\caption{Effective degrees of freedom for smooth terms in eGPD-power for varying threshold quantile levels $\tau$.}
\begin{tabular}{lccccc}
\hline
$\tau$&Smooth term & $\sigma(s,t)$ & {$\gamma(s,t)$} &  $\kappa(s,t)$ \\
\hline
0.50&$\tilde{h}(h^{*}_{tp,\ast}(s), h^{*}_{cc,\ast}(t_{cyc}))$
& 144.13 (159) & 102.24 (119) & 132.00 (159)  \\

&$h^{*}_{nc,\ast}(mws(s))$
& 13.07 (14) & --- (---) & --- (---)  \\

0.60&$\tilde{h}(h^{*}_{tp,\ast}(s), h^{*}_{cc,\ast}(t_{cyc}))$
& 143.20 (159) & 100.93 (119) & 145.77    (159)  \\ 

&$h^{*}_{nc,\ast}(mws(s))$
& 13.08 (14) & --- (---) & --- (---)   \\

0.70&$\tilde{h}(h^{*}_{tp,\ast}(s), h^{*}_{cc,\ast}(t_{cyc}))$
&139.16 (159) & 93.09 (119) & 112.39 (159)  \\

&$h^{*}_{nc,\ast}(mws(s))$
& 12.71(14) & --- (---) & --- (---) \\

0.80&$\tilde{h}(h^{*}_{tp,\ast}(s), h^{*}_{cc,\ast}(t_{cyc}))$
& 134.15  (159) & 85.52 (119) & 114.49 (159)  \\

&$h^{*}_{nc,\ast}(mws(s))$
& 12.60 (14) & --- (---) & --- (---)  \\

0.90&$\tilde{h}(h^{*}_{tp,\ast}(s), h^{*}_{cc,\ast}(t_{cyc}))$
& 123.33  (159) & 64.07 (119) & 86.77 (159)  \\

&$h^{*}_{nc,\ast}(mws(s))$
& 12.07 (14) & --- (---) & --- (---) \\

0.95&$\tilde{h}(h^{*}_{tp,\ast}(s), h^{*}_{cc,\ast}(t_{cyc}))$
& 101.74 (159) & 33.85 (119) & 78.76(159)  \\

&$h^{*}_{nc,\ast}(mws(s))$
& 10.17 (14) & --- (---) & --- (---)  \\

0.97&$\tilde{h}(h^{*}_{tp,\ast}(s), h^{*}_{cc,\ast}(t_{cyc}))$
& 93.72(159) & 28.99(119) & 51.52(159)  \\

&$h^{*}_{nc,\ast}(mws(s))$
& 8.54(14) & --- (---) & --- (---)  \\

\hline
\end{tabular}\label{tab:EDF-power}
\end{table}


\begin{table}[htbp]
\centering
\caption{Effective degrees of freedom for smooth terms in eGPD-tnormal for varying threshold quantile levels $\tau$.}
\begin{tabular}{lccccc}
\hline
$\tau$&Smooth term & $\sigma(s,t)$ & {$\gamma(s,t)$} &  $\kappa(s,t)$ \\
\hline
0.50&$\tilde{h}(h^{*}_{tp,\ast}(s), h^{*}_{cc,\ast}(t_{cyc}))$
& 143.19 (159) & 101.02 (119) & 144.57 (159)  \\

&$h^{*}_{nc,\ast}(mws(s))$
& 13.00 (14) & --- (---) & --- (---)  \\

0.60&$\tilde{h}(h^{*}_{tp,\ast}(s), h^{*}_{cc,\ast}(t_{cyc}))$
& 143.77 (159) & 100.85 (119) & 145.31    (159)  \\

&$h^{*}_{nc,\ast}(mws(s))$
& 13.07 (14) & --- (---) & --- (---)   \\

0.70&$\tilde{h}(h^{*}_{tp,\ast}(s), h^{*}_{cc,\ast}(t_{cyc}))$
& 153.72 (159) & 54.74 (119) & 58.06 (159)  \\

&$h^{*}_{nc,\ast}(mws(s))$
& 13.90(14) & --- (---) & --- (---) \\

0.80&$\tilde{h}(h^{*}_{tp,\ast}(s), h^{*}_{cc,\ast}(t_{cyc}))$
& 152.73  (159) & 48.26 (119) &  46.48 (159)  \\

&$h^{*}_{nc,\ast}(mws(s))$
&  13.85 (14) & --- (---) & --- (---)  \\

0.90&$\tilde{h}(h^{*}_{tp,\ast}(s), h^{*}_{cc,\ast}(t_{cyc}))$
& 130.62  (159) & 72.42 (119) & 1.79 (159)  \\

&$h^{*}_{nc,\ast}(mws(s))$
& 12.14 (14) & --- (---) & --- (---) \\

0.95&$\tilde{h}(h^{*}_{tp,\ast}(s), h^{*}_{cc,\ast}(t_{cyc}))$
& 106.99 (159) & 45.77 (119) & 3.4 (159)  \\

&$h^{*}_{nc,\ast}(mws(s))$
& 9.61 (14) & --- (---) & --- (---)  \\

0.97&$\tilde{h}(h^{*}_{tp,\ast}(s), h^{*}_{cc,\ast}(t_{cyc}))$
& 122.61(159) & 22.07  (119) & 2(159)  \\

&$h^{*}_{nc,\ast}(mws(s))$
& 13.14 (14) & --- (---) & --- (---)  \\

\hline
\end{tabular}\label{tab:EDF-normal}
\end{table}


\begin{table}[htbp]
\centering
\caption{Effective degrees of freedom for smooth terms in {eGPD-tbeta} for varying threshold quantile levels $\tau$.}
\begin{tabular}{lccccc}
\hline
$\tau$&Smooth term & $\sigma(s,t)$ & {$\gamma(s,t)$} &  $\kappa(s,t)$ \\
\hline
0.50&$\tilde{h}(h^{*}_{tp,\ast}(s), h^{*}_{cc,\ast}(t_{cyc}))$
& 143.20 (159) & 99.37 (119) & 118.33 (159)  \\

&$h^{*}_{nc,\ast}(mws(s))$
& 13.09 (14) & --- (---) & --- (---)  \\

0.60&$\tilde{h}(h^{*}_{tp,\ast}(s), h^{*}_{cc,\ast}(t_{cyc}))$
& 141.56 (159) & 97.6 (119) & 112.27    (159)  \\

&$h^{*}_{nc,\ast}(mws(s))$
& 13.20 (14) & --- (---) & --- (---)   \\

0.70&$\tilde{h}(h^{*}_{tp,\ast}(s), h^{*}_{cc,\ast}(t_{cyc}))$
& 138.79 (159) & 90.63 (119) & 110.17 (159)  \\

&$h^{*}_{nc,\ast}(mws(s))$
& 12.60(14) & --- (---) & --- (---) \\

0.80&$\tilde{h}(h^{*}_{tp,\ast}(s), h^{*}_{cc,\ast}(t_{cyc}))$
& 134.12  (159) & 80.91 (119) & 104.54 (159)  \\

&$h^{*}_{nc,\ast}(mws(s))$
& 12.64 (14) & --- (---) & --- (---)  \\

0.90&$\tilde{h}(h^{*}_{tp,\ast}(s), h^{*}_{cc,\ast}(t_{cyc}))$
& 123.15  (159) & 55.84 (119) & 77.27 (159)  \\

&$h^{*}_{nc,\ast}(mws(s))$
& 11.88 (14) & --- (---) & --- (---) \\

0.95&$\tilde{h}(h^{*}_{tp,\ast}(s), h^{*}_{cc,\ast}(t_{cyc}))$
& 98.80 (159) & 22.35 (119) & 78.31 (159)  \\

&$h^{*}_{nc,\ast}(mws(s))$
& 9.34 (14) & --- (---) & --- (---)  \\

0.97&$\tilde{h}(h^{*}_{tp,\ast}(s), h^{*}_{cc,\ast}(t_{cyc}))$
& 89.40(159) & 15.25 (119) & 51.4(159)  \\

&$h^{*}_{nc,\ast}(mws(s))$
& 7.93 (14) & --- (---) & --- (---)  \\

\hline
\end{tabular}\label{tab:EDF-beta}
\end{table}

\begin{figure}
\includegraphics[width=0.5\linewidth, height=0.30\linewidth]{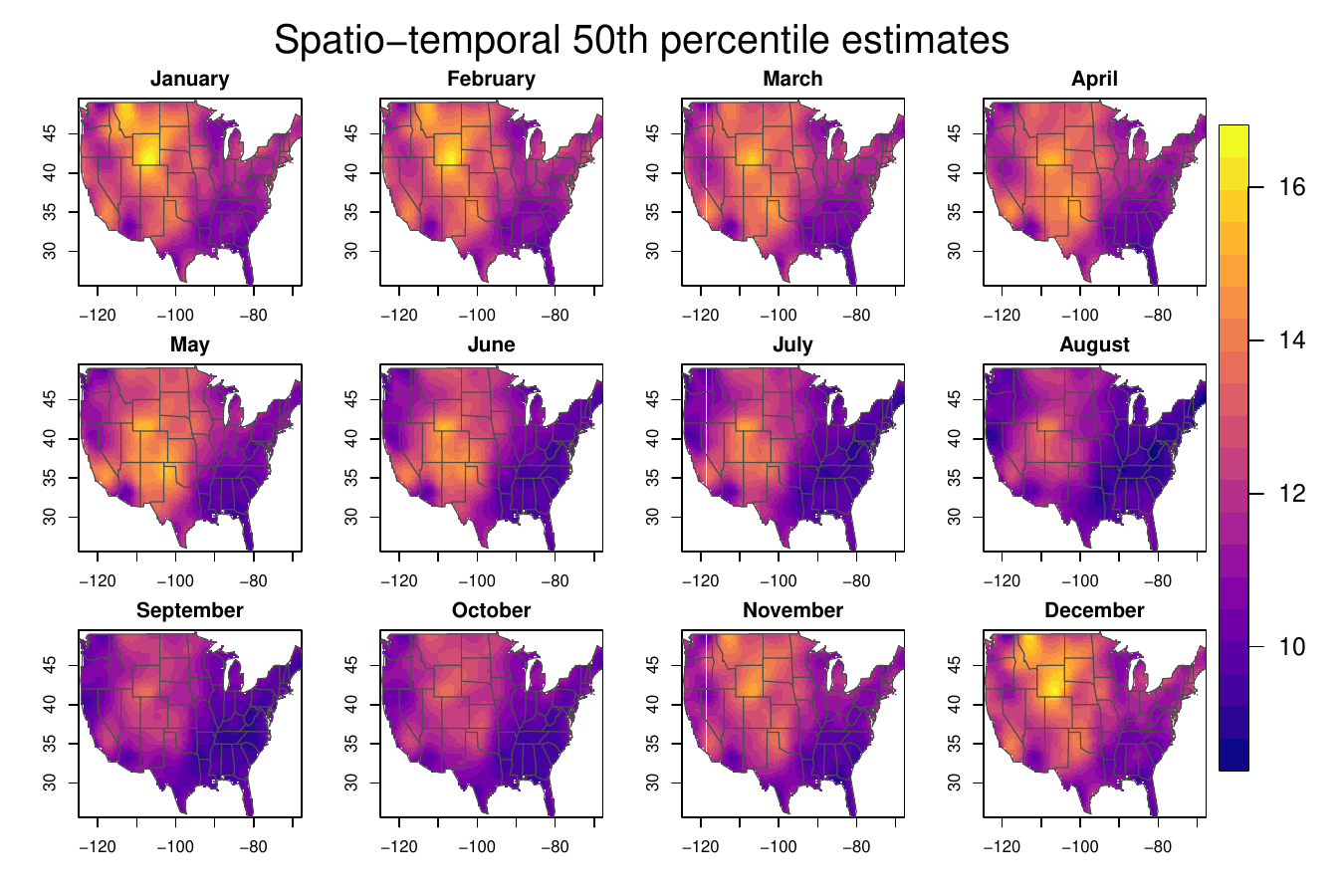}
\includegraphics[width=0.5\linewidth, height=0.30\linewidth]{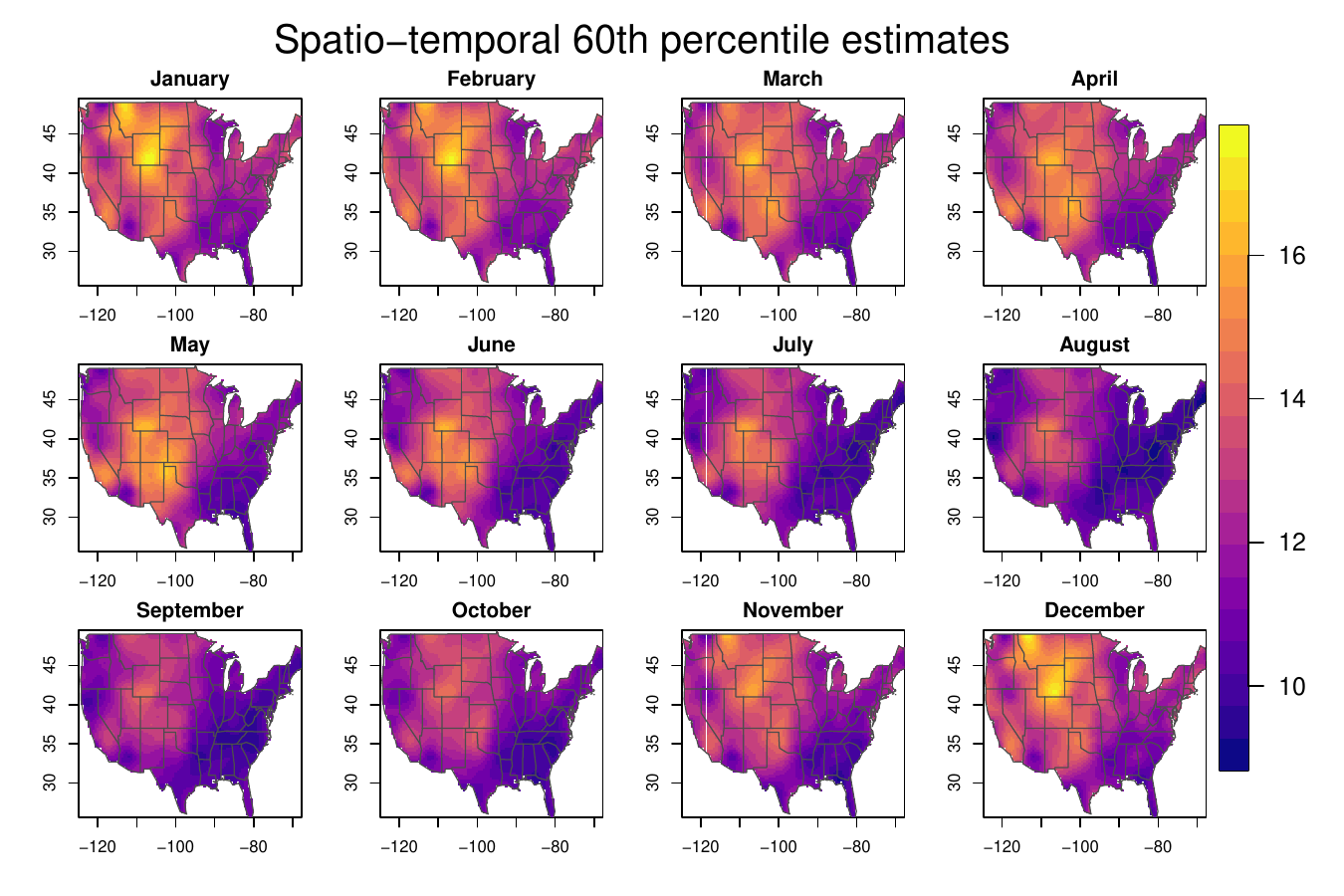}
\includegraphics[width=0.5\linewidth, height=0.30\linewidth]{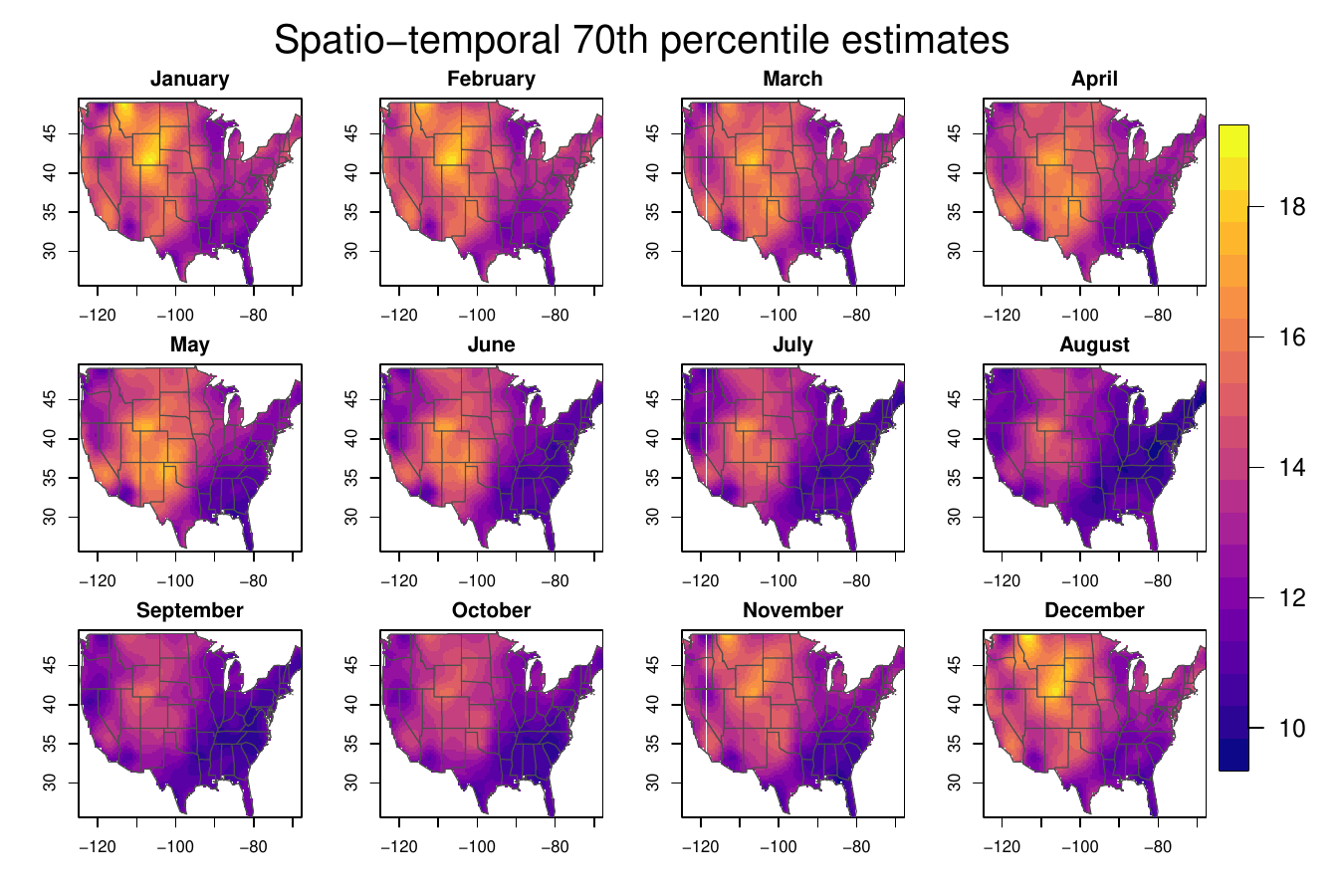}
\includegraphics[width=0.5\linewidth, height=0.30\linewidth]{Figs/thresh-tau80.pdf}
\includegraphics[width=0.5\linewidth, height=0.30\linewidth]{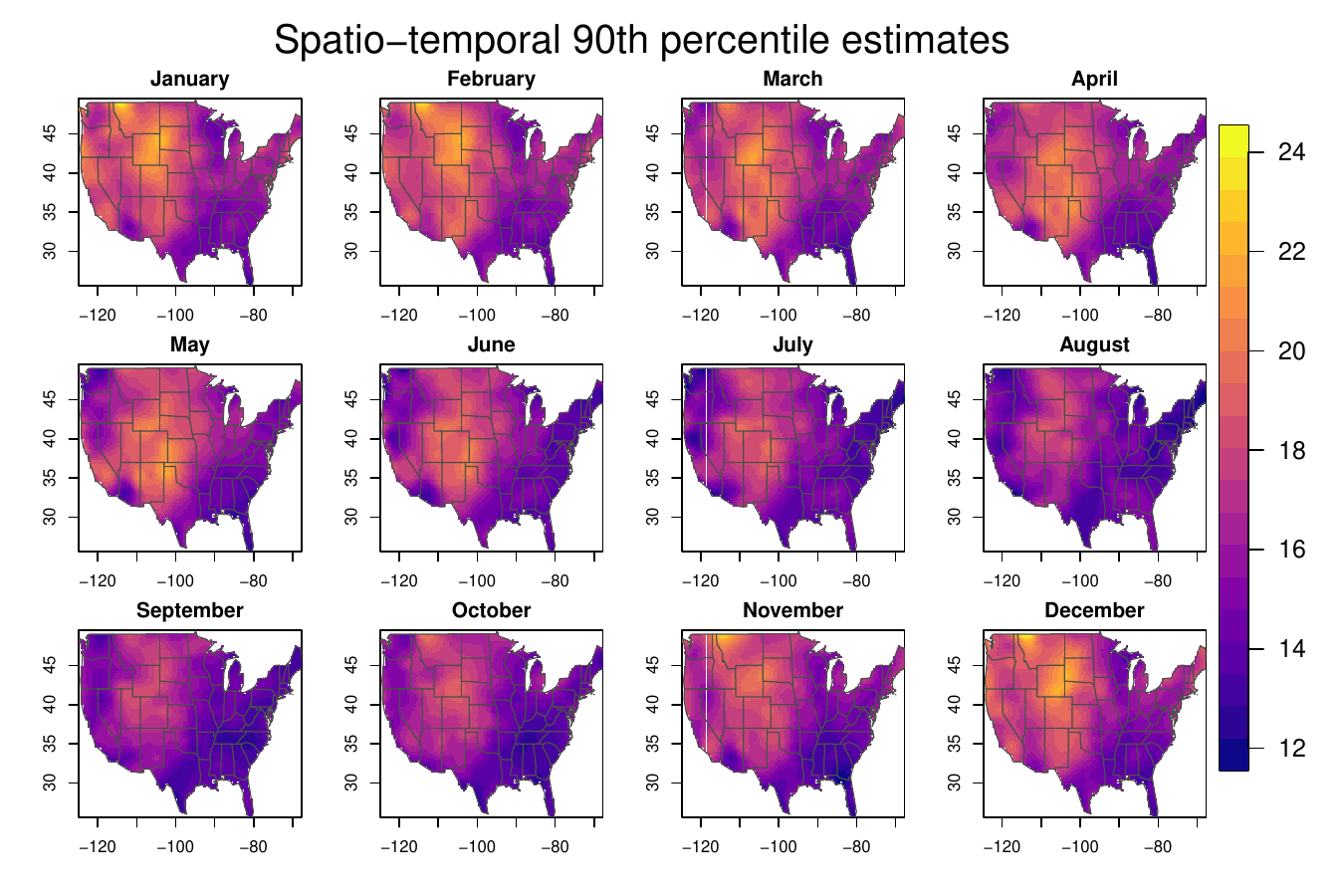}
\includegraphics[width=0.5\linewidth, height=0.30\linewidth]{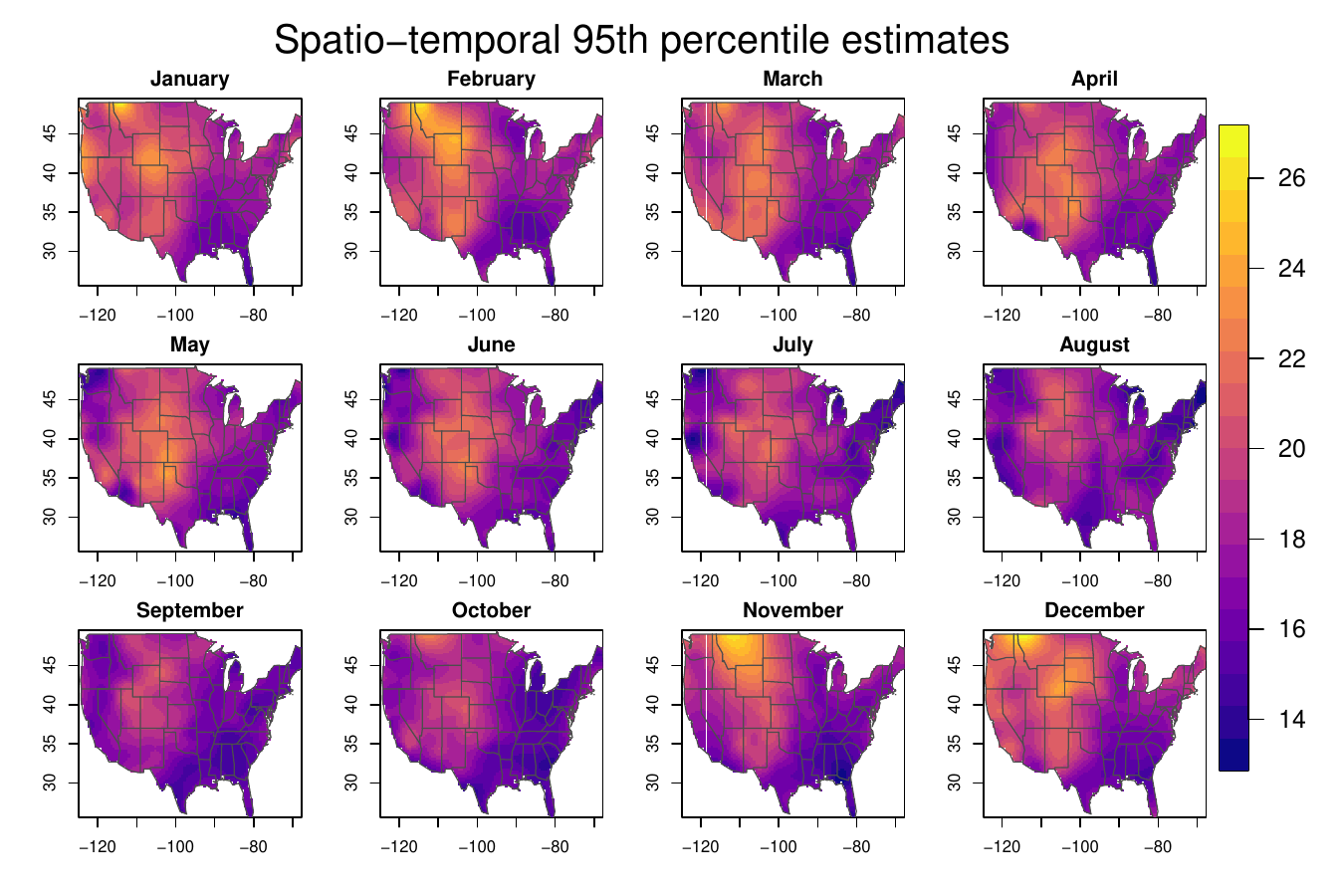}
\includegraphics[width=0.5\linewidth, height=0.30\linewidth]{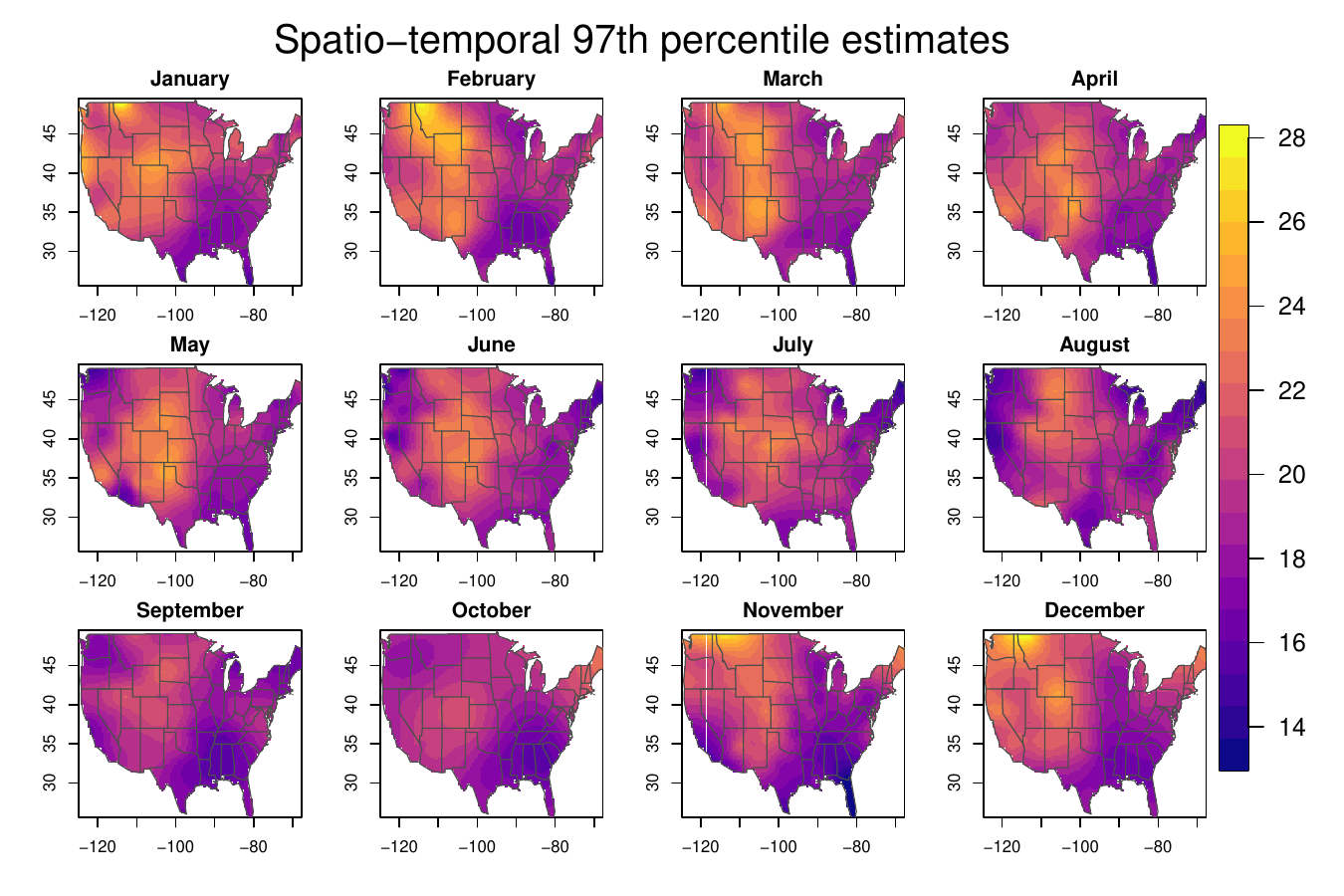}
    \caption{{Estimated threshold $u_{\tau,t}(s)$ on the 10th day of each month for $\tau=0.50,0.60,0.70,0.80,0.90,0.95,0.97$.}}
    \label{fig:thresh_tau}
\end{figure}

\begin{figure}
\includegraphics[width=0.5\linewidth, height=0.30\linewidth]{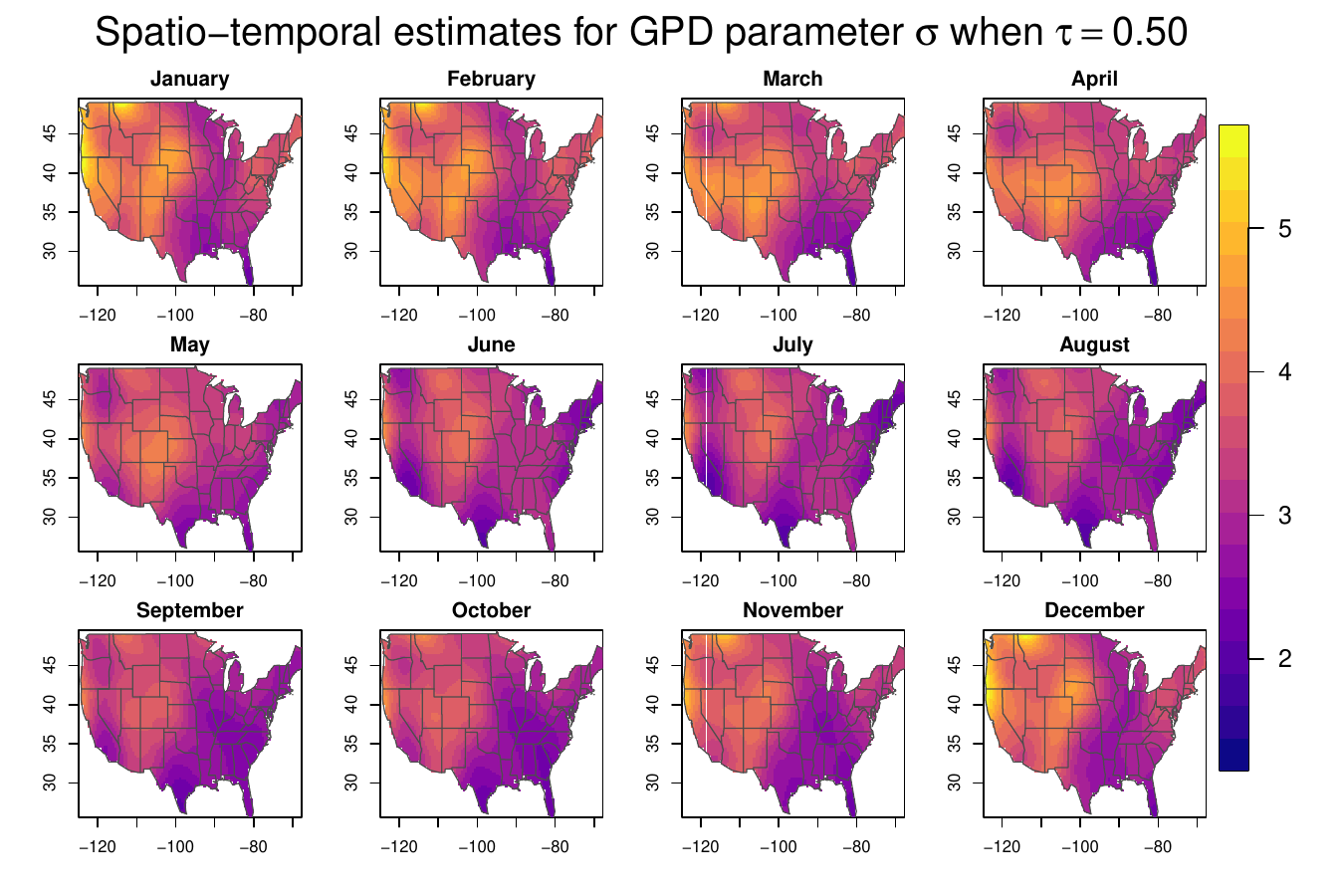}
\includegraphics[width=0.5\linewidth, height=0.30\linewidth]{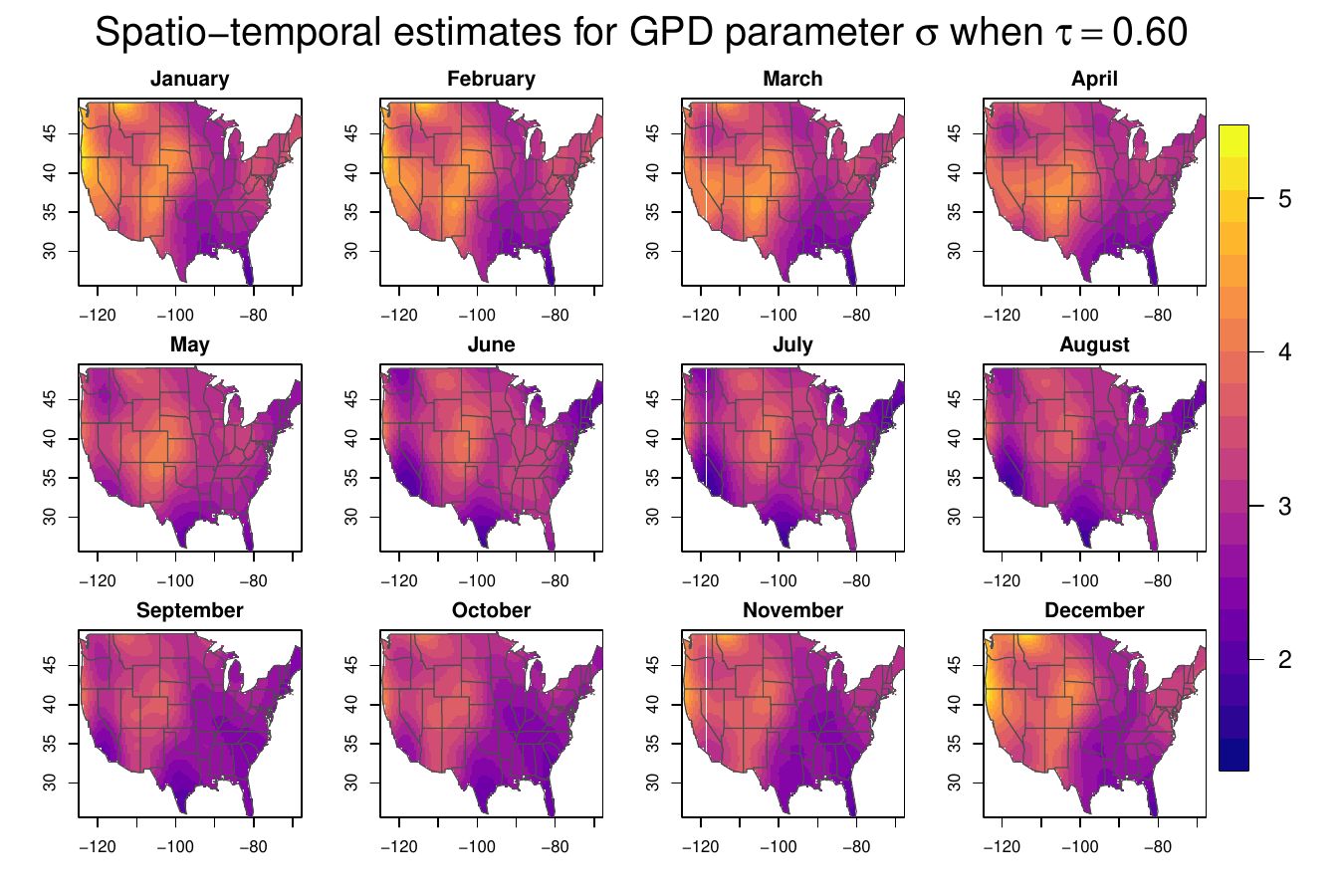}
\includegraphics[width=0.5\linewidth, height=0.30\linewidth]{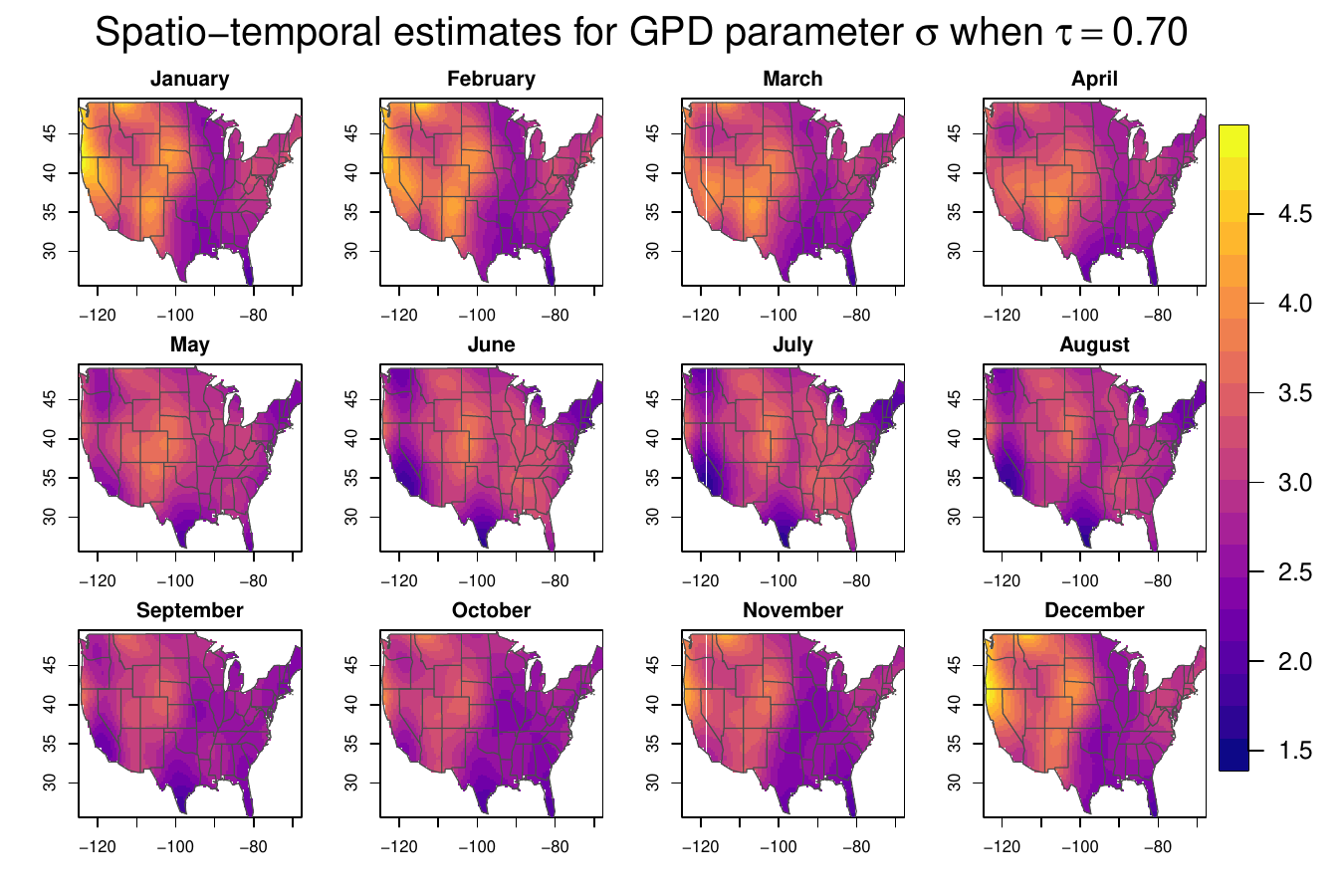}
\includegraphics[width=0.5\linewidth, height=0.30\linewidth]{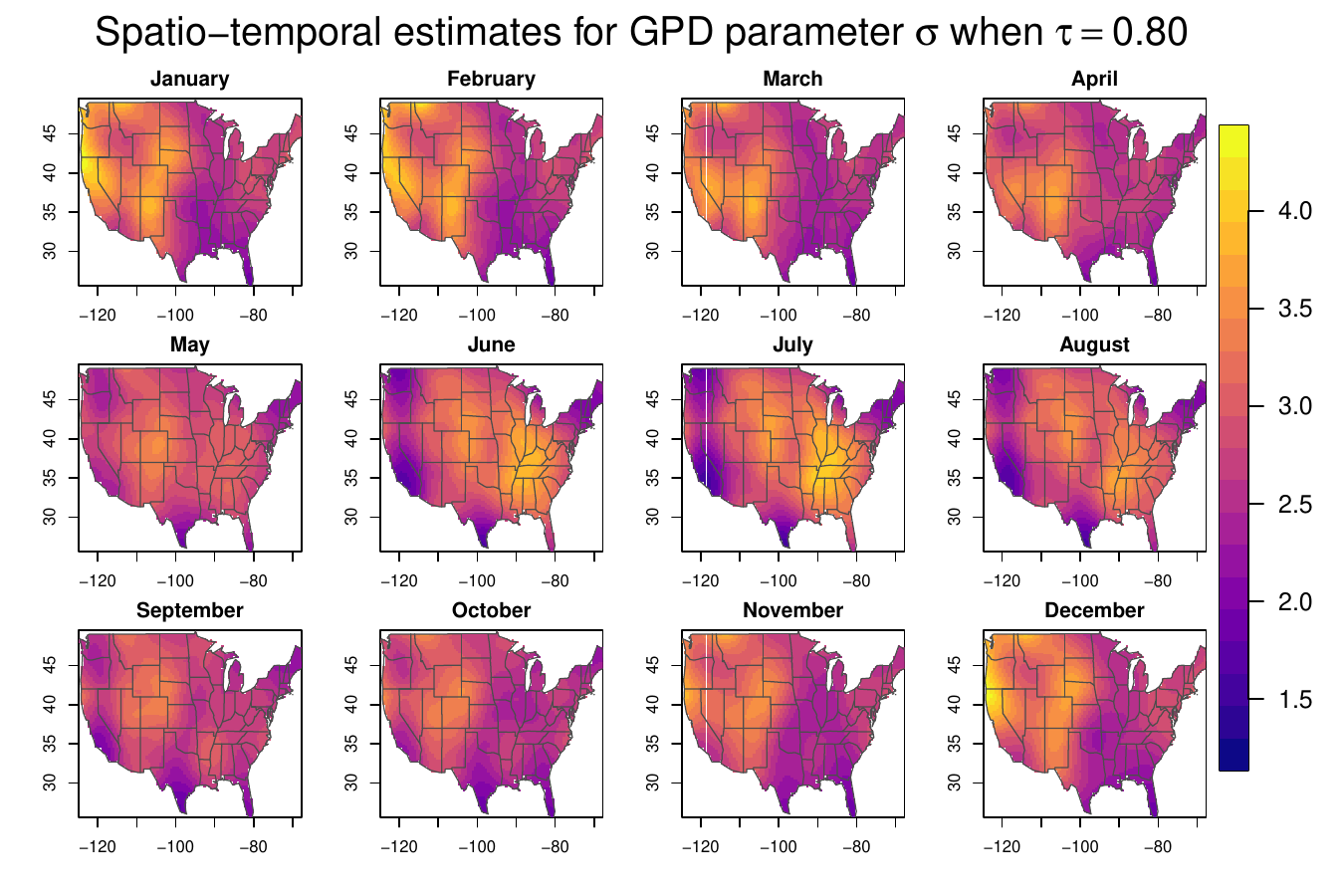}
\includegraphics[width=0.5\linewidth, height=0.30\linewidth]{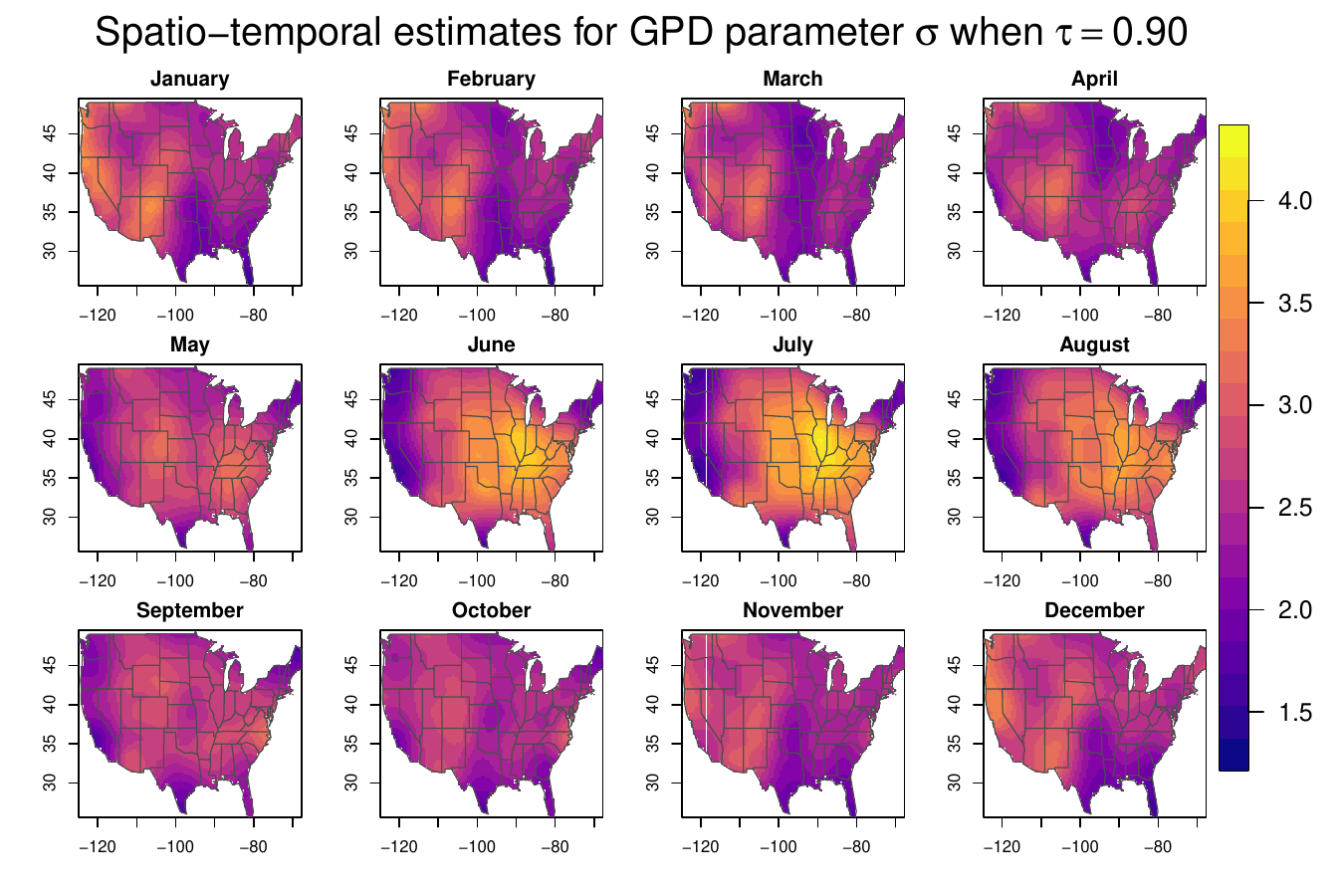}
\includegraphics[width=0.5\linewidth, height=0.30\linewidth]{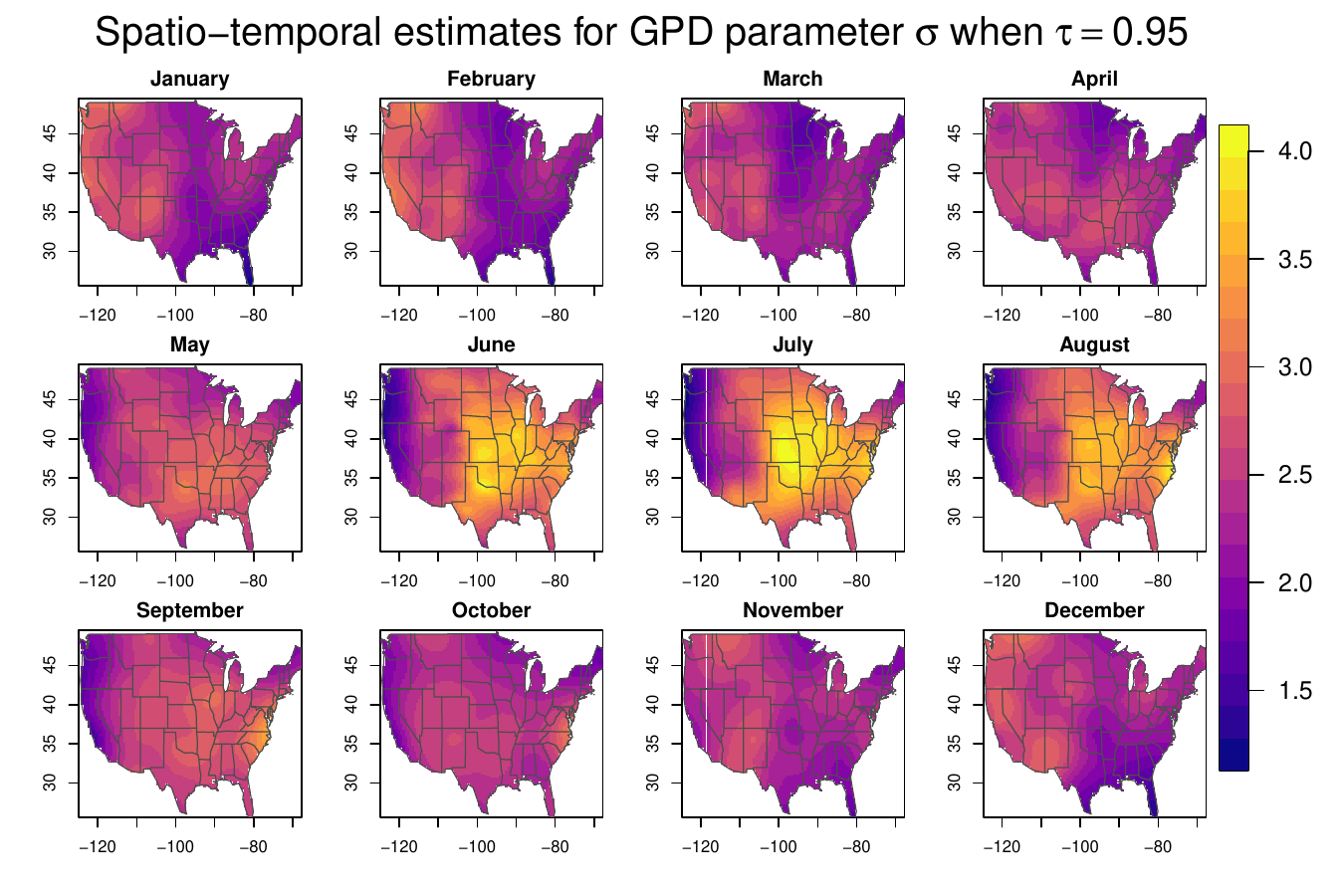}
\includegraphics[width=0.5\linewidth, height=0.30\linewidth]{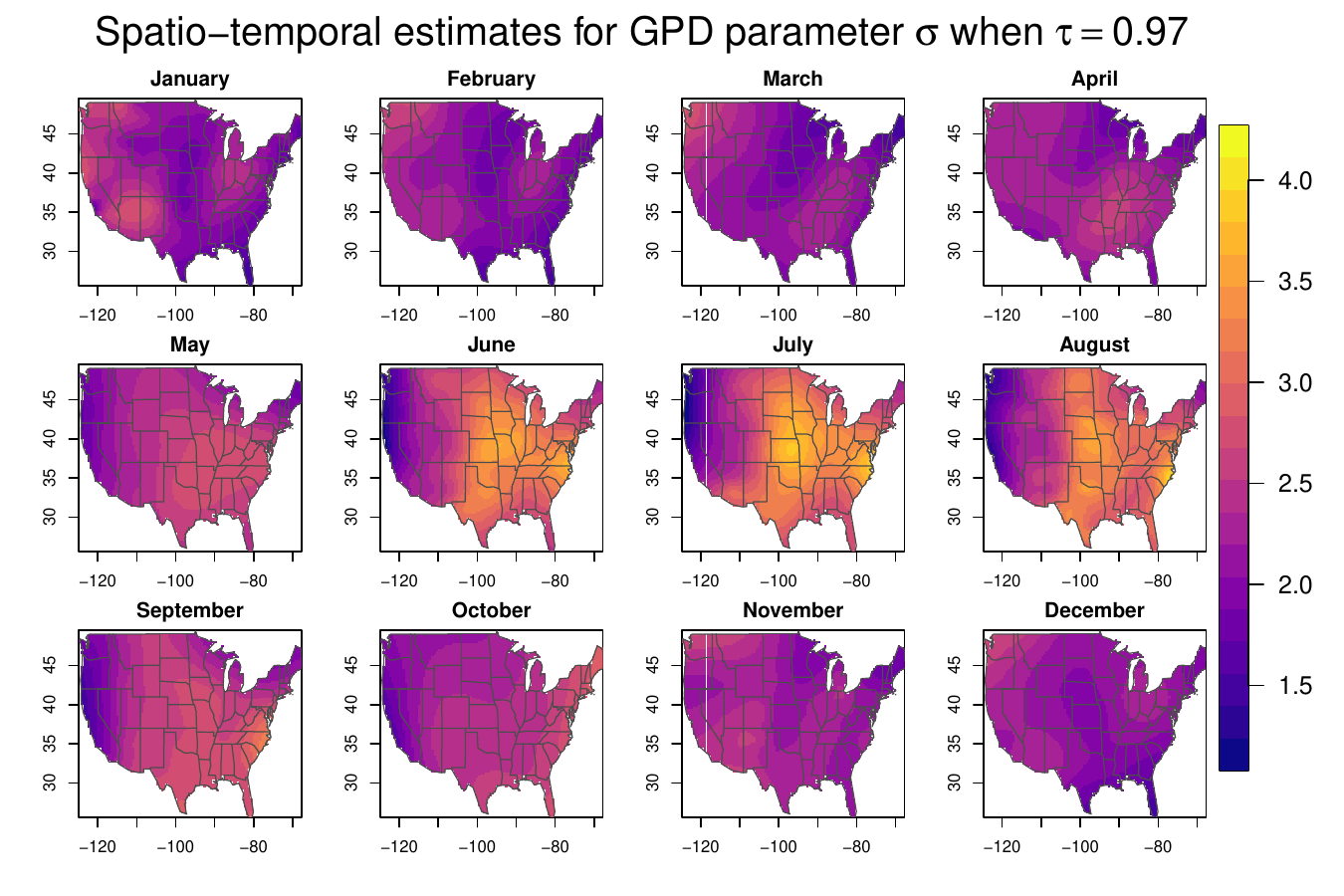}
    \caption{{Estimated GPD scale $\sigma_t(s)$ on the 10th day of each month for $\tau=0.50,\dots,0.97$.}}
    \label{fig:sigma_gpd_tau}
\end{figure}

\begin{figure}
\includegraphics[width=0.5\linewidth, height=0.30\linewidth]{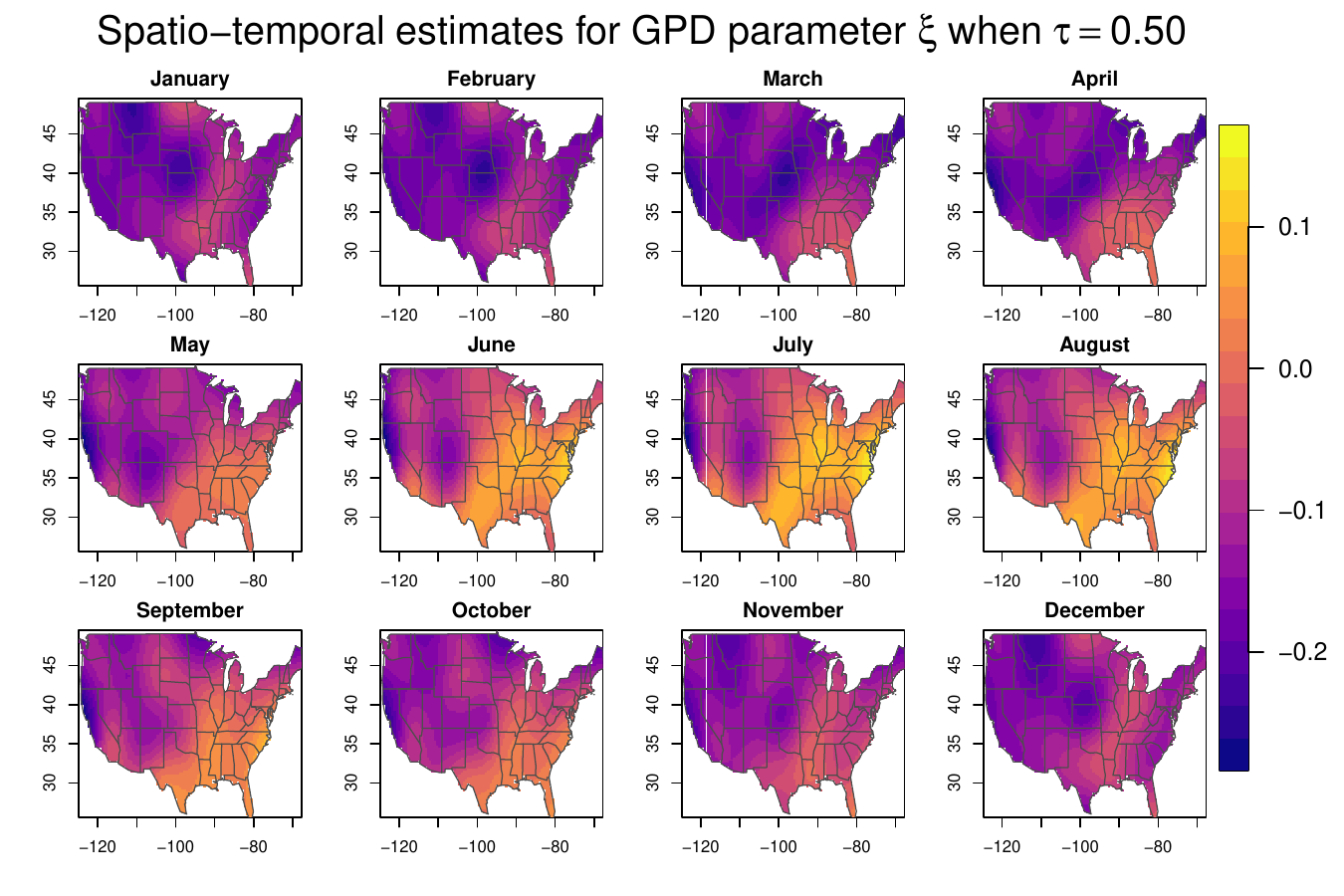}
\includegraphics[width=0.5\linewidth, height=0.30\linewidth]{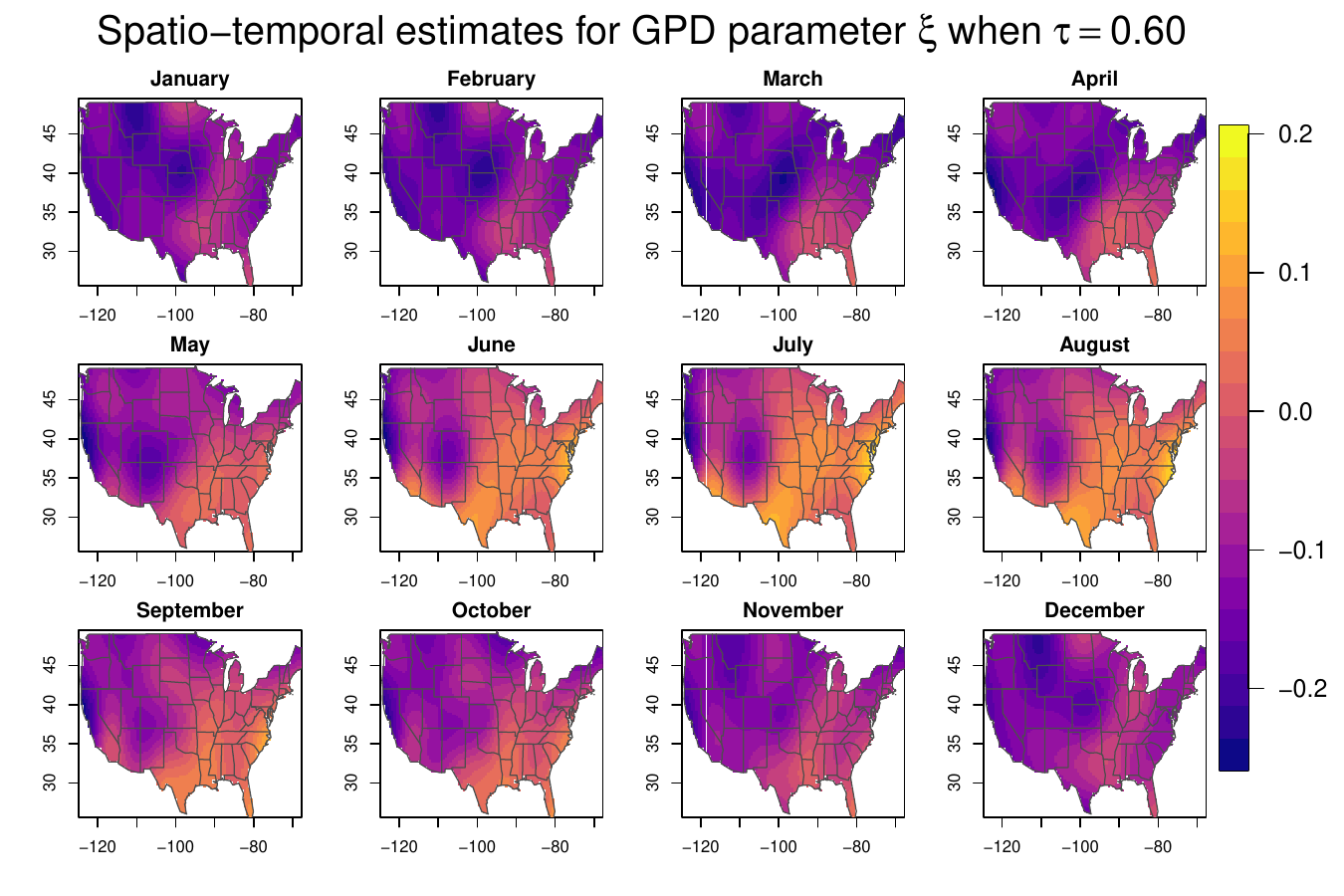}
\includegraphics[width=0.5\linewidth, height=0.30\linewidth]{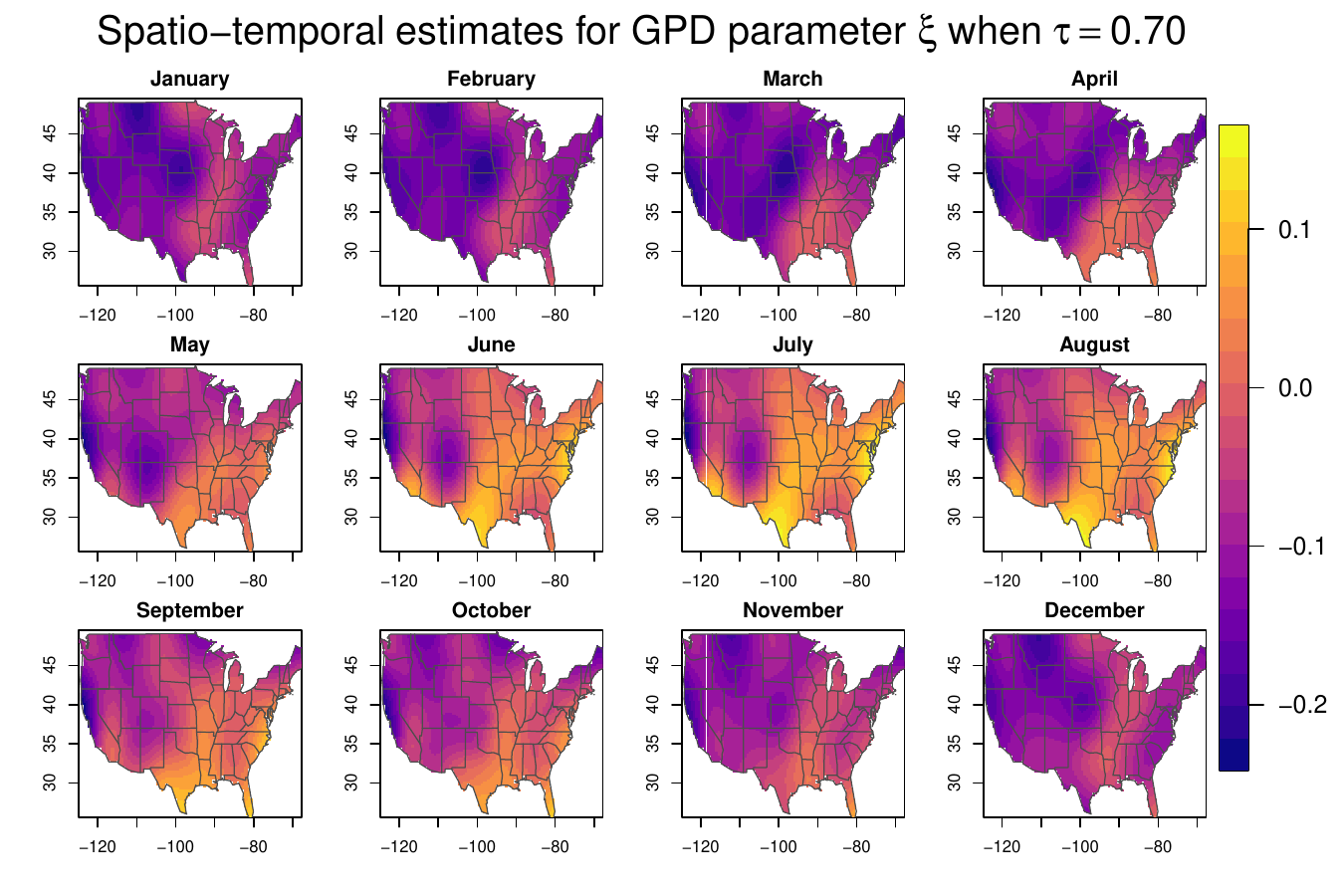}
\includegraphics[width=0.5\linewidth, height=0.30\linewidth]{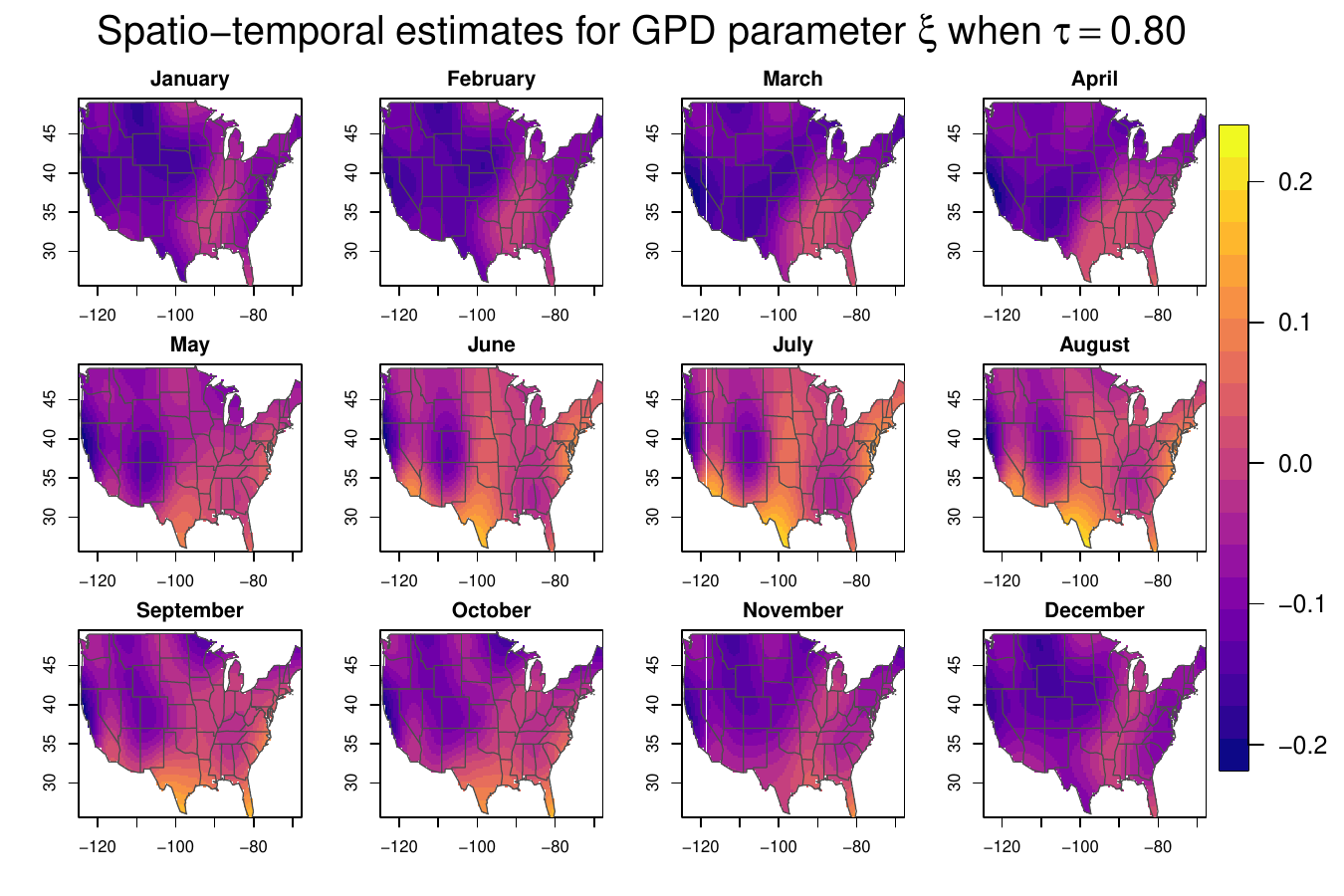}
\includegraphics[width=0.5\linewidth, height=0.30\linewidth]{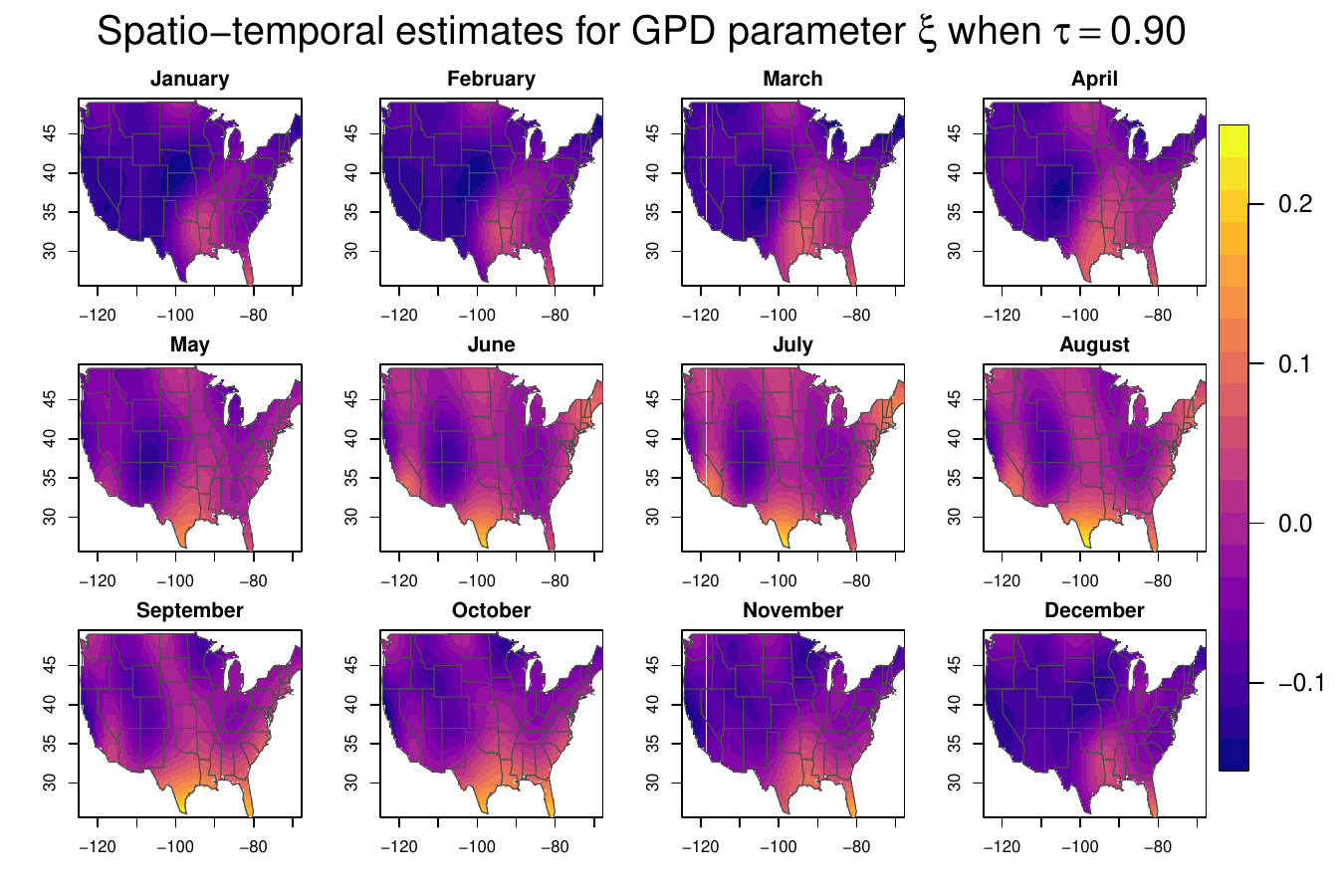}
\includegraphics[width=0.5\linewidth, height=0.30\linewidth]{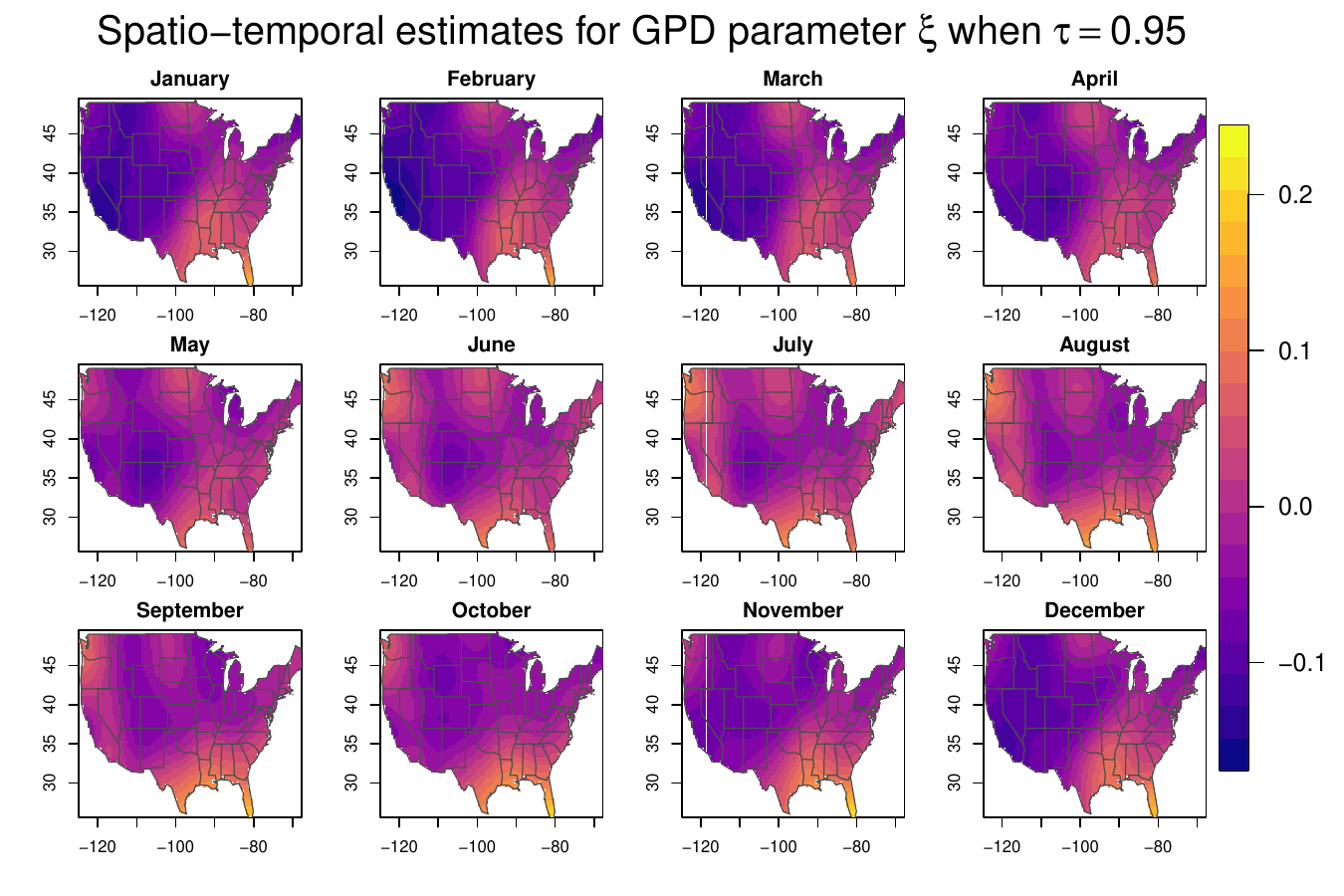}
\includegraphics[width=0.5\linewidth, height=0.30\linewidth]{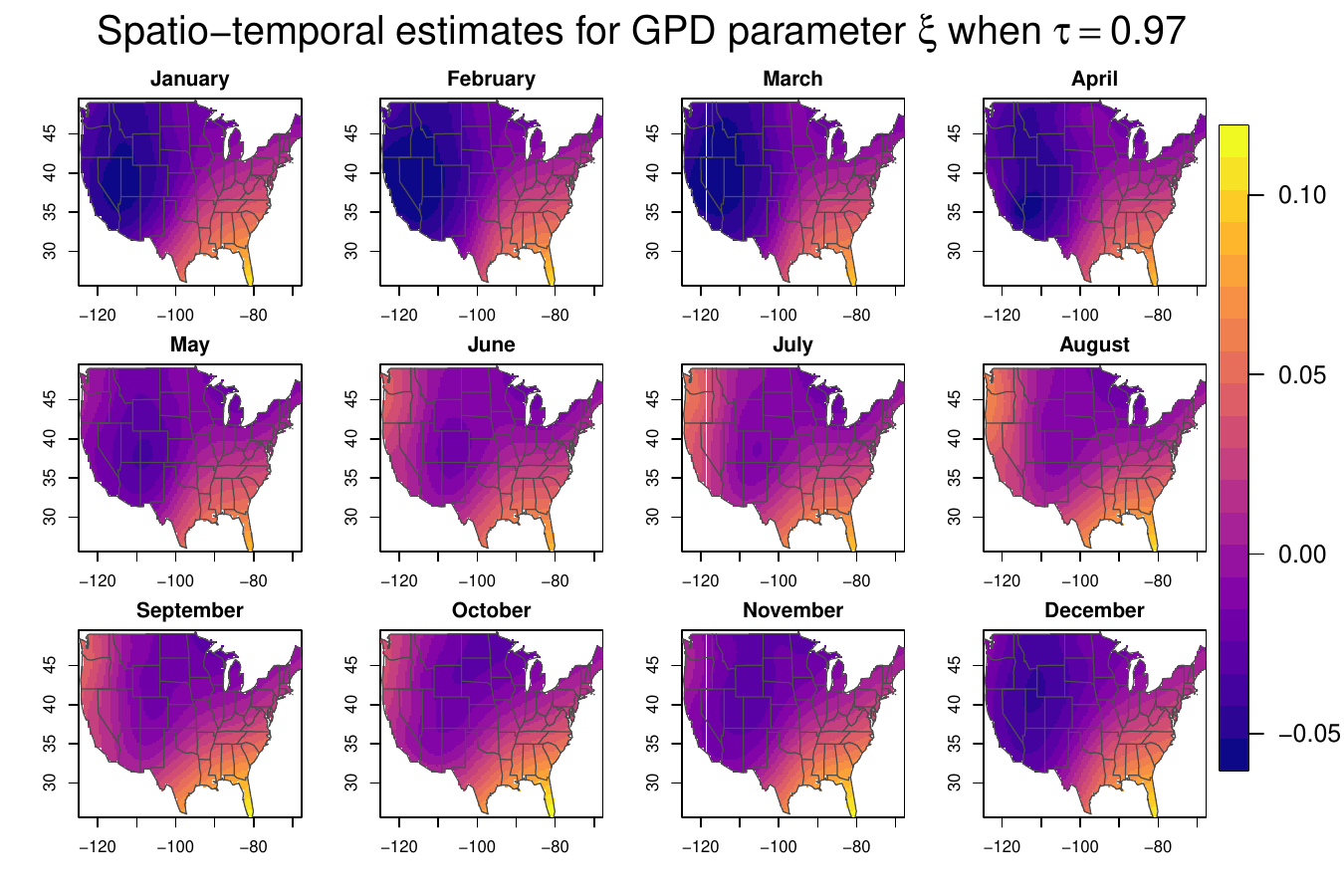}
    \caption{{Estimated GPD shape $\gamma_t(s)$ on the 10th day of each month for $\tau=0.50,\dots,0.97$.}}
    \label{fig:shape_gpd_tau}
\end{figure}

\begin{figure}
\includegraphics[width=0.5\linewidth, height=0.30\linewidth]{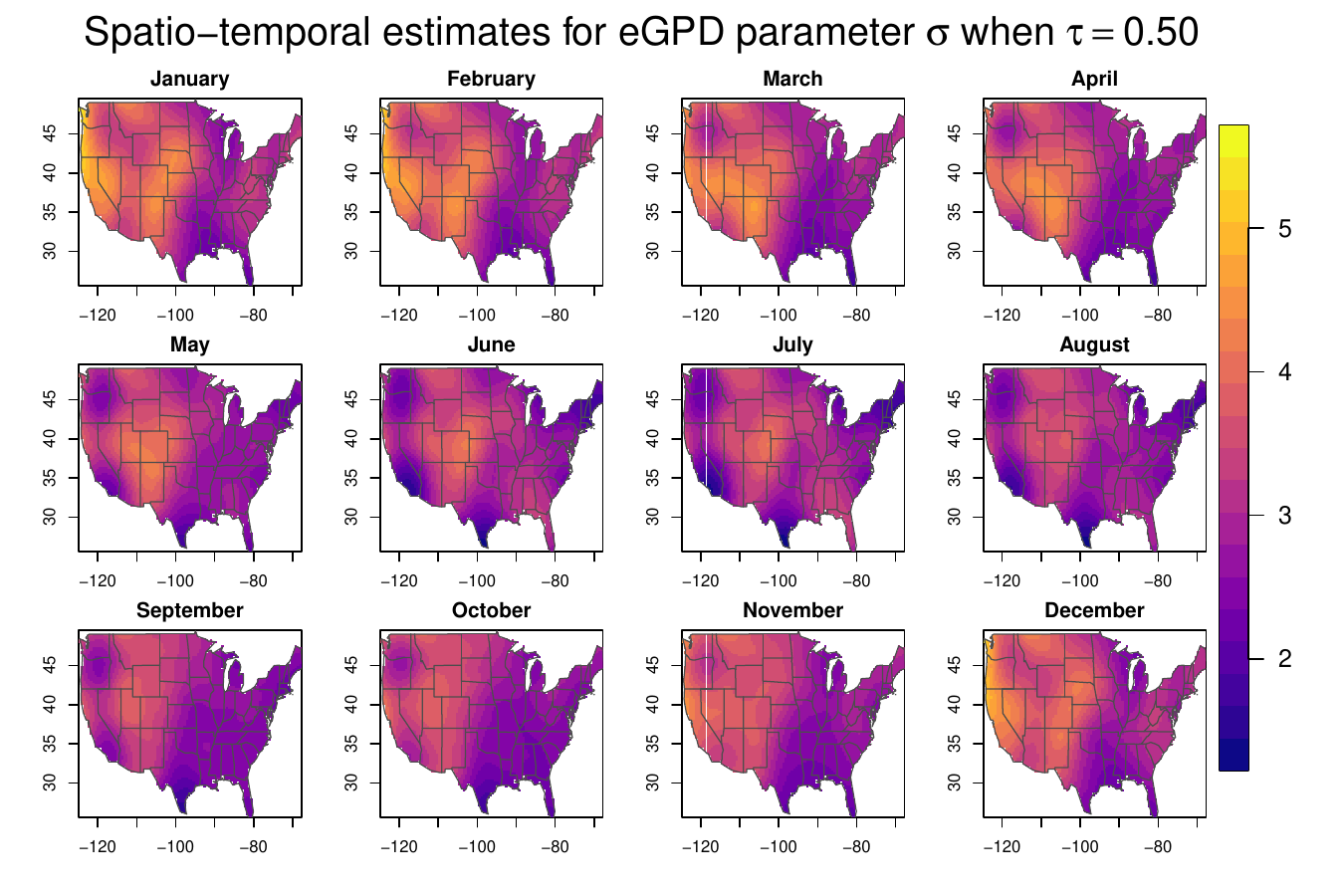}
\includegraphics[width=0.5\linewidth, height=0.30\linewidth]{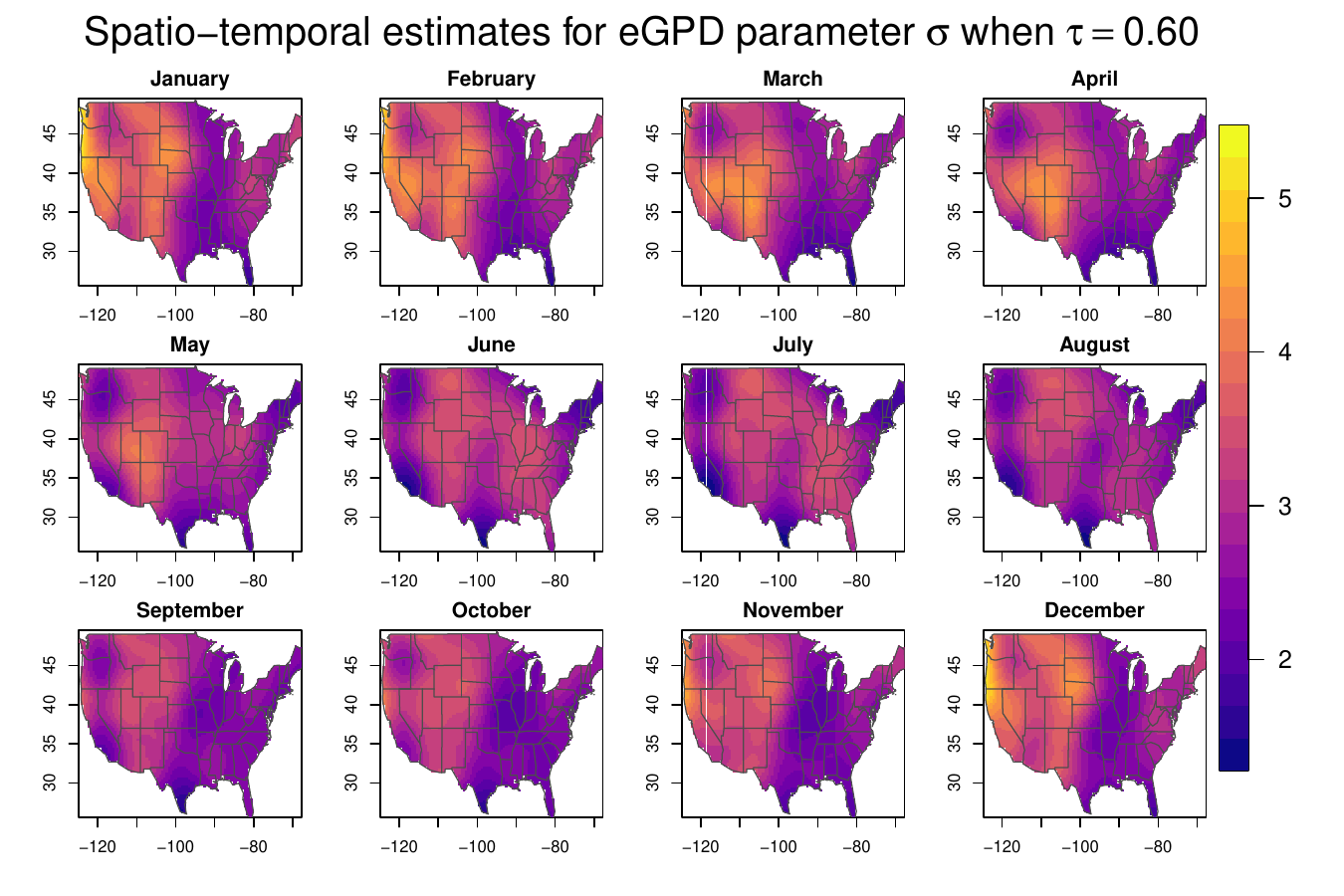}
\includegraphics[width=0.5\linewidth, height=0.30\linewidth]{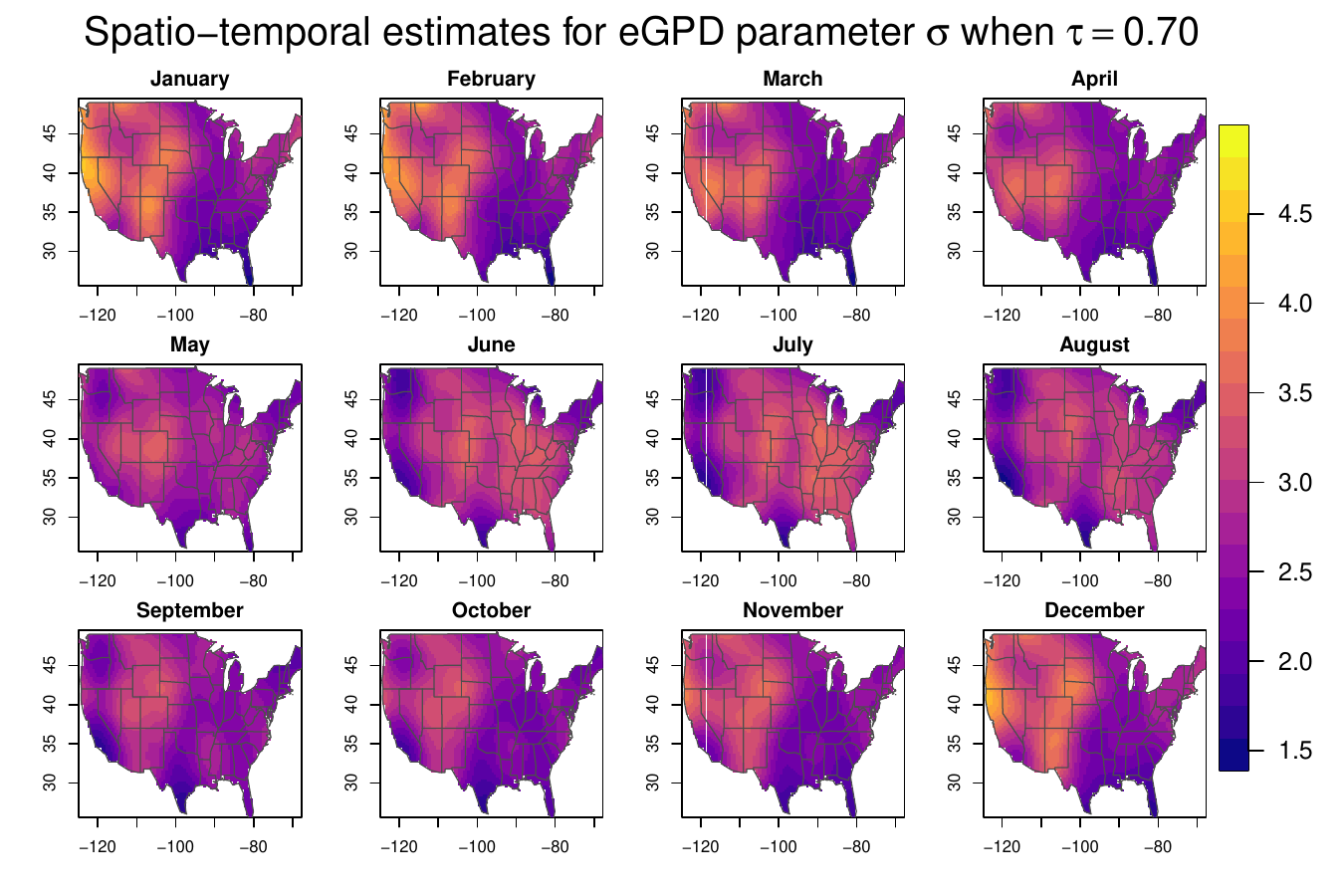}
\includegraphics[width=0.5\linewidth, height=0.30\linewidth]{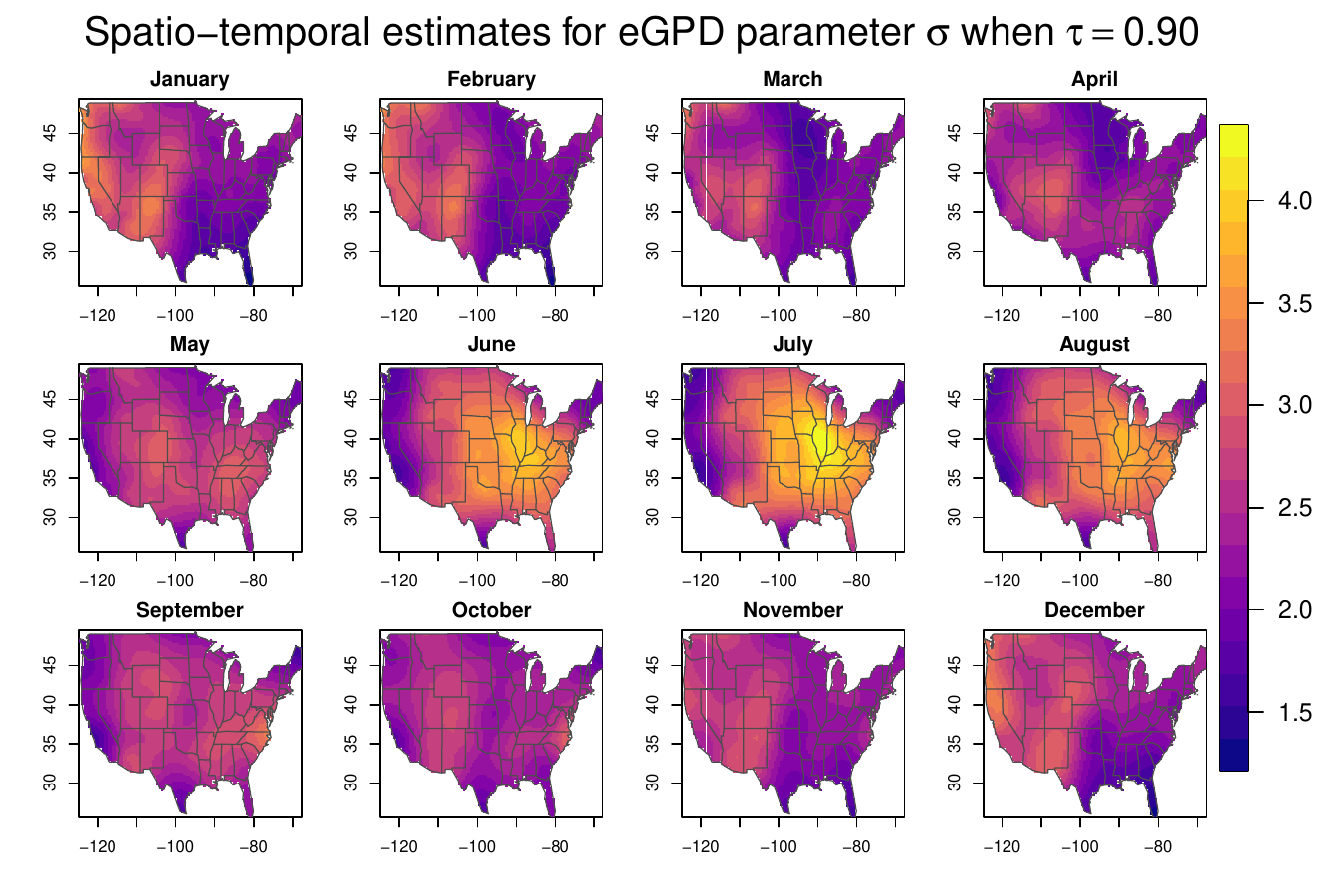}
\includegraphics[width=0.5\linewidth, height=0.30\linewidth]{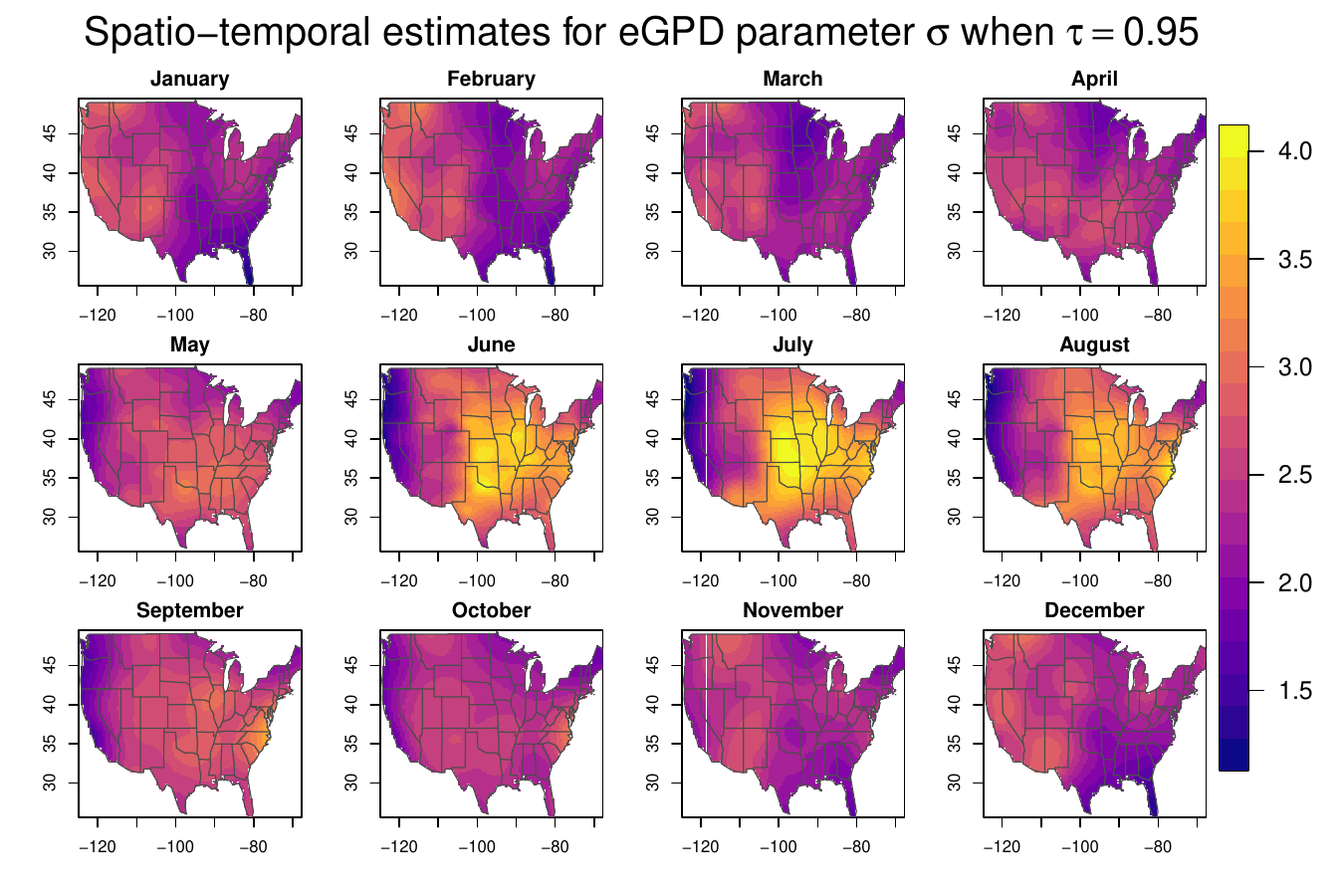}
\includegraphics[width=0.5\linewidth, height=0.30\linewidth]{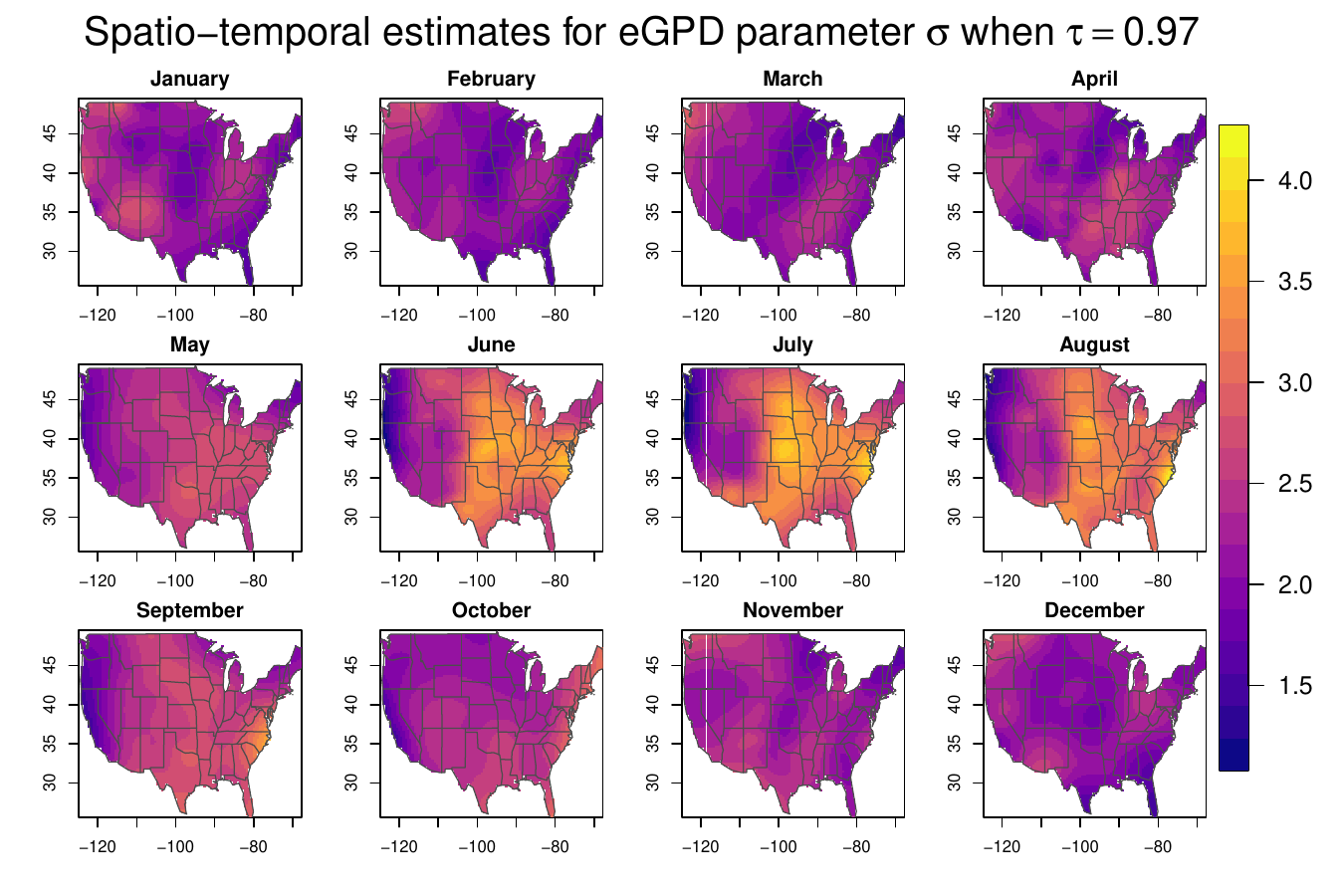}
    \caption{{Estimated eGPD-tlogistic scale $\sigma_t(s)$ for $\tau=0.50,0.60,0.70,0.90,0.95,0.97$; $\tau=0.80$ is shown in Figure~\ref{fig:sigma-tl-tau80}.}}
    \label{fig:sigma_egpd_tau}
\end{figure}

\begin{figure}
\includegraphics[width=0.5\linewidth, height=0.30\linewidth]{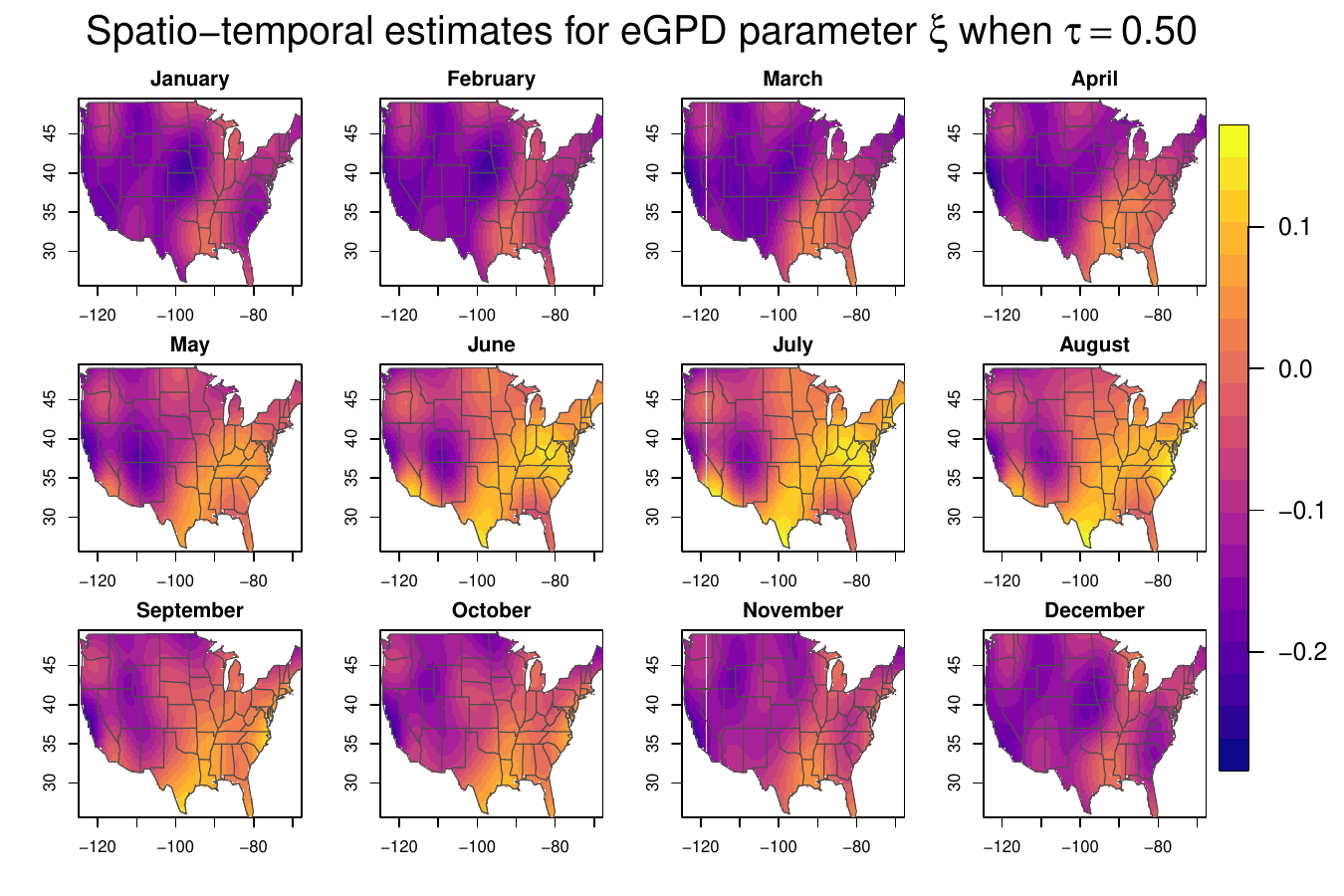}
\includegraphics[width=0.5\linewidth, height=0.30\linewidth]{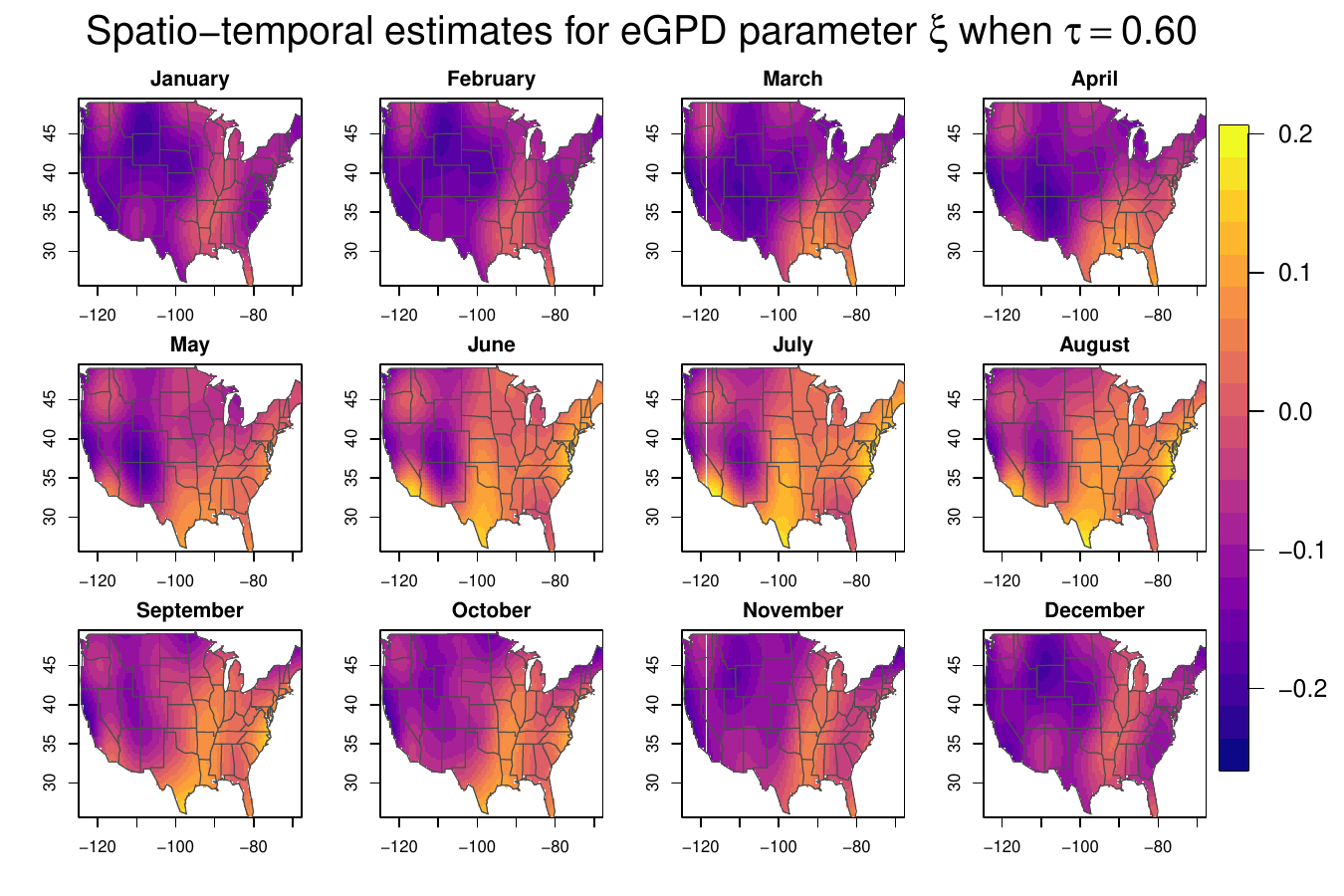}
\includegraphics[width=0.5\linewidth, height=0.30\linewidth]{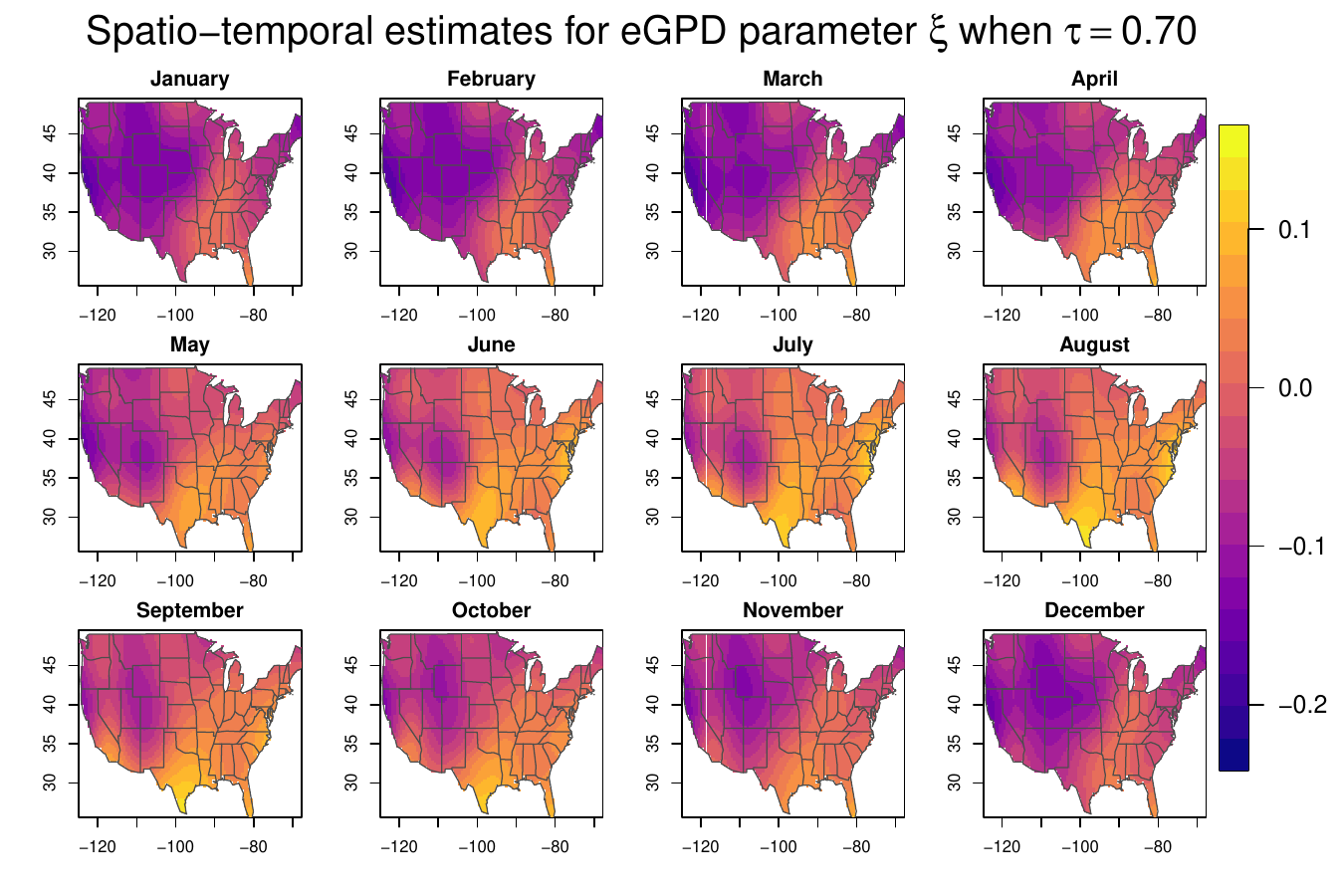}
\includegraphics[width=0.5\linewidth, height=0.30\linewidth]{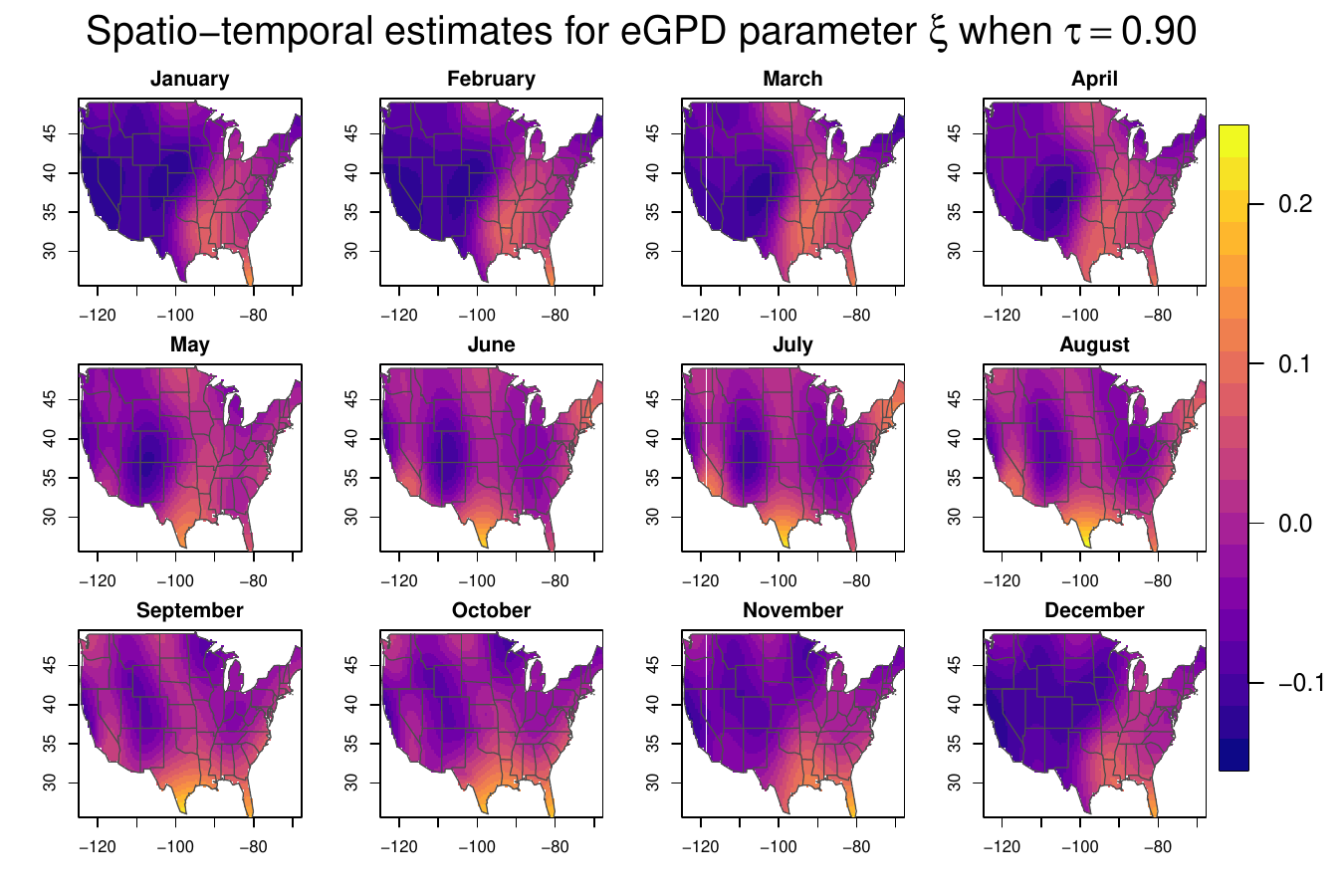}
\includegraphics[width=0.5\linewidth, height=0.30\linewidth]{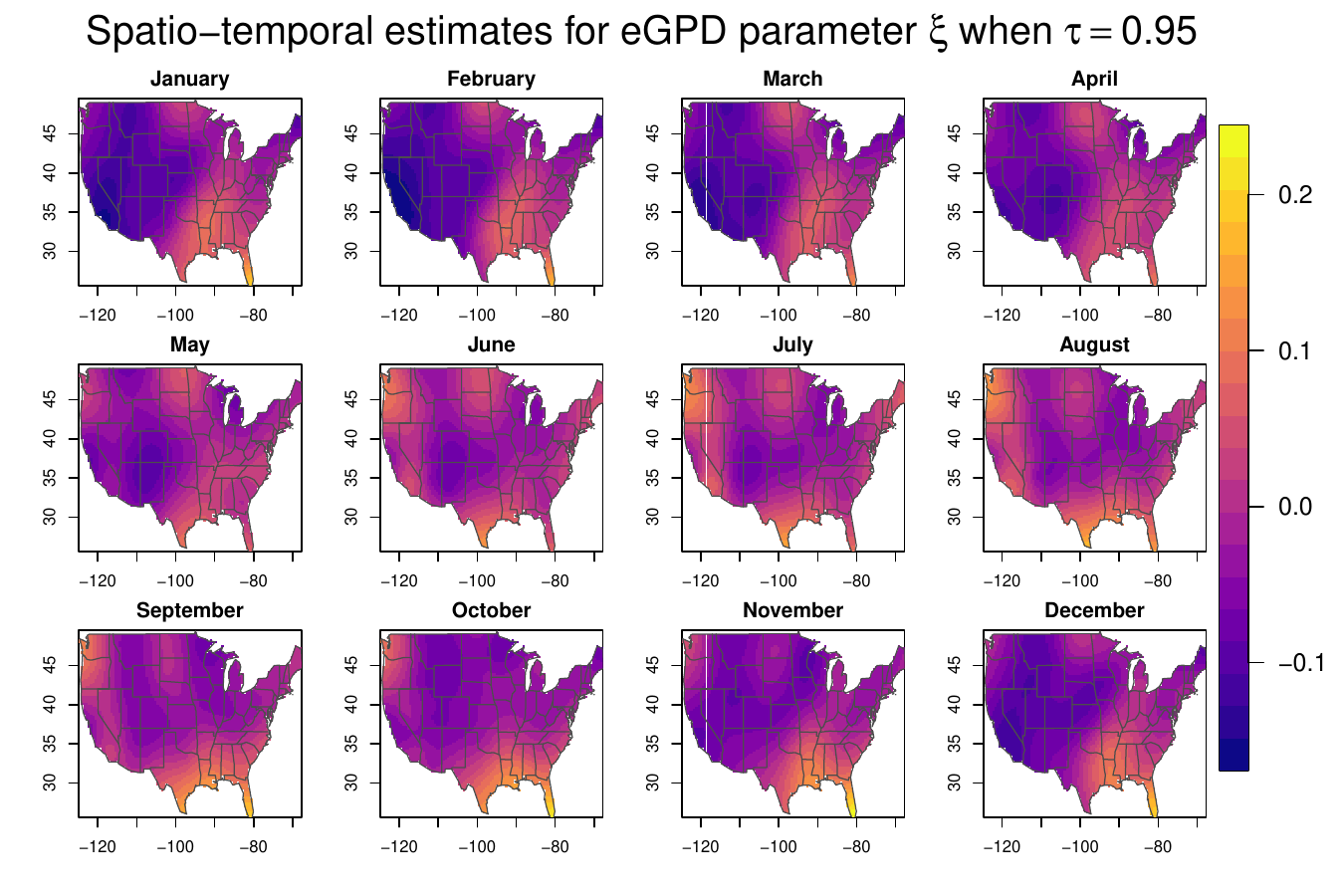}
\includegraphics[width=0.5\linewidth, height=0.30\linewidth]{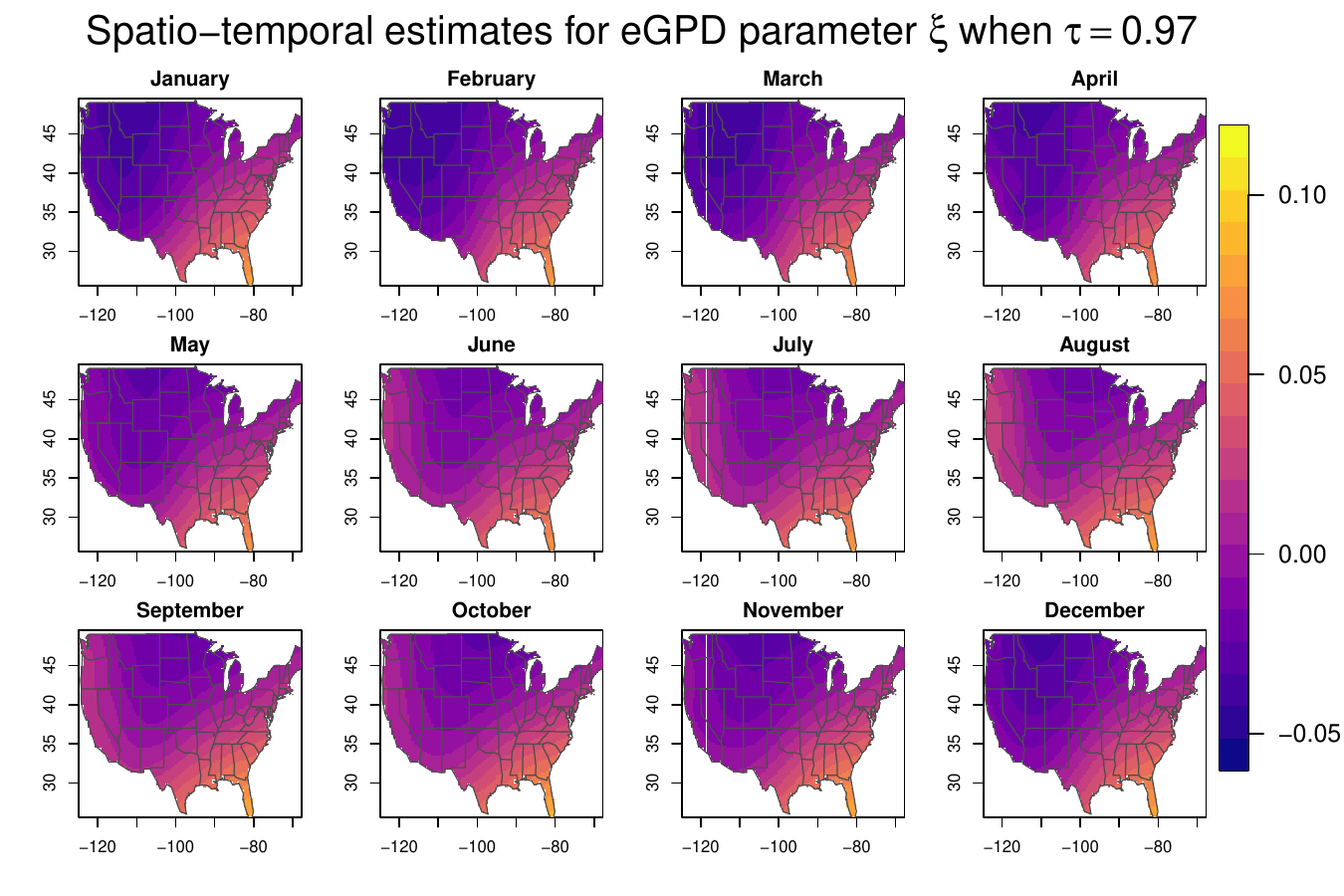}
    \caption{{Estimated eGPD-tlogistic shape $\gamma_t(s)$ for $\tau=0.50,0.60,0.70,0.90,0.95,0.97$; $\tau=0.80$ is shown in Figure~\ref{fig:shape-tl-tau80}.}}
    \label{fig:shape_egpd_tau}
\end{figure}

\begin{figure}
\includegraphics[width=0.5\linewidth, height=0.30\linewidth]{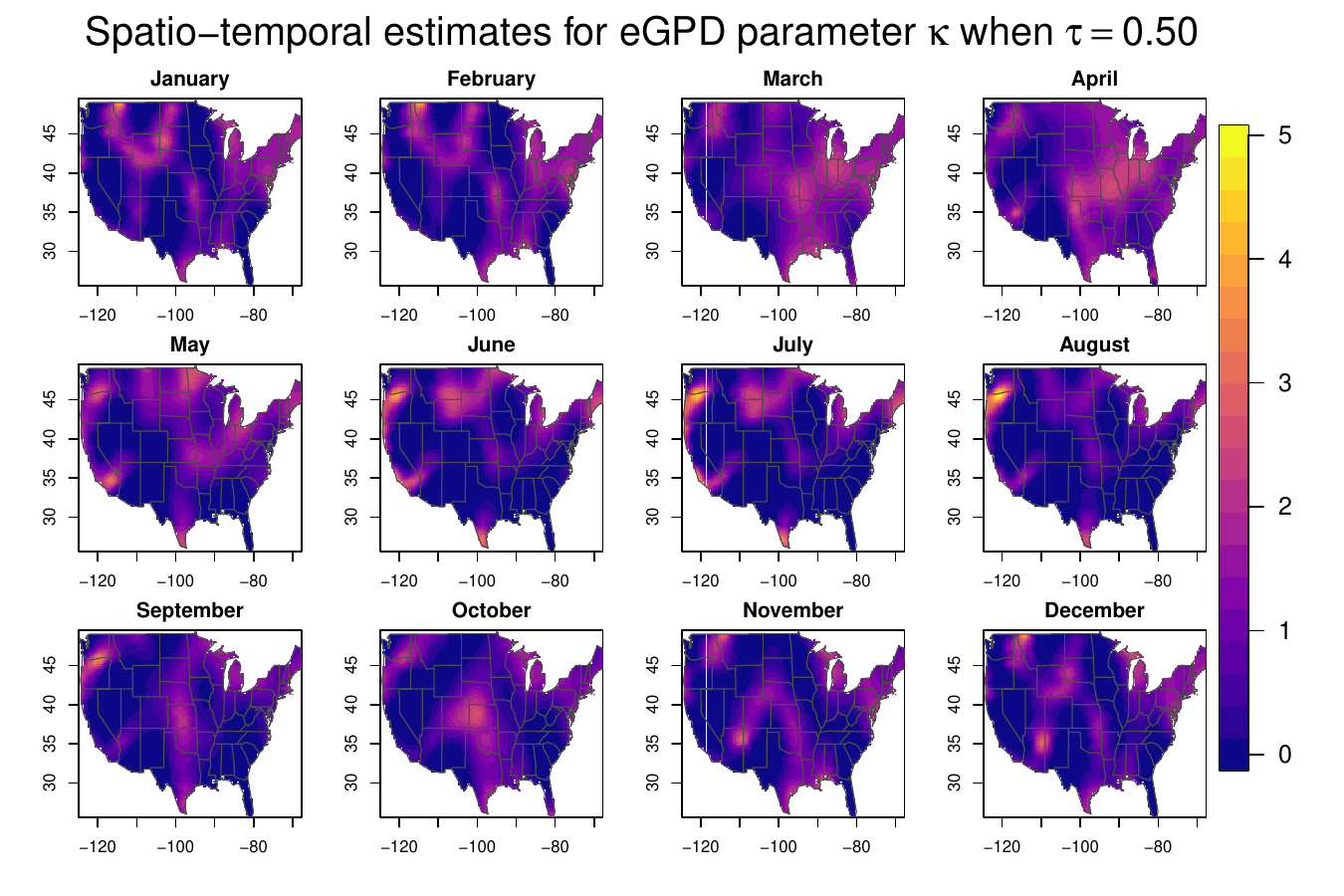}
\includegraphics[width=0.5\linewidth, height=0.30\linewidth]{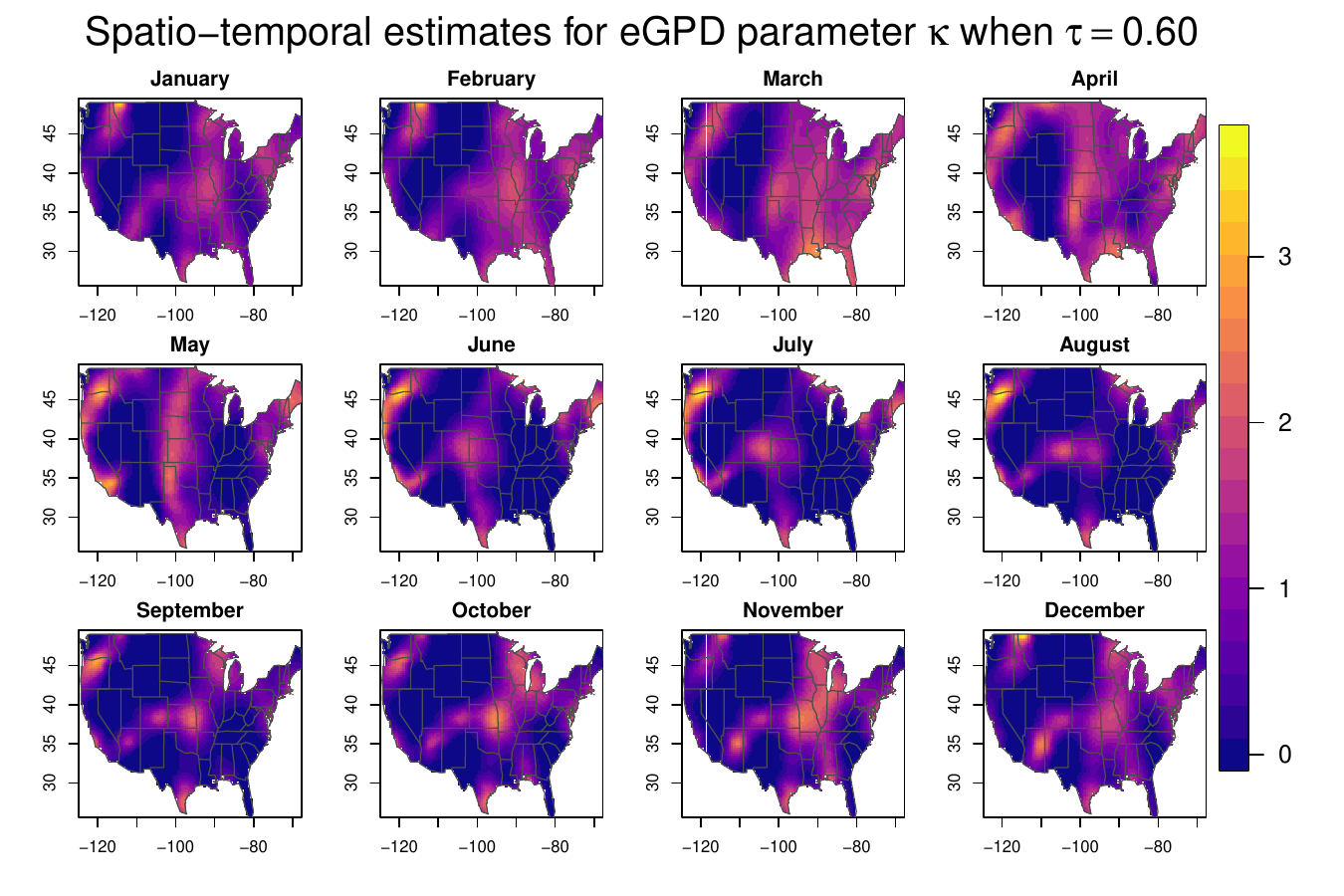}
\includegraphics[width=0.5\linewidth, height=0.30\linewidth]{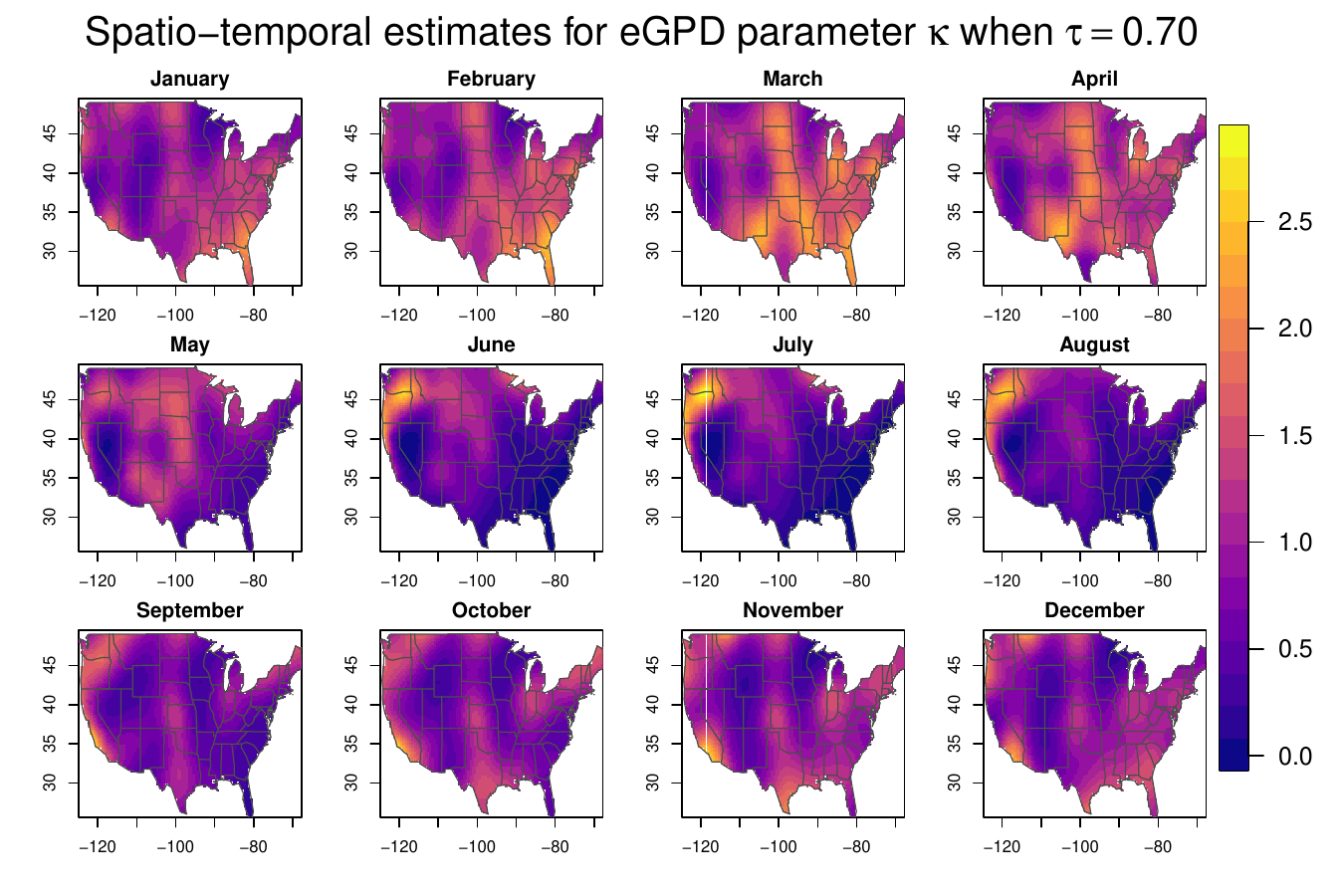}
\includegraphics[width=0.5\linewidth, height=0.30\linewidth]{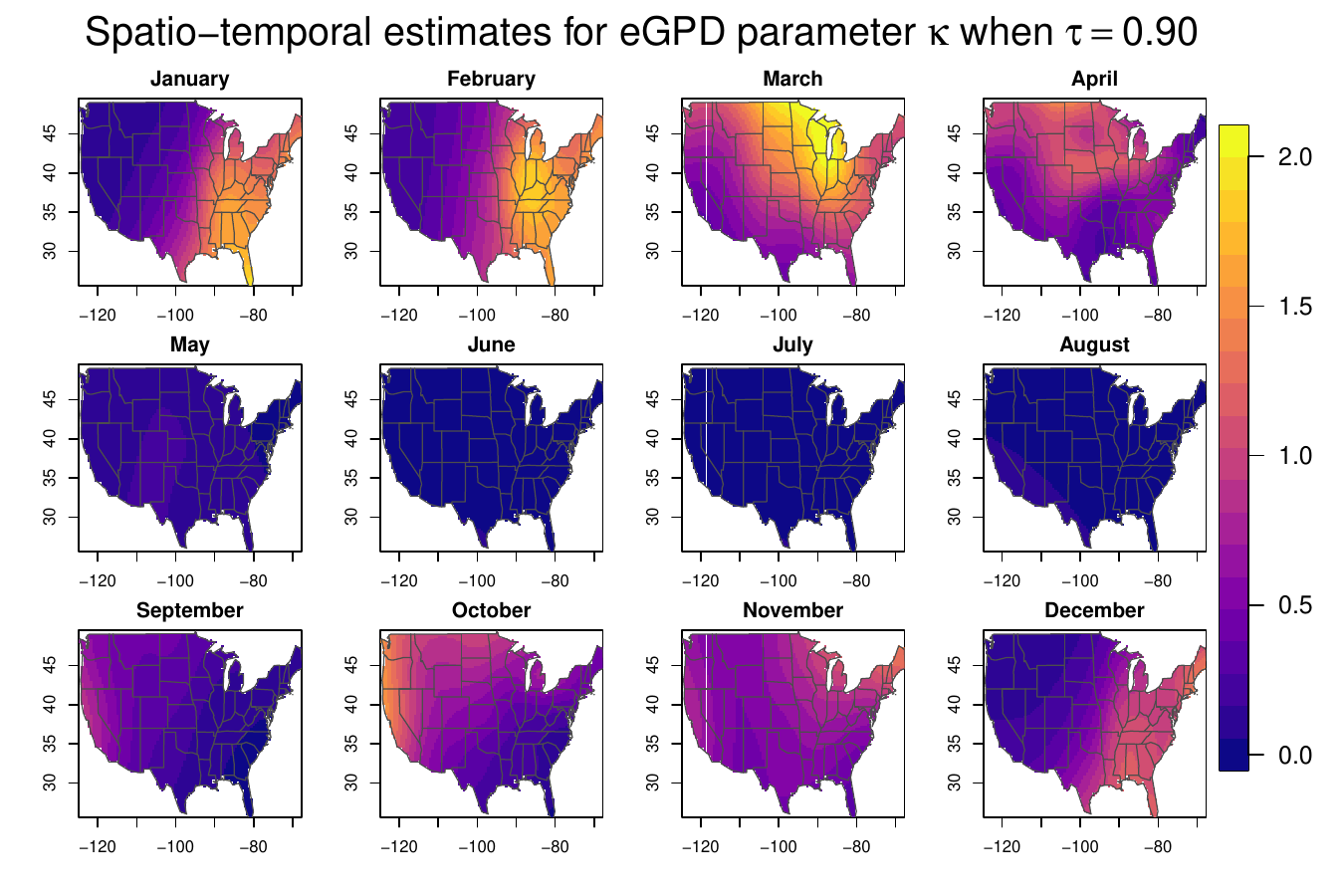}
\includegraphics[width=0.5\linewidth, height=0.30\linewidth]{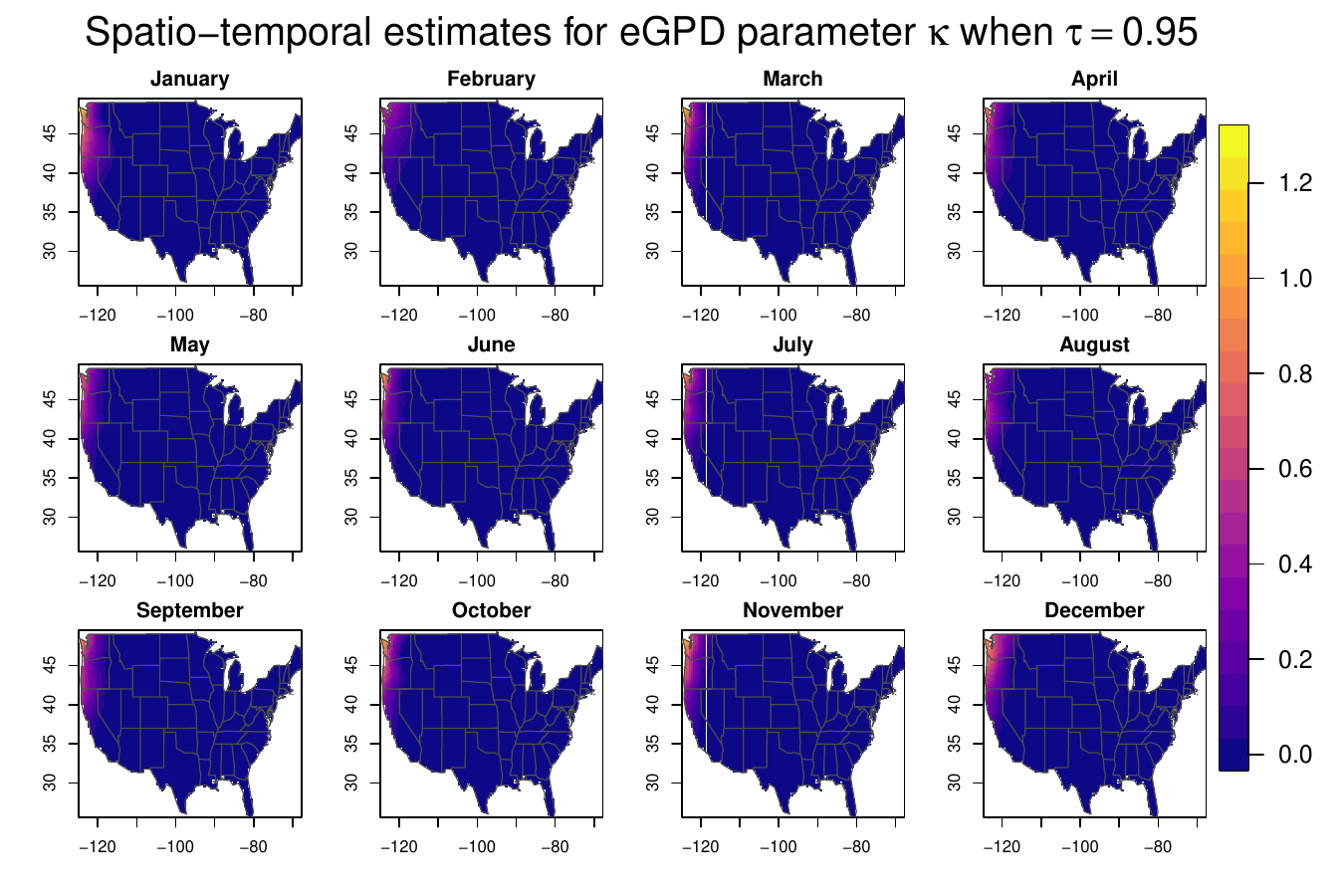}
\includegraphics[width=0.5\linewidth, height=0.30\linewidth]{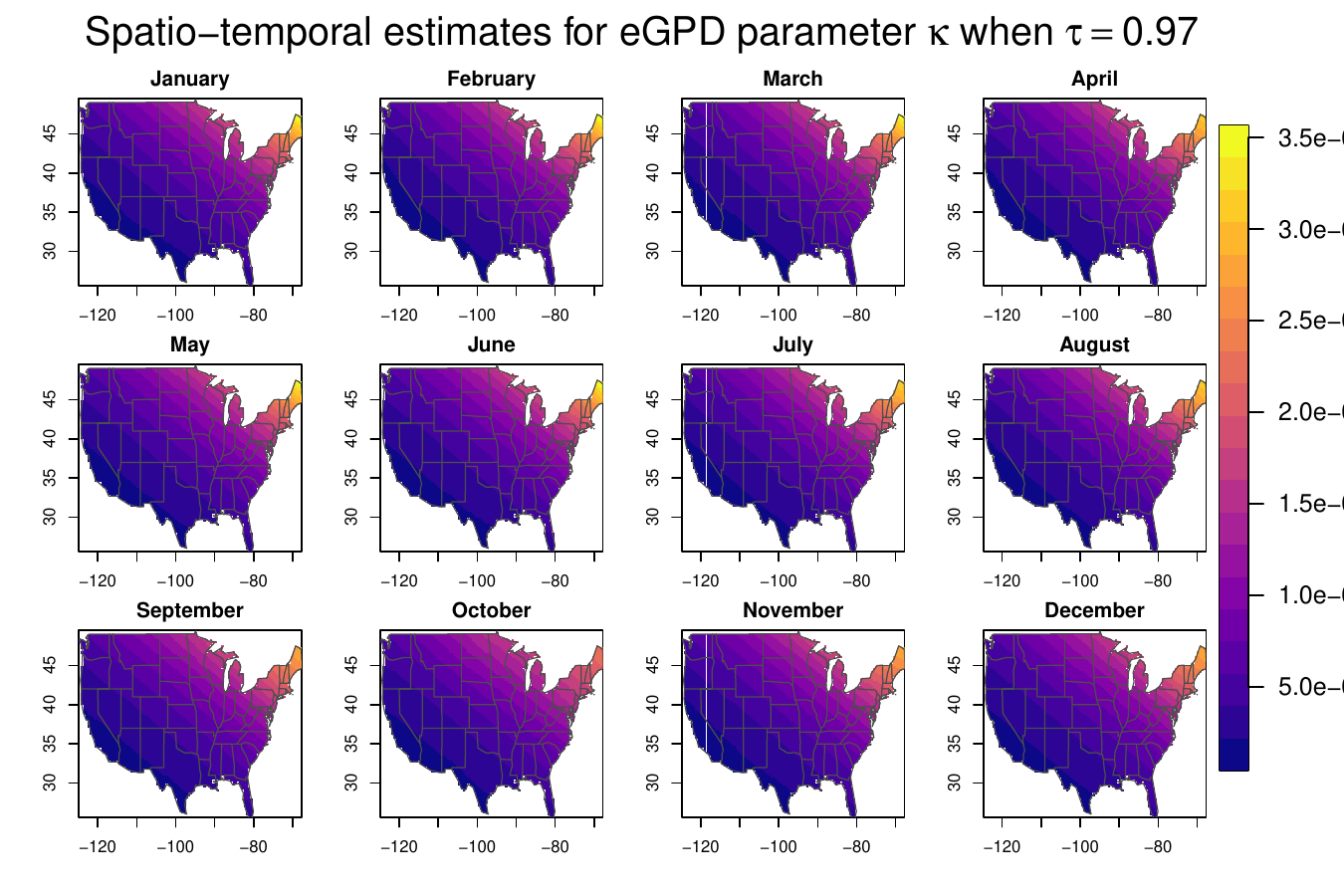}
    \caption{{Estimated eGPD-tlogistic bulk parameter $\kappa_t(s)$ for $\tau=0.50,0.60,0.70,0.90,0.95,0.97$; $\tau=0.80$ is shown in Figure~\ref{fig:kappa-tl-tau80}.}}
    \label{fig:kappa_egpd_tau}
\end{figure}